\documentclass[a4paper,11pt]{article}
\usepackage{float}
\usepackage{algorithm}
\usepackage{jcappub}
\pdfoutput=1
\usepackage{tikz}
\usepackage[T1]{fontenc}
\usepackage{natbib}
\usepackage{paralist}
\usepackage{graphicx}
\usepackage{amsfonts}
\usepackage{amssymb}
\usepackage{xcolor}
\usepackage{mathrsfs}
\usepackage[export]{adjustbox}
\usepackage{amsmath}
\usepackage{bm}
\usepackage{physics}
\usepackage{slashed}
\usepackage{dcolumn}
\usepackage{verbatim}
\usepackage{multirow}
\usepackage{soul}
\usepackage{xspace}
\usepackage[normalem]{ulem}
\usepackage{hyperref}
\usepackage{tabularx}
\usepackage{booktabs}
\usepackage{mathtools}
\usepackage{orcidlink}
\usepackage{pifont}
\usepackage[noend]{algpseudocode}
\usetikzlibrary{positioning,arrows.meta,calc,decorations.pathreplacing}

\renewcommand{\vec}{\mathbf}
\renewcommand{\eqref}[1]{Eq.~(\ref{#1})}
\newcommand{\pderiv}[2]{\frac{\partial #1}{\partial #2}}
\newcommand{\nbemu}{NBE$_\mu$\xspace}
\newcommand{\nbemuT}{NBE$_{\mu,T}$\xspace}
\newcommand{\nbef}{NBE$_f$\xspace}

\allowdisplaybreaks

\begin{document}

\title{A universal Boltzmann solver for the early Universe}

\author[a]{Jack D. Shergold\,\orcidlink{0000-0001-5685-9007}}
\emailAdd{j.d.shergold@liverpool.ac.uk}

\author[b]{Jonas Spinner\,\orcidlink{0009-0004-5373-0282}}
\emailAdd{jonas.spinner@durham.ac.uk}

\affiliation[a]{Department of Mathematical Sciences, University of Liverpool, Peach Street, Liverpool, L69 7ZL, United Kingdom}

\affiliation[b]{Institute for Particle Physics Phenomenology, Durham University, Ogden Centre for Fundamental Physics, South Road, Durham, DH1 3LE, United Kingdom}

\abstract{
Boltzmann equations describe a wide range of processes in the early Universe, providing a direct link between particle physics and cosmological observations. Solving these equations, however, can be prohibitively expensive, particularly for systems involving many coupled species or high-multiplicity processes. In this work, we introduce Neural Boltzmann Equations, a general framework for solving coupled, momentum-dependent Boltzmann equations and their extensions. Neural Boltzmann Equations combine continuous, physics-inspired ans\"atze  for particle distributions with Monte Carlo techniques from collider physics to efficiently evaluate collision integrals. Additionally, by conditioning the distribution functions on particle masses and couplings, we are able to perform scans over entire parameter spaces in a single run. Across eight examples spanning neutrino decoupling, leptogenesis, and dark matter production, we find excellent agreement with state-of-the-art calculations when adopting their approximations, which we subsequently relax to quantify their impact. Together, these developments allow us to precisely explore the cosmology of increasingly complex particle physics models without the need to develop a dedicated solver for each new application.
}

\maketitle

\section{Introduction}
\label{sec:introduction}
Since the discovery of cosmic expansion almost a century ago~\cite{Hubble1929}, cosmology has made incredible strides, including the prediction and discovery of the Cosmic Microwave Background (CMB)~\cite{CMBPrediction,CMBDiscovery, Dicke:1965zz}, the proposal of cosmic inflation as an explanation for the flatness and large-scale homogeneity of the Universe~\cite{Guth:1980zm}, and more recently, the discovery of accelerated cosmic expansion~\cite{Filippenko:1998tv}. All of this has culminated in the $\Lambda$ cold dark matter ($\Lambda$CDM) model of cosmology, which accurately describes the expansion history, CMB anisotropies, and growth of cosmic structure. Despite its successes, the $\Lambda$CDM model leaves several fundamental questions about the constituents unanswered. Dark energy, and the microscopic nature and origin of dark matter (DM) are a mystery, whilst the observed baryon asymmetry has yet to be explained. Additionally, the Cosmic Neutrino Background (C$\nu$B), a strong prediction of the $\Lambda$CDM model, remains undetected despite the overwhelming number of proposals for its discovery. 

Answering these questions requires a concrete understanding of how microscopic particle interactions shaped the cosmological history of the Universe. Calculating the evolution of particle populations in the expanding Universe gives predictions for relic abundances and asymmetries, which can be compared with observations to test proposed mechanisms for DM production, baryogenesis, and to investigate the present-day properties of the C$\nu$B. As cosmological measurements and experimental searches become increasingly sensitive, theoretical predictions must become correspondingly more precise and include information about departures from thermal equilibrium. At the same time, increasingly stringent constraints on minimal DM scenarios push us to explore models with richer particle contents and interaction structures. All of this requires solving sets of coupled Boltzmann equations or their extensions: nonlinear, integro-differential equations that govern the evolution of particle phase space distributions in an expanding Universe, with interactions encoded in often high-dimensional collision integrals. Solving these equations is exceptionally challenging as, aside from their high-dimensionality, they often feature several vastly separated timescales, rendering the system stiff. Precise solutions are therefore typically prohibitively expensive to compute, motivating the development of specialised numerical solvers.

To that end, there exist many Boltzmann equation solvers tailored to a specific problem: precision neutrino decoupling~\cite{Gariazzo:2019gyi, Ovchynnikov:2024rfu, Ihnatenko:2025kew, Ovchynnikov:2024xyd, Akita:2026xwu}; CMB anisotropies~\cite{Lewis:1999bs, Blas:2011rf}; dark matter production~\cite{Belanger:2018ccd, Alguero:2023zol, Binder:2021bmg, Yoon:2026rce}; leptogenesis~\cite{Granelli:2020pim, Granelli:2026goh}. Each of these solvers makes its own set of approximations and employs different numerical techniques to make the underlying physics tractable. For example, moment-based solvers discard full spectral information to significantly lower computational cost. Evolving particle distribution functions on momentum grids instead allows arbitrary spectral distortions to be tracked, but significantly increases computational cost because the grid has to provide sufficient precision in all relevant momentum regimes while remaining fixed across time, consequently requiring a large number of grid points. This cost is somewhat alleviated by making use of analytic reductions of collision integrals, however this requires a significant amount of work on an interaction-by-interaction basis, and does not scale well beyond $2\to 2$ processes. Monte Carlo-based solvers seek to overcome this by instead performing the collision integral using Monte Carlo techniques, or avoiding its evaluation completely by directly simulating the particle ensemble. This approach drastically improves both the scalability and generalisability, and can achieve precise results provided that sufficient care is taken in controlling statistical uncertainties. All of the above approaches must also repeat computations for each mass and coupling in a model parameter space, for example when exploring a DM production model. This multiplies the computational cost by the number of parameter choices considered, and in doing so potentially renders extensive explorations prohibitively expensive.

In this paper, we introduce the Neural Boltzmann Equations (NBEs) framework for solving early-Universe Boltzmann equations and their extensions, which combine neural distribution functions, Monte Carlo collision integral evaluation, and natural gradient optimisation. Neural distribution functions are continuous, physics-inspired ans\"atze for distribution functions that allow us to track spectral distortions without a fixed momentum grid. Collision integrals are evaluated using Monte Carlo importance sampling, making use of mature techniques from collider physics, whilst the neural distribution function parameters are learned by minimising the Boltzmann residual using natural gradient optimisation. NBEs also offer the flexibility to condition the neural distribution functions on model parameters such as particle masses and couplings, allowing entire families of solutions to be found simultaneously. As we will demonstrate, a momentum-resolved treatment of the Boltzmann equation can be just as important in obtaining an order-of-magnitude estimate as it is in performing a precision calculation. In our study of neutrino decoupling, for example, we use NBEs to precisely determine the SM prediction for the number of relativistic degrees of freedom, $N_\mathrm{eff}$, and to quantify the small corrections arising from departures from instantaneous decoupling. At the other extreme, in our studies of beyond-WIMP DM production, we find that the usual assumptions of kinetic equilibrium and Boltzmann statistics can underestimate the relic abundance by more than five orders of magnitude.

Following a brief review of the Boltzmann equation and its extensions in Section~\ref{sec:boltzmann}, we will introduce NBEs in Section~\ref{sec:NBEs}, and compare our approach to existing numerical methods. To demonstrate the power and generality of NBEs, we then apply them to a series of eight challenging problems in neutrino decoupling, leptogenesis, and DM production in Sections~\ref{sec:neff},~\ref{sec:leptogenesis}, and~\ref{sec:dm_production}, respectively.  In all cases, we find excellent agreement with existing state-of-the-art calculations under the same assumptions and, where appropriate, we then relax these assumptions and quantify their impact. Finally, drawing on our experience with these examples, we discuss the precision, computational cost, and limitations of NBEs in Section~\ref{sec:discussion}, before concluding in Section~\ref{sec:conclusions}.

\subsection{The Boltzmann Equation}
\label{sec:boltzmann}
Before moving on to our method, we briefly review the Boltzmann equation. The Boltzmann equation governs the evolution of particle distribution functions on a non-trivial background geometry, and can be concisely written as
\begin{equation}\label{eq:boltzmann}
    \mathcal{L}[f_1^{(a)}] = \mathcal{C}_1^{(a)}[f],
\end{equation}
where $f^{(a)}_1$ denotes a per-degree-of-freedom distribution function, with the superscript $\{a,b,c,\dots\}$ denoting the particle species, and the numerical subscript labelling its momentum. We leave its spacetime dependence implicit. The Liouville operator, $\mathcal{L}[f_1^{(a)}]$, accounts for the propagation of particles along geodesics, and the collision operator, $\mathcal{C}^{(a)}_1[f]$, which encodes particle interactions, are evaluated at the same phase space point.

Specialising to FLRW spacetime~\cite{Friedman1922,1927ASSB...47...49L,1935ApJ....82..284R,WalkerFLRW}, the Liouville operator is simply
\begin{equation}
    \mathcal{L}[f^{(a)}_1] = Hx\frac{\partial f^{(a)}_1}{\partial x}, \qquad x = a m_0,
\end{equation}
with $a$ the usual scale factor of FLRW cosmology, and $m_0$ a reference energy scale. We introduce the \textit{comoving} time parameter, $x$, to significantly simplify the Liouville operator, reducing the Boltzmann equation from a 2d partial integro-differential equation to a 1d ordinary integro-differential equation. In the same spirit, we introduce the comoving momentum, $y$, and the generic comoving variable, $A$, defined by
\begin{equation}
    y = \left(\frac{x}{m_0}\right)p, \qquad A = \left(\frac{x}{m_0}\right)^D A_\mathrm{phys},
\end{equation}
where $p=|\vec p|$ is the modulus of the physical momentum, such that $y = |\vec y|$ is the comoving analogue, and $D$ denotes the mass dimension\footnote{We work in natural units, with $\hbar = c = k_B = 1$, and use ``$\log$'' to denote the natural logarithm throughout.} of the \textit{physical} variable $A_{\mathrm{phys}}$. For example, the comoving Hubble parameter $H = (x/m_0) H_\mathrm{phys}$. Note that our choice of a fully comoving variable system differs from other conventions seen in the literature, \textit{e.g.} in~\cite{Mangano:2005cc}, where the authors only introduce $x$, $y$, and comoving temperatures. The primary advantage of our convention is that it eliminates all explicit factors of the unphysical reference scale, $m_0$, from the Boltzmann equation. The trade-off is that now all dimensionful parameters depend on the time coordinate. As an example, comoving masses increase linearly with $x$, which reflects their increasing importance as the particle content of the Universe cools. Unless otherwise stated, we use comoving quantities throughout our evolution equations. For readability, we omit the subscript ``phys'' in figures wherever the corresponding physical units are explicitly given. Finally, in comoving variables, our distribution function shorthand is explicitly $f_{i}^{(a)} \equiv f^{(a)}(x,y_i)$.

The collision operator is
\begin{equation}\label{eq:collision-operator}
    \mathcal{C}^{(a)}_1[f] = \frac{1}{2 E_1 g_a^{\mathrm{sum}}} \sum_{k \in \mathrm{proc.}}\int \dd\Phi_{k\setminus 1}\, |\mathcal{M}_k|^2\Lambda_k[f],
\end{equation}
where $E_i = \sqrt{y_i^2 + m_i^2}$ and $m_i$ are the energy and mass of the species associated with leg $i$, $\mathcal{M}_k$ denotes the amplitude for process $k$ involving species $a$, and the squared amplitude implicitly contains any symmetry factors and may also contain a sum over some of the degrees of freedom of all particles involved in the process. The latter necessitates the division of the collision integral by the number of degrees of freedom summed over for species $a$, $g_a^{\mathrm{sum}}$. For example, one might sum over the spins and colours of the particle assigned to leg 1, in which case $g_1^{\mathrm{sum}} = g_1^{\mathrm{spin}} \cdot g_1^{\mathrm{colour}}$. For each $m \to n$ process, $k = a_1 + \dots +a_m \to b_1 + \dots + b_n$, we assign incoming legs momenta $1, \dots, m$, and outgoing legs $m+1, \dots, m+n$, with leg $1$ always as the particle whose distribution function is being evolved.

The phase space measure and statistical factor are defined by
\begin{align}\label{eq:dphi_n}
    \dd\Phi_{k\setminus 1} &= \left(\prod_{i \in k\setminus 1}  \dd\Pi_i\right) (2\pi)^4 \delta^{(4)}\left(\sum_{i \in k_\mathrm{in}} Y_i - \sum_{j \in k_\mathrm{out}} Y_j\right), \qquad \dd\Pi_i = \frac{d^3y_i}{(2\pi)^3 2E_i},\notag \\ 
    \Lambda_k[f] &= \prod_{j = 1}^n f_{m+j}^{(b_j)} \prod_{i =1}^{m} \tilde f_{i}^{(a_i)} - (\mathrm{in} \leftrightarrow \mathrm{out}),
\end{align}
where $Y_i = (E_i,\vec y_i)$ denotes a four-momentum, $k_\mathrm{in}$ and $k_\mathrm{out}$ denote, in turn, the incoming and outgoing legs of the reaction, and the notation $k\setminus 1$ specifies all legs in process $k$, except $1$. We additionally introduce the shorthand $\tilde f^{(a_i)}_i = 1+ \kappa_i f_i^{(a_i)}$, with $\kappa = +1$ for bosons, $-1$ for fermions. Throughout, we omit explicit species labels in kinematic variables, which can always be inferred from the associated distribution function in the statistical factor. The collision integral given in~\eqref{eq:collision-operator} assumes equal amplitudes for the forwards and backwards processes. When this is not the case, the two halves of the statistical factor must instead be weighted by the appropriate spin-summed, squared amplitude for each direction.

The Boltzmann equation introduced thus far assumes exact FLRW spacetime, and that the interaction and propagation bases of each species align. When the first of these assumptions is relaxed, the spacetime metric is allowed to contain small anisotropic and inhomogeneous components, such that the Liouville operator contains additional terms from the perturbed geodesic equation. The corresponding perturbations to the distribution functions are found in parallel with the metric perturbations by solving the \textit{Einstein-Boltzmann} equations~\cite{Ma:1995ey}, which underpin theoretical predictions of CMB anisotropies and large-scale structure. Existing codes such as \texttt{CAMB}~\cite{Lewis:1999bs} and \texttt{CLASS}~\cite{Blas:2011rf} are used to solve these equations, which are not the focus of the present work. 

When the coherence between states becomes important, the Boltzmann equation is insufficient to fully characterise the system. Neutrinos are the archetypal example of this behaviour, as their mass and flavour eigenstates do not align, resulting in coherent flavour oscillations. This forms the basis of the examples in Section~\ref{sec:neff}. Accounting for coherence promotes the Boltzmann equation to the Quantum Kinetic Equation (QKE)~\cite{Froustey:2020mcq, Bennett:2020zkv}
\begin{equation}\label{eq:qke-general}
    Hx\frac{\partial F^{(a)}_1}{\partial x} = -i\left[\mathcal{H}_{\mathrm{eff},1},F^{(a)}_1\right] + \mathcal{C}^{(a)}_1[F], 
\end{equation}
where $F^{(a)}_1$ is the Hermitian density matrix for species $a$, whose components are defined by the two-point correlation function between the creation and annihilation operators for basis components $\alpha$ and $\beta$
\begin{equation}
    \langle a_{\beta}^\dagger(\vec y') a_\alpha(\vec y) \rangle = (2\pi)^3 2 E \delta^{(3)}(\vec{y} - \vec y') F_{\alpha\beta}^{(a)}(y).
\end{equation}
The diagonal elements of $F^{(a)}$ are the occupations of each component of the given basis, \textit{e.g.} $F_{ee}^{(\nu)} = f^{(\nu_e)}$, whilst the off-diagonal components describe coherence between basis components, and are in general complex numbers. The effective Hamiltonian matrix, $\mathcal{H}_\mathrm{eff}$, encodes effects such as vacuum oscillations and coherent forward scattering with the background plasma, whilst the matrix collision operator, $\mathcal{C}^{(a)}_1[F]$, which we distinguish from $\mathcal{C}^{(a)}_1[f]$ by its argument, is given by
\begin{equation}\label{eq:matrix-collision}
    \mathcal{C}^{(a)}_1[F] = \frac{1}{2 E_1 g_a^{\mathrm{sum}}} \sum_{k \in \mathrm{proc.}} \int \dd\Phi_{k\setminus 1} \left[\frac{1}{2}\left\{\mathcal{K}_\mathcal{G}^{(k)}, \widetilde F^{(a)}_1\right\}-\frac{1}{2}\left\{\mathcal{K}_\mathcal{L}^{(k)}, F^{(a)}_1\right\}\right].
\end{equation}
Here we define $\widetilde F^{(a)}_i = \mathbb{I} + \kappa_i  F^{(a)}_i$, with $\mathbb{I}$ the identity matrix matching the dimensions of $F^{(a)}_i$. The energies appearing in~\eqref{eq:matrix-collision} are assumed to be independent of the basis component indices, which holds when the mass splittings within each coherent multiplet are negligible in the collision kinematics. This is true for effectively massless particles, and for those with near-degenerate masses. As the mass splittings are typically what drives oscillations, however, we retain these factors in the effective Hamiltonian. The anticommutators contain the gain and loss kernels, $\mathcal{K}_\mathcal{G}$ and $\mathcal{K}_\mathcal{L}$, whose components are given by
\begin{equation}
    \left(\mathcal{K}_\mathcal{G}^{(k)}\right)_{\alpha\beta} = S_k \sum_\mathrm{d.o.f.} \sum_{\bm{\mu},\bm{\mu}'} \sum_{\bm{\nu},\bm{\nu}'} \mathcal{M}_{\alpha \bm{\mu};\bm{\nu}}^{(\vec{a};\vec{b})*} \mathcal{M}_{\beta \bm{\mu}'; \bm{\nu}'}^{(\vec{a};\vec{b})} \prod_{i=2}^{m}\left(\widetilde F^{(a_i)}_i\right)_{\mu_i' \mu_i} \prod_{j=1}^{n} \left(F_{m+j}^{(b_j)}\right)_{\nu_j\nu_j'},
\end{equation}
where we have introduced the shorthands $\vec a = (a_1, \dots, a_m)$, with $a_1 = a$, for the initial state species in a given process, $\bm{\mu} = (\mu_2, \dots, \mu_m)$ for their basis components, and $\vec{b}$ and $\bm{\nu}$ for their final state counterparts, with $\bm{\nu}$ including all outgoing legs. Here $\mathcal{M}_{\beta \bm{\mu}'; \bm{\nu}'}^{(\vec{a};\vec{b})}$ denotes the unsummed amplitude for the $m \to n$ forward process $k$, and the degree of freedom (d.o.f.) sum should match the degrees of freedom accounted for by $g_1^{\mathrm{sum}}$. The loss kernel is found by making the replacement $F \leftrightarrow \widetilde F$, and when the forwards and backwards processes have different amplitudes, the gain kernel instead contains the amplitude product $\mathcal{M}_{\bm{\nu};\alpha \bm{\mu}}^{(\vec{b};\vec{a})} \mathcal{M}_{\bm{\nu}';\beta \bm{\mu}'}^{(\vec{b};\vec{a})*}$. If coherence between states can be neglected, $F_{\alpha\beta}^{(a)} = f^{(a)}_\alpha\delta_{\alpha\beta}$, such that the commutator in the QKE vanishes, and the matrix collision operator collapses to $\mathcal{C}_{1}^{(a)}[F] = \operatorname{diag}(\mathcal{C}_{1,\alpha}^{(a)}[f],\mathcal{C}^{(a)}_{1,\beta}[f], \dots)$, recovering the incoherent set of Boltzmann equations for each component $\alpha$ of species $a$. 

\section{Neural Boltzmann Equations}
\label{sec:NBEs}

\begin{figure}[tb]
  \centering
  \definecolor{nbeorange}{HTML}{E8820C}
\definecolor{nbeblue}{HTML}{6BAFD6}
\begin{tikzpicture}[
    font=\normalsize,
    >={Triangle[length=2.1mm, width=2.0mm]},
    every node/.style={inner sep=0pt, outer sep=0pt},
    flow/.style={->, nbeblue, line width=1.5pt, shorten <=3pt, shorten >=3pt},
    lbl/.style={black, above=5pt, align=center},
    lblbelow/.style={black, below=5pt, align=center},
    axis/.style={black!45, line width=1.1pt},
    tick/.style={black, anchor=base, yshift=6pt},
  ]
  \def\W{13.8}   
  \def\H{3.0}    
  \def\B{0.045}   
  \def\T{3.45}   
  \def\xc{6.9}   
  \def\dx{5.05}  
  \def\yl{1.5}   
  \def\yb{0.72}  
  \def\yc{2.25}   

  \draw[nbeorange, line width=0.6pt, fill=nbeorange!10, rounded corners=4pt]
    (\xc,\B) -- (0,\B) -- (0,\H) {[sharp corners] -- (\xc-0.25,\H) -- (\xc,\T)
    -- (\xc+0.25,\H)} -- (\W,\H) -- (\W,\B) -- cycle;

  \draw[axis, ->] (0,\T) -- (\W,\T);
  \foreach \p/\l in {0.6/\mathrm{init}, \xc-1.5/n-1, \xc/n, \xc+1.5/n+1, \W-1.75/\mathrm{final}}
    \draw[axis] (\p,\T-0.09) -- (\p,\T+0.09) node[tick] {$x_{\l}$};
  \foreach \p in {0.5*(0.6+\xc-1.5), 0.5*(\xc+1.5+\W-1.75)}  
    \node[tick] at ({\p},\T+0.09) {$\cdots$};
  \node[tick, anchor=base east] at (\W,\T+0.09) {Time};
  \fill[nbeorange] (\xc,\T) circle[radius=2.4pt];

  \node[anchor=base] (nn) at (\xc-\dx+0.04,\yl) {$\Theta = \mathrm{NN}(\xi;\theta_n)$};
  \setbox0\hbox{$\theta_n)$}\setbox2\hbox{$\theta$}%
  \pgfmathsetlengthmacro\nbeoff{-\the\wd0+0.5*\the\wd2}
  \coordinate (theta) at ($(nn.south east)+(\nbeoff,0)$);
  \node[anchor=base] (f) at (\xc,\yl) {$f(y;\Theta)$};
  \node[anchor=base] (eq)  at (\xc+\dx-0.21,\yl) {${}={}$};
  \node[anchor=base east] (lhs) at (eq.base west)
    {$\dfrac{\partial f^{(a)}}{\partial \ln x}$};
  \node[anchor=base west] (H)   at (eq.base east) {$\dfrac{1}{H}\,$};
  \node[anchor=base west] (C)   at (H.base east) {$\mathcal{C}^{(a)}$};
  \node[anchor=base west] (arg) at (C.base east) {$[f]$};

  \coordinate (c) at (0,\yc);
  \coordinate (b) at (0,\yb);
  \draw[flow] (nn.east |- f.east) -- node[lbl]
        {Section~\ref{sec:ansatz}} (f.west);
  \draw[flow] (f.east) -- (lhs.west |- f.east) coordinate[pos=0.5] (m);
  \draw[flow, shorten <=0pt] (m) -- (m |- c) -| (C.north)
    node[lbl, pos=0.25] {Section~\ref{sec:collision}};
  \draw[flow] (eq.south) -- (eq.south |- b) -| (theta)
    node[lblbelow, pos=0.25] (solver) {Section~\ref{sec:training}};
  \node[black, xshift=0.24cm] (rep) at ($(theta |- b)!0.5!(eq.south)$) {\textit{Iterate until converged}};
  \coordinate (o) at ($(rep.west)+(-0.30,-0.02)$);  
  \draw[nbeblue, line width=1.1pt] (o) ++(75:0.15) arc[start angle=75, end angle=-180, radius=0.15];
  \fill[nbeblue] ($(o)+(-0.15,0.13)$) -- ++(-0.085,-0.14) -- ++(0.17,0) -- cycle;
\end{tikzpicture}%
  \caption{Overview of the neural Boltzmann equation training algorithm. We evolve the system in discrete time steps from $x_\mathrm{init}$ to $x_\mathrm{final}$. For each time step, we iteratively update the network parameters $\theta_n$ until the Boltzmann equation is satisfied to a given precision. Symbols are introduced in the text.}
  \label{fig:overview}
\end{figure}
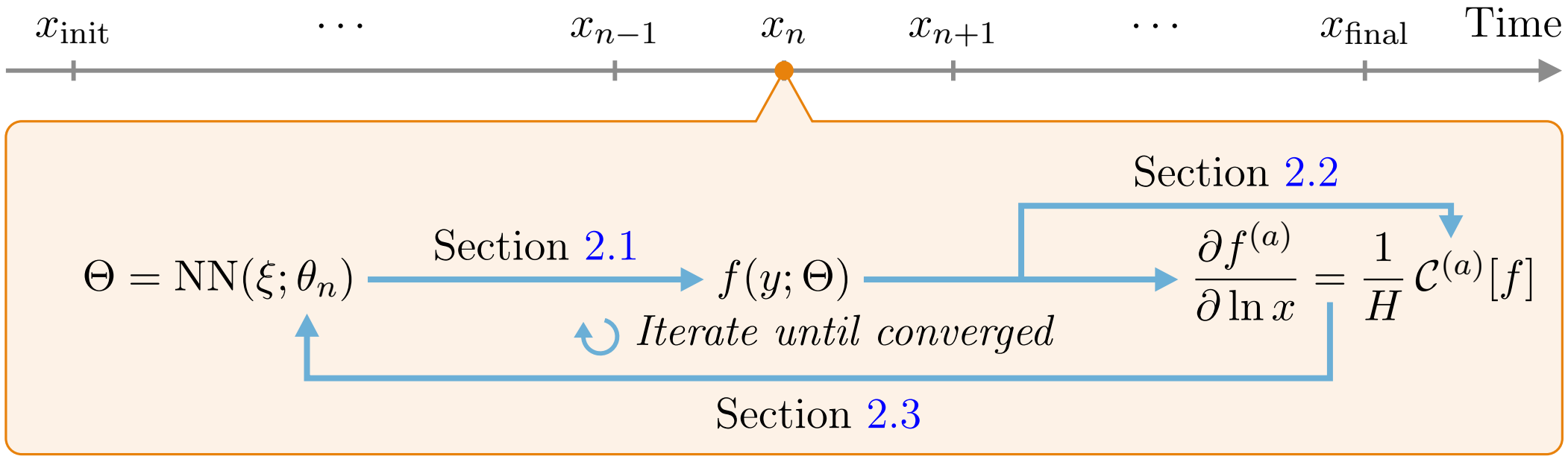

We now discuss the Neural Boltzmann Equation (NBE) framework. Our method splits the time domain, \textit{i.e.} $x$, into a series of sequential time steps. At each, we then solve the Boltzmann equation using an iterative update procedure to fit the distribution functions to satisfy the Boltzmann equation. In each iteration, we begin by constructing a parametric representation of the distribution function of each particle, which we then use to evaluate the Liouville and the collision operators. In what follows, we will refer to these representations as \textit{neural distribution functions}. After evaluating the residual of the Boltzmann equation, we then perform a gradient-based update step to refine the distribution function parameters. The set of neural distribution function parameters can either be predicted with a neural network as a function of a set of physical inputs, \textit{e.g.} couplings or particle masses, or optimised directly as scalars. We illustrate the workflow in Figure~\ref{fig:overview}, and explain the three main components of NBEs in the remainder of this section: neural distribution functions in Section~\ref{sec:ansatz}, evaluating the collision operator in Section~\ref{sec:collision}, and the optimisation algorithm in Section~\ref{sec:training}. The core formalism follows~\cite{Spinner:2026ytq}, but includes several new features that are required to achieve high precision in the examples presented in Sections~\ref{sec:neff}-\ref{sec:dm_production}. Finally, we will discuss the relation of our method to other Boltzmann solvers in Section~\ref{sec:other_solvers}.

\subsection{Neural distribution functions}
\label{sec:ansatz}

Neural distribution functions make use of a parameterised ansatz for the distribution function, $f^{(a)}(y)$, as a one-dimensional, continuous function of the comoving momentum $y$, as compared to \textit{e.g.} the binned representations widely used in the literature~\cite{Dolgov:1997mb,Mangano:2005cc,Hannestad:2012ky,Binder:2017rgn}. This choice potentially limits the expressivity of the distribution function, but allows for a continuous representation at all momenta. By contrast, a binned approach would be unable to resolve features smaller than the momentum bin width. A good parameterisation is one which uses a small number of parameters whilst remaining sufficiently flexible to express the exact solution to a given precision. At the same time, the parameterisation should allow us to efficiently evaluate the Boltzmann equation, in particular the collision operator. Continuous ansätze with linear dependence on the fitted parameters were considered earlier~\cite{Esposito:2000hi,Mangano:2001iu}. Here we will focus on a nonlinear distribution function ansatz which is inspired by the Bose-Einstein and Fermi-Dirac equilibrium solutions.

\subsubsection*{Factorised ansatz}
We begin by factorising the distribution function into a normalisation factor and the shape function, $p(y)$, as
\begin{equation} \label{eq:distribution-function}
    f (y) = \frac{4\pi^2E}{gy^2} \eta \cdot p (y),\qquad \eta = g\int \dd y\,\frac{y^2}{4\pi^2E}f (y),\qquad \int \dd y\, p(y)=1,
\end{equation}
where here and throughout the remainder of Section~\ref{sec:NBEs} we will suppress explicit species labels on quantities unless they are required for clarity.
The shape function is a normalised probability density that can be sampled, $y\sim p(y)$, which is essential to efficiently evaluate the collision integral, see Section~\ref{sec:collision}. The normalisation factor consists of a kinematic prefactor, $4\pi^2 E/(gy^2)$, and the moment $\eta$. This choice is particularly convenient for evaluating phase space integrals over the distribution function and a test function $O$ with generic phase space dependence, as in the collision integral, where the kinematic prefactor cancels and we obtain a constant importance sampling weight
\begin{equation}\label{eq:optimal-sampling}
    g\int \dd\Pi\, f(y) O(y)= \eta \int\frac{\dd\Omega}{4\pi}\,\dd y\, p(y) O(y)= \eta\, \mathbb{E}_{y\sim p(y), \Omega\sim \mathcal{U}(S^2)}[O].
\end{equation}
Here, $\Omega \sim \mathcal{U}(S^2)$ denotes angles uniformly sampled from the unit sphere.

In many scenarios, the shape of the distribution function is close to the equilibrium shape, \textit{i.e.} the Bose-Einstein distribution for bosons or the Fermi-Dirac distribution for fermions. In terms of the rescaled kinetic energy, $\varepsilon = (\sqrt{y^2+m^2}-m)/T$, the equilibrium distribution functions are
\begin{align}\label{eq:f_eq}
    f^\mathrm{eq}(y) &= \frac{1}{e^{\varepsilon +(m-\mu)/T} - \kappa} = \sum_{k=1}^\infty \kappa^{k+1} e^{-k(m-\mu)/T}e^{-k\varepsilon},
\end{align}
with $T$ the temperature, $\mu$ the chemical potential, and $\kappa = +1$ for bosons, and $\kappa=-1$ for fermions. It follows that at equilibrium, the shape function in our factorised ansatz of~\eqref{eq:distribution-function} is
\begin{align}\label{eq:p_eq}
    p^\mathrm{eq}(y) &= \frac{gT^2}{4\pi^2\eta^\mathrm{eq}}\sum_{k=1}^\infty \kappa^{k+1} \sqrt{\varepsilon(\varepsilon + 2m/T)} e^{-k(m-\mu)/T} e^{-k\varepsilon}\cdot \frac{y}{ET},\notag\\
    \quad \eta^\mathrm{eq} &= g\frac{mT}{4\pi^2}\sum_{k=1}^\infty \kappa^{k+1} \frac{e^{k\mu /T}}{k}K_1(km/T).
\end{align}
The factor $\dd\varepsilon /\dd y=y/(ET)$ keeps the density normalised after the change of variables. For massless bosons, and in the non-relativistic limit, this reduces to a weighted sum of gamma distributions,
\begin{equation}\label{eq:p_limits}
    p^\mathrm{eq}(y) = \frac{y}{ET} \cdot  \begin{cases}
        \frac{6}{\pi^2}\sum_{k=1}^\infty \frac{1}{k^2} \gamma (\varepsilon |2,k), &\quad \text{massless boson}, \\
        \gamma (\varepsilon | \frac{3}{2},1), & \quad \text{non-relativistic},
    \end{cases}
\end{equation}
where the gamma distribution is defined as
\begin{equation}
    \gamma (\varepsilon  |\alpha, \lambda ) =  \frac{\lambda}{\Gamma (\alpha )}(\lambda \varepsilon)^{\alpha -1} e^{-\lambda \varepsilon}.
\end{equation}
For massive bosons, the square root term appearing in~\eqref{eq:p_eq} means that there is no exact gamma mixture parameterisation. However, one can rewrite the square root as a mixture of $\gamma (\varepsilon |2,k)$ and $\gamma (\varepsilon |3/2,k)$ components and a bounded envelope function $A(\varepsilon )$ and use rejection sampling to draw from the equilibrium distribution~\cite{Canfield:1987}:
\begin{equation}
    \sqrt{\varepsilon (\varepsilon + 2m/T)} = (\varepsilon + \sqrt{2\varepsilon m/T})A(\varepsilon ),\qquad A(\varepsilon )=\frac{\sqrt{\varepsilon+2m/T}}{\sqrt{\varepsilon}+\sqrt{2m/T}}\in \left[\frac{1}{\sqrt{2}},1\right].
\end{equation}

\begin{figure}
    \centering
    \includegraphics[width=0.49\linewidth,page=1]{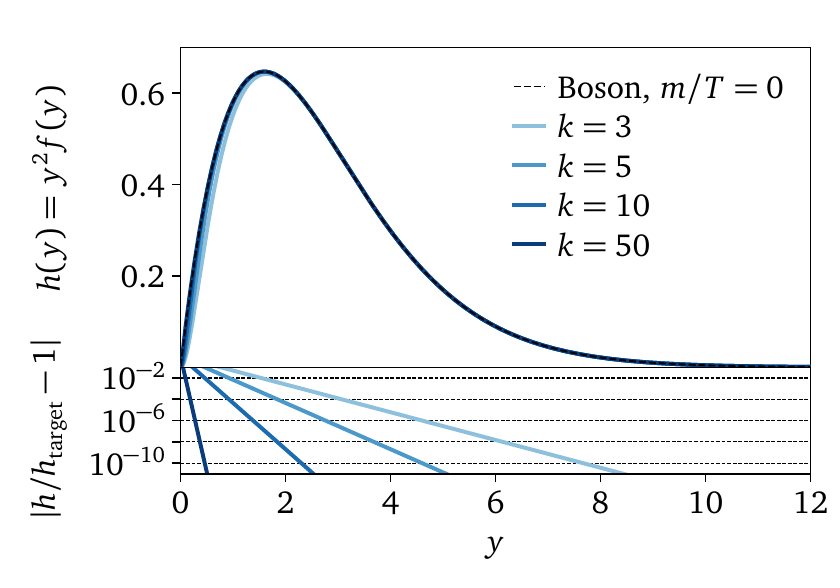}
    \includegraphics[width=0.49\linewidth,page=1]{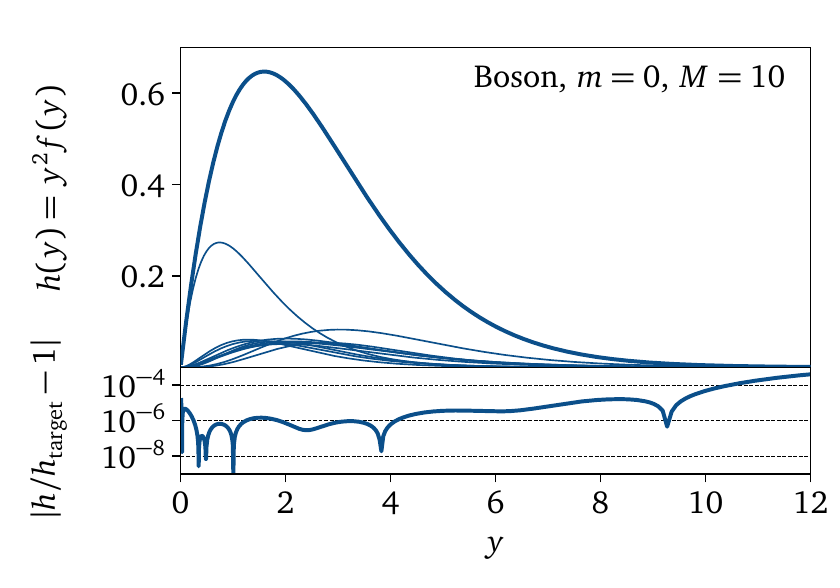}
    \includegraphics[width=0.49\linewidth,page=1]{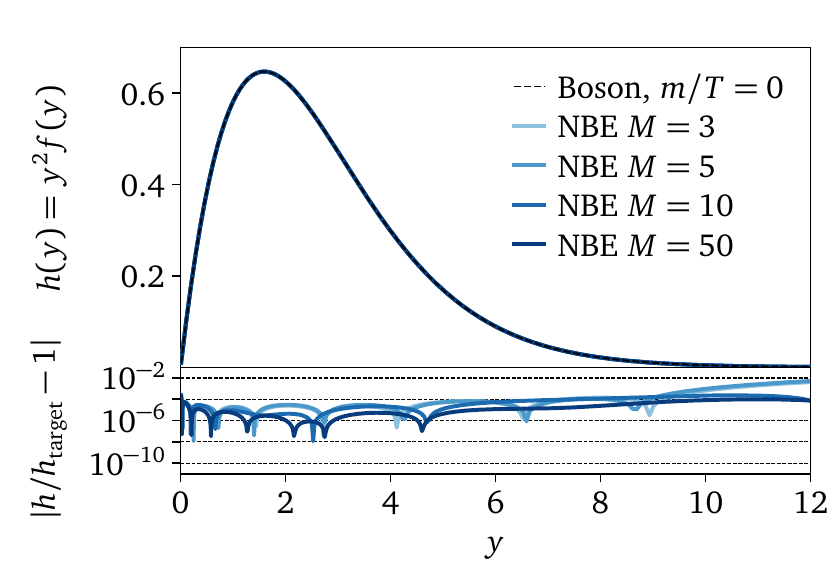}
    \includegraphics[width=0.49\linewidth,page=1]{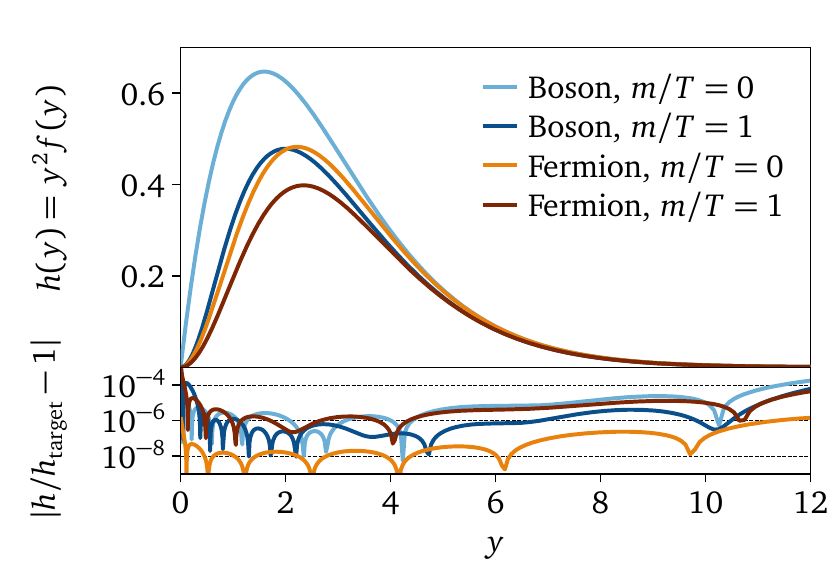}
    \caption{Top left: Convergence of the massless Bose-Einstein distribution series of \eqref{eq:p_eq} with $k$ terms. Top right: Mixture components of a learned massless Bose-Einstein distribution. Bottom left: Learned massless Bose-Einstein distribution for different numbers of mixture components, $M$. Bottom right: Learned distribution functions of massless and massive bosons and fermions for $M=50$ mixture components. In each case, we show $h(y) = y^2 f(y)$ alongside the absolute value of its relative deviation from the target distribution.}
    \label{fig:f_expressivity}
\end{figure}

As demonstrated in Figure~\ref{fig:f_expressivity}, the bosonic series using the analytic weights and shape parameters converges slowly for small momenta, in practice requiring 100 or more terms to achieve high precision globally. However, similar expressions can be evaluated and sampled efficiently, and so motivate our ansatz for the bosonic density as a weighted sum of gamma distributions, the \textit{gamma mixture}:
\begin{equation} \label{eq:gamma-mixture}
    p(y) = \frac{y}{ET} \sum_{m=1}^M w_m\gamma \left( \varepsilon | \alpha_m, \lambda_m\right),
\end{equation}
with $w_m$, $\alpha_m$, and $\lambda_m$ arbitrary mixture weights and shape parameters. Together, \eqref{eq:distribution-function} and \eqref{eq:gamma-mixture} form our parameterisation of the distribution function for bosons and non-relativistic particles.

Fermions present a slightly different challenge, as their distribution functions must satisfy the Pauli exclusion principle, $f(y)\le 1$. To enforce this constraint, we parameterise fermionic distribution functions using an unconstrained \textit{bosonic} distribution function $f_0(y)$,
\begin{equation}\label{eq:fermions-distribution-function}
    f(y) = \frac{f_0(y)}{1+f_0(y)}\in [0, 1],\quad p(y) = \frac{1}{\mathcal{N}}\frac{1}{1+f_0(y)}p_0(y),\quad \mathcal{N}=\int \dd y\, \frac{1}{1+f_0(y)}p_0(y),
\end{equation}
with $p_0(y)$ the corresponding bosonic shape function. To sample from $p(y)$, we first sample proposals from $p_0(y)$ and then accept each proposal with probability $1/(1+f_0(y))$. The Fermi-Dirac distribution can be expressed in terms of gamma distributions through the unconstrained bosonic distribution
\begin{equation}\label{eq:fermion_equilibrium}
    f_0^\mathrm{eq}(y) = e^{-(E-\mu)/T} = e^{-(m-\mu)/T}\gamma (\varepsilon |1,1),\qquad p_0^\mathrm{eq}(y)\big|_{m=0} = \frac{1}{T}\gamma (\varepsilon |2,1).
\end{equation}
The acceptance rate in the limit $m = \mu = 0$ is therefore $\mathcal{N}=\pi^2/12\simeq 0.8$, such that we only require $\sim 25\%$ more sampling steps than bosons in the corresponding limit. For non-relativistic fermions with $m - \mu \gg T$, the occupation numbers become small and the acceptance rate tends to one.

On occasion, we will also require moments of the distribution function beyond those with the Lorentz-invariant phase space measure. We therefore extend the approach for optimal phase space integrals of distribution functions given in \eqref{eq:optimal-sampling} to include the general energy measure $\dd^3y\, E^{\ell -1}$ by defining the family of $\ell$-skewed densities
\begin{equation}\label{eq:skewed-density}
    p_\ell (y) = \frac{E^\ell}{\mathbb{E}_{y\sim p(y)}[E^\ell]} p(y),
\end{equation}
with $\ell \in \mathbb{N}$. We use this approach to sample the test momenta, $y$, and evaluate the Boltzmann equation in Section~\ref{sec:training}, where the fit function $h(y)=y^2f(y)$ corresponds to the integration measure with $\ell=1$. Importantly, the skewed density $p_\ell (y)$ is itself a sum of gamma mixture distributions for any $\ell\in\mathbb{N}$, which follows from
\begin{equation}
    E\gamma (\varepsilon |\alpha, \lambda )=m\gamma (\varepsilon |\alpha,\lambda )+T\frac{\Gamma (\alpha+1)}{\Gamma (\alpha)\lambda} \gamma(\varepsilon |\alpha+1 ,\lambda),
\end{equation}
allowing us to sample from any $p_\ell$ efficiently.

\subsubsection*{Distribution function moments}
We now discuss how to efficiently evaluate the expectation values for the gamma mixture parameterisation of \eqref{eq:gamma-mixture}. Starting from the neural distribution function ansatz of \eqref{eq:distribution-function}, moments of the distribution function can be efficiently evaluated as expectation values of the normalised density,
\begin{equation}
    \langle O\rangle_f = g \int \frac{d^3y}{(2\pi)^3} f(y) O(y) = \begin{cases}
        2\eta \mathbb{E}_{y\sim p(y)}[E O], &\quad \text{bosons}, \\
        2\eta_0 \mathbb{E}_{y\sim p_0(y)}\left[\frac{E O}{1+f_0}\right], &\quad \text{fermions}.
    \end{cases}
\end{equation}
To obtain the result for fermions, we have inserted the relations $p=p_0/\mathcal{N}(1+f_0)$ and $\eta = \mathcal{N}\eta_0$ from \eqref{eq:fermions-distribution-function}. Next, inserting the gamma distribution ansatz of~\eqref{eq:gamma-mixture} and using the relation for polynomial moments of the gamma distribution, we obtain expectation values for test functions of the form $O(y)=\varepsilon (y)^q$, $q\in\mathbb{N}$,
\begin{equation}
    \mathbb{E}_{y\sim p(y)}[\varepsilon (y)^q] = \sum_{m=1}^M w_m \int \dd\varepsilon\, \varepsilon^q \gamma (\varepsilon |\alpha_m,\lambda_m) = \sum_{m=1}^M w_m \frac{1}{\lambda_m^q}\frac{\Gamma (\alpha_m+q)}{\Gamma (\alpha_m)}.
\end{equation}
For general functions $O(y)$, and for fermion moments which involve the factor $1/(1+f_0)$, we instead use Gauss-Laguerre quadrature with $N_\mathrm{quad}$ nodes $t_i$ and weights $v_i$, such that
\begin{equation}
    \int_0^\infty\dd t\, e^{-t}O(t)\simeq \sum_i v_i O(t_i).
\end{equation}
Substituting $r_m=\lambda_m\varepsilon$ for each mixture component, we obtain
\begin{align}
    \mathbb{E}_{y\sim p(y)}[O(y)] &= \sum_{m=1}^M w_m \frac{\lambda_m^{\alpha_m}}{\Gamma (\alpha_m)}\int \dd\varepsilon\, O(y(\varepsilon ))\varepsilon^{\alpha_m-1}e^{-\lambda_m\varepsilon},\notag\\
    &= \sum_{m=1}^M \frac{w_m}{\Gamma (\alpha_m)}\int \dd r_m\, O(y(r_m/\lambda_m)) r_m^{\alpha_m-1}e^{-r_m},\notag\\
    &\simeq \sum_{m=1}^M \frac{w_m}{\Gamma (\alpha_m)} \sum_{i=1}^{N_\mathrm{quad}} v_i O(y(t_i/\lambda_m))t_i^{\alpha_m-1}.
\end{align}
The kinematic factor $y=T\sqrt{\varepsilon (\varepsilon +2m/T)}$ has a $\sqrt{\varepsilon}$ branch point at $\varepsilon=0$ for non-vanishing masses, which slows the convergence of this approach. We avoid this by making the substitution $t=u^2$ to obtain 
\begin{equation}
    \int_0^\infty \dd t\,e^{-t}O(t) = \int_0^\infty \dd u \,2u\, e^{-u^2}O(u^2),
\end{equation} 
and evaluate this integral at the positive nodes $u_i=\sqrt{t_i}$ with the corresponding weights $v_i^H=v_i/(2u_i)$ of a $2N_\mathrm{quad}$-point Gauss-Hermite quadrature. In practice, we use Gauss-Laguerre for small masses and Gauss-Hermite for large masses, with a tuned transition at $m/T=0.1$.

\subsubsection*{Neural network parameterisation}
For our neural distribution function ansatz, the invariant density $\eta$ and mixture parameters $(w_m, \alpha_m, \lambda_m)_{m=1}^M$ fully specify the distribution function. Accounting for the mixture normalisation constraint, $\sum_{m=1}^M w_m=1$, this parameterisation has $3M$ independent parameters, which we collectively denote using $\Theta$. This parameter set can either be optimised directly or predicted by a neural network with weights $\theta$, which takes a set of physical parameters, $\xi$, as inputs,
\begin{equation}\label{eq:Theta}
    \Theta = \left\{\eta, (w_m, \alpha_m, \lambda_m)_{m=1}^M \right\} = \mathrm{NN}(\xi; \theta).
\end{equation}
We write $f(y;\Theta)$ and $p(y|\Theta )$ to highlight the dependence on the parameters $\Theta$, and use $M=50$ throughout, unless otherwise stated. The same framework can be used to describe equilibrium distributions, where only the temperature and chemical potential are kept as free parameters in place of the mixture weights, \textit{i.e.} $\Theta =\{T,\mu\}$ or $\Theta = \{\mu\}$. Other quantities can be added in the same way to the set of optimised parameters.

We use standard fully connected neural networks with tanh activations and between 5,000 and 200,000 parameters, depending on the complexity of the problem. Given a set of $3M$ unconstrained network outputs, $l_{i,m}\in \mathbb{R}$, with $i=1,2,3$ and $m=1,\dots ,M$, we construct the parameterisation $\Theta$ of \eqref{eq:Theta} as
\begin{align}
    \eta = \eta^\mathrm{eq}\left(\frac{1}{M}\sum_{k=1}^M e^{l_{1,k}}\right),\quad w_m = \frac{e^{l_{1,m}}}{\sum_{k=1}^M e^{l_{1,k}}},\quad 
    \alpha_m = 1+\frac{\log (1+e^{5l_{2,m}})}{\log 2},\quad \lambda_m = e^{l_{3,m}}.
\end{align}
This choice enforces the correct parameter ranges and yields a reliable initialisation for $l_{i,m}\sim 0$, but can be supplemented by $\mathcal{O}(1)$ factors to improve numerical convergence. This parameterisation works best for applications where particles remain close to equilibrium, such that the invariant density $\eta$ remains close to its equilibrium value, $\eta^\mathrm{eq}$, but is less effective following decoupling. Post decoupling, the comoving number density remains constant, such that $\eta \simeq n/2m \sim x^{-1}$ whilst $\eta^\mathrm{eq}$ becomes exponentially suppressed. Consequently, the network must learn an exponentially growing correction to the equilibrium density. For such scenarios, we instead add an additional network output $l_*$ and parameterise the invariant density in terms of the initial number density $n_0$,
\begin{equation}\label{eq:eta_freezeout}
    \eta = \frac{n_0}{2\mathbb{E}_{y\sim p(y)}[E]} e^{l_*}.
\end{equation}
Inserting this expression into the zeroth energy moment of the distribution function, we recover $n = n_0 e^{l_*}$, such that the network need only predict a small quantity following decoupling, rather than one which grows exponentially in time. We use this $\eta$ parameterisation for bosons and classical particles, and for fermions we use it to parameterise $\eta_0$ in the unconstrained partner.

We study the expressivity of the neural distribution function parameterisation introduced above by fitting it to fermionic and bosonic equilibrium distributions, using the training algorithm described in Section~\ref{sec:training}. First, we show the individual components of \eqref{eq:gamma-mixture} for an $M=10$ mixture in the top right panel of Figure~\ref{fig:f_expressivity}. Remarkably, the sum of just ten components matches the target with $10^{-6}$ relative precision in the bulk of the distribution. In the bottom left panel of Figure~\ref{fig:f_expressivity}, we instead vary the number of mixture components, and find that whilst the precision is significantly worse for $M=3$, it does not significantly improve when going beyond $M=10$. This is because beyond this point, the precision of the fit is limited by numerical noise, as we will discuss in Section~\ref{sec:training}. In the bottom right panel of Figure~\ref{fig:f_expressivity} we show learned distribution functions for massive and massless bosons and fermions, and find that the fitted distribution functions match the target to a relative precision of $10^{-6}$ or better in the bulk for all cases. For the massless fermion case, the relative precision improves to $10^{-8}$, as a single mixture component is sufficient to represent the distribution function, as per \eqref{eq:fermion_equilibrium}. We will encounter more challenging distribution function shapes in the training algorithm discussion in Section~\ref{sec:training}, as well as in the physics studies in Sections~\ref{sec:neff},~\ref{sec:leptogenesis},~\ref{sec:dm_production}.

\subsection{Collision operator}
\label{sec:collision}

The collision operator quantifies the net change in the particle distribution function at a given momentum due to microscopic interactions between species, such as scatterings and decays. Following Section~\ref{sec:introduction}, the general expression is
\begin{align}
    \mathcal{C}^{(a)}[f] = \frac{1}{2E_1 g_a^\mathrm{sum}}\sum_{k\in \text{proc.}}\int \dd\Phi_{k\setminus 1}|\mathcal{M}_k|^2 \Lambda_k[f].
\end{align}
In practice, evaluating the collision operator is typically the computational bottleneck in Boltzmann equation solvers. Counting the number of integration variables in the phase space measure, \eqref{eq:dphi_n}, for an $n$-particle process, we find that the collision operator is in general a $d=3n-7$-dimensional integral, where $n$ counts both the initial and final state particles. For example, $d=2$ for $1\leftrightarrow 2$ processes, rising to $d=5$ for $2\leftrightarrow 2$ processes, and $d=8$ for $2\leftrightarrow 3$ processes. For simple processes, the dimensionality can often be reduced with analytic simplifications. Consequently, Boltzmann solvers typically focus on problems with up to $2\leftrightarrow 2$ processes, such that the collision operator is sufficiently low-dimensional to be evaluated efficiently using quadrature~\cite{Mangano:2005cc,deSalas:2016ztq,Hahn-Woernle:2009jyb,Bennett:2020zkv,Froustey:2020mcq}. However, the computational cost of quadrature integration scales as $N^d$ for $N$ evaluation points per dimension and an integral of dimension $d$, making this approach impractical for $d\gtrsim 5$. In this section we discuss Monte Carlo integration as an alternative to quadrature for collision integral evaluation, and its implementation in NBEs.

\subsubsection*{Monte Carlo integration}
Unlike quadrature, Monte Carlo integration avoids the curse of dimensionality by introducing a proposal distribution $p$ that has high density in regions where the integrand is large, and low density where the integrand is low. For a multi-dimensional integral with integrand $O$ and variables $u$, Monte Carlo integration yields the integral estimate $\hat I$ with standard deviation $\hat\sigma_I$ based on $N$ integrand samples:
\begin{align}\label{eq:mc-integration}
    I = \int \dd u\, O(u) = \mathbb{E}_{u\sim p(u)}\left[\frac{O(u)}{p(u)}\right] &\simeq \hat I = \frac{1}{N}\sum_{i=1}^N \frac{O(u_i)}{p(u_i)},\notag\\
    \sigma_I^2 = \frac{1}{N}\mathrm{Var}_{u\sim p(u)}\left[\frac{O(u)}{p(u)}\right] &\simeq \hat\sigma_I^2 = \frac{1}{N(N-1)}\sum_{i=1}^N\left( \frac{O(u_i)}{p(u_i)} - \hat I\right)^2.
\end{align}
Below, we develop the formalism in terms of the exact expectation value and variance for simplicity, whereas the implementation evaluates the estimates defined above. The variance of the Monte Carlo weights, $\mathrm{Var}_{u\sim p(u)}[O(u)/p(u)]$, is a property of the proposal distribution and independent of the number of samples, $N$. For a non-negative integrand, the perfect proposal distribution is therefore that which matches the shape of the integrand exactly, $p(u) = O(u)/I$, such that the variance vanishes. More generally, the computational cost of Monte Carlo integration scales with the number of samples, $N$, whilst the statistical uncertainty, $\sigma_I$, scales as $1/\sqrt{N}$. Importantly, the constant of proportionality in the variance is directly determined by the variance of the Monte Carlo weights, which in turn depends on the choice of proposal distribution. As such, a suitable choice of proposal distribution can significantly improve the precision of the integral at fixed $N$, and allow us to better perform complex integrals.
The NBE framework therefore uses Monte Carlo integration to evaluate the collision operator:
\begin{align}\label{eq:collision_mc}
    \mathcal{C}^{(a)}[f] &= \frac{1}{2E_1 g_a^\mathrm{sum}} \sum_{k\in \text{proc.}}\mathbb{E}_{\hat\Omega_1,\vec y_2,\dots ,\vec y_n\sim p_k(\hat \Omega_1, \vec y_2,\dots ,\vec y_n)}\left[w_{\mathrm{ps},k} |\mathcal{M}_k|^2 \Lambda_k[f]\right],
\end{align}
where the phase space weight $w_{\mathrm{ps},k}$ captures  the phase space measure factors that are not included in the proposal distribution, $p_k(\hat\Omega_1, \vec y_2,\dots ,\vec y_n)$. We choose the proposal distribution on a process-by-process basis in order to minimise the variance of the corresponding Monte Carlo weights. Additionally, to allocate resources efficiently, we use more samples for processes with a larger variance in their Monte Carlo weights. For a total sample budget $N_\mathrm{tot}$, and using $\sigma_k$ to denote the standard deviation of the Monte Carlo weights for process $k$, the optimal sample allocation per process $N_k$ is
\begin{equation}
    N_k = \frac{\sigma_k}{\sum_{k'\in \text{proc.}}\sigma_{k'}} N_\mathrm{tot}.
\end{equation}
In practice, we use the standard deviations from the previous time step in the time evolution algorithm of Section~\ref{sec:training}.

\subsubsection*{Phase space generation}
We now discuss how to construct process-specific proposal distributions $p_k(\hat\Omega_1, \vec y_2,\dots \vec y_n)$ to efficiently evaluate the collision operator in~\eqref{eq:collision_mc}, starting with a discussion of event generators for particle colliders~\cite{Buckley:2011ms}, such as \texttt{MadGraph}~\cite{Argyropoulos:2026dte} and \texttt{Sherpa}~\cite{Sherpa:2024mfk}, that solve the related task of evaluating phase space integrals over the matrix element for a given initial state,
\begin{equation}\label{eq:phasespace-lhc}
    \int d\Phi_k |\mathcal{M}_k|^2 = \mathbb{E}_{\vec y_1, \dots \vec y_n\sim p_k(\vec y_1,\dots \vec y_n)}\left[w_{\mathrm{ps},k}|\mathcal{M}_k|^2\right].
\end{equation}
Event generators draw uniform random numbers on the unit hypercube, $u\sim \mathcal{U}([0,1]^{3n-4})$, and then use so-called phase space mappings to turn these random numbers into events that satisfy momentum conservation and on-shell conditions, specified by a list of final state four-momenta $Y_1,\dots Y_n$~\cite{Kleiss:1985gy,Papadopoulos:2000tt,Maltoni:2002qb}. The centre-of-mass energy and boost of the event are fixed by the total four-momentum of the incoming particles, $Y_\mathrm{tot} =\sum_{i=1}^n Y_i$. In addition to the final state four-momenta, the phase space mapping returns the weight $w_{\mathrm{ps},k}$, which accounts for the Jacobian associated with the unit hypercube transformation, which also depends on the final state particle masses. For an $n$-particle final state, the mappings therefore take the form
\begin{equation}\label{eq:phase-space-mapping}
    (Y_i)_{i=1}^n, w_{\mathrm{ps},k} = \mathrm{PhaseSpaceMapping}\left(u; Y_\mathrm{tot}, (m_i)_{i=1}^n\right).
\end{equation}
To further improve the proposal distribution, we can use multiple mappings for a single matrix element, with contributions to the matrix element grouped by similarity to approximate the leading features of the squared matrix element within each group or channel~\cite{Kleiss:1994qy}. In addition to this physics-inspired transformation, the unit hypercube variable $u$ can be further transformed with learned mappings such as VEGAS~\cite{Lepage:1977sw,Lepage:2020tgj} or generative networks such as normalising flows~\cite{Bothmann:2020ywa,Gao:2020zvv}. Our NBE implementation uses \texttt{MadSpace}~\cite{Heimel:2026hgp} for phase space mappings and \texttt{MadNIS}~\cite{Heimel:2022wyj,Heimel:2023ngj,Heimel:2026uiv} for the normalising flow refinement.

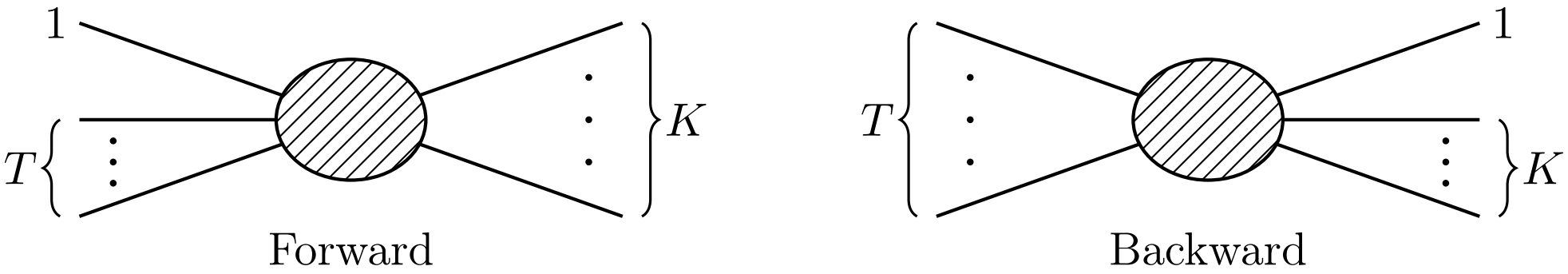
\begin{figure}[tb]
  \centering
  \begin{tikzpicture}[
    font=\normalsize,
    >={Triangle[length=2.1mm, width=2.0mm]},
    every node/.style={inner sep=0pt, outer sep=0pt},
    line/.style={line width=0.8pt},
    brace/.style={line width=0.6pt, decorate, decoration={brace, amplitude=4pt}},
    left label/.style={anchor=east},
    right label/.style={anchor=west},
    mirrored/.style={xscale=-1, left label/.style={anchor=west},
      right label/.style={anchor=east}, brace/.append style={decoration={mirror}}},
  ]
  \def\xe{2.25}
  \def\xd{1.97}
  \def\ya{0.8}
  \def\diagram#1#2#3#4#5{%
    \begin{scope}[shift={(#1,0)}, #2]
      \draw[line] (-\xe,\ya) -- (\xe,-\ya) (-\xe,-\ya) -- (\xe,\ya) (-\xe,0) -- (0,0);
      \foreach \t in {0.25,0.5,0.75} {
        \fill (-\xd,{-\t*\ya*\xd/\xe}) circle[radius=0.8pt];
        \fill (\xd,{(1-2*\t)*\ya*\xd/\xe}) circle[radius=0.8pt];
      }
      \draw[brace] (-\xe-0.16,-\ya) -- (-\xe-0.16,0);
      \draw[brace] (\xe+0.16,\ya) -- (\xe+0.16,-\ya);
      \node[left label] at (-\xe-0.1,\ya) {$1$};
      \node[left label] at (-\xe-0.35,-\ya/2) {#3};
      \node[right label] at (\xe+0.35,0) {#4};
      \node[anchor=base] at (0,-1.2) {#5};
    \end{scope}
    \begin{scope}[shift={(#1,0)}]
      \fill[white] (0,0) ellipse[x radius=0.62, y radius=0.5];
      \clip (0,0) ellipse[x radius=0.62, y radius=0.5];
      \foreach \s in {-1.2,-1.05,...,1.2}
        \draw[line width=0.4pt] (\s-0.6,-0.6) -- (\s+0.6,0.6);
    \end{scope}
    \draw[line] (#1,0) ellipse[x radius=0.62, y radius=0.5];
  }
  \diagram{-3.55}{}{$T$}{$K$}{Forward}
  \diagram{3.55}{mirrored}{$K$}{$T$}{Backward}
\end{tikzpicture}%
  \caption{Application of Algorithm~\ref{alg:collision-sampling} to processes with the observed momentum in the ingoing (left) or outgoing (right) state, corresponding to the forward and backward terms in the collision operator. We use $T$ and $K$ in turn to denote the index sets of particles generated with the thermal and kinematic approach. In both cases, we evaluate the gain and loss terms for each event.}
  \label{fig:forward_backward}
\end{figure}

Evaluating the collision integral requires an extension of this workflow that also generates the initial state of the event and accounts for the statistical factor $\Lambda_k[f]$ in the phase space generation. In particular, as $\Lambda_k[f]$ depends on differences between distribution functions, it can take both positive and negative values. We propose a general approach in Algorithm~\ref{alg:collision-sampling} that generates events with corresponding weights for a given channel, starting from the observed momentum $y_1$ in $\mathcal{C}^{(a)}[f](y_1)$, as well as the physical parameters $\xi$ for the neural distribution functions in \eqref{eq:Theta}. Channels $(T,K)$ divide the remaining particles in the event into a thermal group, specified by a set of indices $T$, and a kinematic group, specified by a set of indices $K$. Thermal particles are generated using the distribution function density $p_i(y_i|\xi)$ of \eqref{eq:distribution-function}, whereas kinematic particles are generated using the phase space mappings discussed above. We note that the term `thermal' here does not mean that the corresponding particles are in thermal equilibrium. Distinguishing between thermal and kinematic particles allows us to apply the algorithm to a wide range of cases. In particular, we can efficiently sample phase space configurations in which the observed particle is either in the initial or final state, as demonstrated in Figure~\ref{fig:forward_backward}.

\begin{algorithm}[tb]
  \caption{Phase space generation for a single channel $(T, K)$ at fixed momentum $y_1$.}
  \label{alg:collision-sampling}
  \begin{algorithmic}[1]
    \Require $y_1$, condition $\xi$, thermal indices $T$ ($|T|\ge 1$), kinematic indices $K$ ($|K|\ge 2$)
    \State $y_i \sim p_i(\,\cdot \mid \xi)$, $q_i\gets p_i(y_i|\xi)$ for $i\in T$ \Comment{sample thermal momenta}
    \State $\hat\Omega_i \sim \mathcal U(S^2)$ for $i\in T$ \Comment{sample thermal directions}
    \State $\phi_1\sim \mathcal{U}[0,2\pi]$, $u_s\sim \mathcal{U}[0,1]$ \Comment{sample observed momentum direction}
    \State $u_K \sim \mathcal{U}\big([0,1]^{3|K|-4}\big)$ \Comment{sample kinematic configuration}
    \If{neural importance sampling}
      \State $u,\, J_{\rm enc} \gets \operatorname{ToUnitCube}((y_i, \hat\Omega_i)_{i\in T}, \phi_1, u_s, u_K)$
      \State $u,\, J_{\rm flow} \gets \operatorname{Flow}(u \mid y_1, \xi)$
      \State $((y_i, \hat\Omega_i)_{i\in T},\, \phi_1, u_s, u_K),\, J_{\rm dec} \gets \operatorname{ToUnitCube}^{-1}(u)$
    \Else
      \State $J_{\rm enc},\, J_{\rm flow},\, J_{\rm dec} \gets 1$
    \EndIf
    \State $Y_i\gets (E_i, y_i\hat\Omega_i)$ for $i\in T$, $Y_T\gets \sum_{i\in T}Y_i$ \Comment{build thermal state}
    \State $\zeta \gets (\text{$1$ if index $1$ on $T$ side else $-1$})$
    \State $\cos\theta_1, J_{\cos\theta_1}\gets \mathrm{AngleMapping}(u_s; Y_T, \zeta)$, $Y_1\gets (E_1, y_1\hat\Omega_1)$ \Comment{build observed momentum}
    \State $Y_K\gets Y_T + \zeta Y_1$
    \State $(Y_i)_{i\in K},\, J_K \gets \operatorname{PhaseSpaceMapping}(u_K; Y_K, (m_i)_{i\in K})$
           \Comment{build kinematic state}
    \State $w_\mathrm{ps} \gets J_{\rm enc}\, J_{\rm flow}\, J_{\rm dec}\, J_{\cos\theta_1}\, J_K \prod_{i\in T} y_i^2 / (4\pi^2 E_i q_i)$ \Comment{phase space weight}
    \State \Return $(Y_1, (Y_i)_{i\in T}, (Y_i)_{i\in K};\, w_\mathrm{ps})$
  \end{algorithmic}
\end{algorithm}

Algorithm~\ref{alg:collision-sampling} first generates the properties of the thermal particles by sampling their momenta from the neural distribution function density, $y_i\sim p_i(y_i|\xi)$, and their angles $\phi_i\sim \mathcal{U}[0,2\pi]$ and $\cos\theta_i\sim\mathcal{U}[-1,1]$. We use $\hat\Omega_i$ to denote the unit direction vector, uniformly sampled from the unit sphere $S^2$, giving the spatial momenta $\vec y_i=y_i\hat\Omega_i$ for $i\in T$. For the observed momentum $\vec y_1$, the magnitude $y_1$ is fixed, and we sample the direction $\hat\Omega_1$ in the kinematically allowed range, with $\phi_1\sim\mathcal{U}[0,2\pi]$ and a random variable $u_s\sim \mathcal{U}[0,1]$ that is rescaled to obtain $\cos\theta_1$. Using the total thermal and kinematic four-momenta $Y_T=\sum_{i\in T}Y_i$, $Y_K=\sum_{i\in K}Y_i$, momentum conservation reads $Y_1 + \zeta Y_T=\zeta Y_K$, with $\zeta =1$ if the thermal indices are on the same side of the process as the observed particle and $\zeta=-1$ otherwise. We additionally define the Mandelstam variable of the kinematic particles
\begin{equation}
    s_K = Y_K^2 = \left(Y_1 + \zeta Y_T\right)^2 = m_1^2 + Y_T^2 + 2\zeta \left(E_1 Y_T^0 - y_1|\vec y_T|\cos\theta_1\right)\equiv \bar s_K-\Delta_K\cos\theta_1. 
\end{equation}
The next step is to transform the random variable $u_s\sim\mathcal{U}[0,1]$ into $s_K$ using a transformation suitable for the given process, for instance a linear transformation $s_K=\bar s_K-\Delta_K+2\Delta_K u_s$, from which we extract the angle $\cos\theta_1=(\bar s_K-s_K)/\Delta_K$. We write $\cos\theta_1=\mathrm{AngleMapping}(u_s;Y_T, \zeta)$ for this procedure, which has Jacobian $J_{\cos\theta_1}$. This allows us to construct the observed four-momentum $Y_1$, as well as the total kinematic four-momentum $Y_K$, and use standard phase space mappings to generate the kinematic configuration from the total momentum $Y_K$. In rare cases this algorithm can generate invalid events, for example, those containing particles with negative energies. We set $w_{\mathrm{ps}}=0$ for such events. For valid events, we assemble the phase space weight using contributions from the transformations for $\cos\theta_1$, the kinematic configuration $K$, the thermal configuration, and the phase space measure $\dd\Pi_i=(\dd\Omega_i/4\pi)\,\dd y_i\, y_i^2/(4\pi^2 E_i)$, as
\begin{equation}
    w_\mathrm{ps} = J_{\cos\theta_1}J_K \left(\prod_{i\in T}\frac{1}{p_i(y_i|\xi)}\right) \left(\prod_{i\in T}\frac{y_i^2}{4\pi^2 E_i}\right),
\end{equation}
where $p(y|\xi)$ indicates that the shape function depends on the physical parameters, $\xi$. 
The advantages of sampling thermal particles from their shape functions are now readily apparent: for each thermal particle, the corresponding contribution to the phase space weight cancels the momentum dependence of its distribution function, \textit{i.e.}
$y_i^2/(4\pi^2 E_ip_i(y_i|\xi))\cdot f_i(y_i) = \eta_i/g_i$, as discussed in \eqref{eq:optimal-sampling}. However, the loss term in the statistical factor $\Lambda_k[f]$ contains distribution function factors of incoming particles, whereas the gain term contains distribution function factors of outgoing particles,
\begin{equation}
    \Lambda_k[f] = \prod_{j\in\text{outgoing}}f_j\prod_{i\in\text{incoming}}\tilde f_i - \prod_{i\in\text{incoming}}f_i \prod_{j\in\text{outgoing}}\tilde f_j.
\end{equation}
As such, a single set of thermal particles will generally only have cancellations in either the gain or loss term. For each process, we therefore generate two sets of events, or channels: the forward channel that generates incoming particles as thermal particles ($1T\to K$), to cancel distribution function factors in the loss term, and the backward channel that generates outgoing particles as thermal particles ($T\to 1K$), to cancel distribution function factors in the gain term. However, we evaluate the full integrand $w_{\mathrm{ps},k}|\mathcal{M}_k|^2\Lambda_k[f]$ for each event instead of evaluating the loss and gain terms separately on their respective channels, which improves numerical precision when there are cancellations between the two terms. This generalises the approach of~\cite{Spinner:2026ytq}, where only the forward channel was included. For simplicity, we assign the same number of events to each channel, yielding the effective proposal distribution\footnote{One can choose the relative weight of the two contributions dynamically to reduce the integral uncertainty by up to a factor of $\sqrt{2}$. We leave this refinement for future work.}
\begin{equation}\label{eq:proposal-density}
    p (\hat\Omega_1,\vec y_2,\dots,\vec y_n) = \frac{1}{2}\left(p_{1T\to K}(\hat\Omega_1,\vec y_2,\dots,\vec y_n) + p_{T\to 1K}(\hat\Omega_1,\vec y_2,\dots,\vec y_n)\right).
\end{equation}
In practice, we find that it is often sufficient to include only the forward channel, i.e. $p = p_{1T\to K}$. Algorithm~\ref{alg:collision-sampling} requires at least one thermal index, $|T|\ge 1$, and at least two kinematic indices, $|K|\ge 2$. In cases where $|K|=1$, the invariant mass is fixed to $s_K=m_K^2$, such that the polar angle of the observed momentum $\cos\theta_1$ is fixed. If the observed particle is alone on its side of the process, \textit{i.e.} as the parent of a decay or the product of an inverse decay, we only include the forward channel with $|T|=0$, and no additional work is required to generate thermal particles. We note that this algorithm  can be trivially extended to full events by also sampling the observed momentum in the forward channel $1T\to K$ from the thermal density, $y_1\sim p_1(y_1|\xi)$. The phase space weight $w_\mathrm{ps}$ then includes an additional factor of $y_1^2/(4\pi^2 E_1 p_1(y_1|\xi))$. This yields the distribution of kinematic momenta required for the test momentum generation in Section~\ref{sec:training}.

Neural importance sampling (NIS) allows us to further refine proposal distributions in Monte Carlo integration using a learned transformation. To this end, we first map the sampled quantities to variables on the unit hypercube,
\begin{align}
    \mathrm{ToUnitCube}((y_i, \hat\Omega_i)_{i\in T}, \phi_1, u_s, u_K) &= \Bigg( \left(1-e^{-\varepsilon_i/\mathbb{E}[\varepsilon_i]}, \frac{\phi_i}{2\pi}, \frac{1+\cos\theta_i}{2}\right)_{i\in T},\frac{\phi_1}{2\pi}, u_s, u_K\Bigg),\notag\\
    J_\mathrm{enc} &= \frac{1}{2\pi}\prod_{i\in T}\left(\frac{1}{4\pi}\frac{y_i}{E_i T_i\mathbb{E}[\varepsilon_i]} e^{-\varepsilon_i/\mathbb{E}[\varepsilon_i]}\right).
\end{align}
The unit hypercube representation allows us to conveniently apply learned transformations. In contrast to standard event generators where only a single process is considered, the optimal transformation in our case depends on the momentum $y_1$ as well as the physical parameters, $\xi$. Both $y_1$ and $\xi$ can be supplied as additional inputs to the neural network, which can in turn learn the smooth dependence of the optimal transformation on these variables, whereas a VEGAS fit would have to be repeated for each combination of inputs. We use normalising flows with rational-quadratic splines in the \texttt{MadNIS} implementation~\cite{Heimel:2026uiv}, with a separate flow for each process and channel. In Section~\ref{sec:training} we discuss how the normalising flows are trained alongside the neural distribution functions, with the objective of reducing the Monte Carlo weight variance, and subsequently increasing the collision integral precision.
Finally, we apply the inverse transformation $\mathrm{ToUnitCube}^{-1}$ to obtain the modified event representation in the original coordinates. The Jacobians of the deterministic encoding and decoding as well as the flow transformation contribute to the phase space weight as an extra factor $J_\mathrm{enc}J_\mathrm{flow}J_\mathrm{dec}$ due to the chain rule.

\begin{figure}
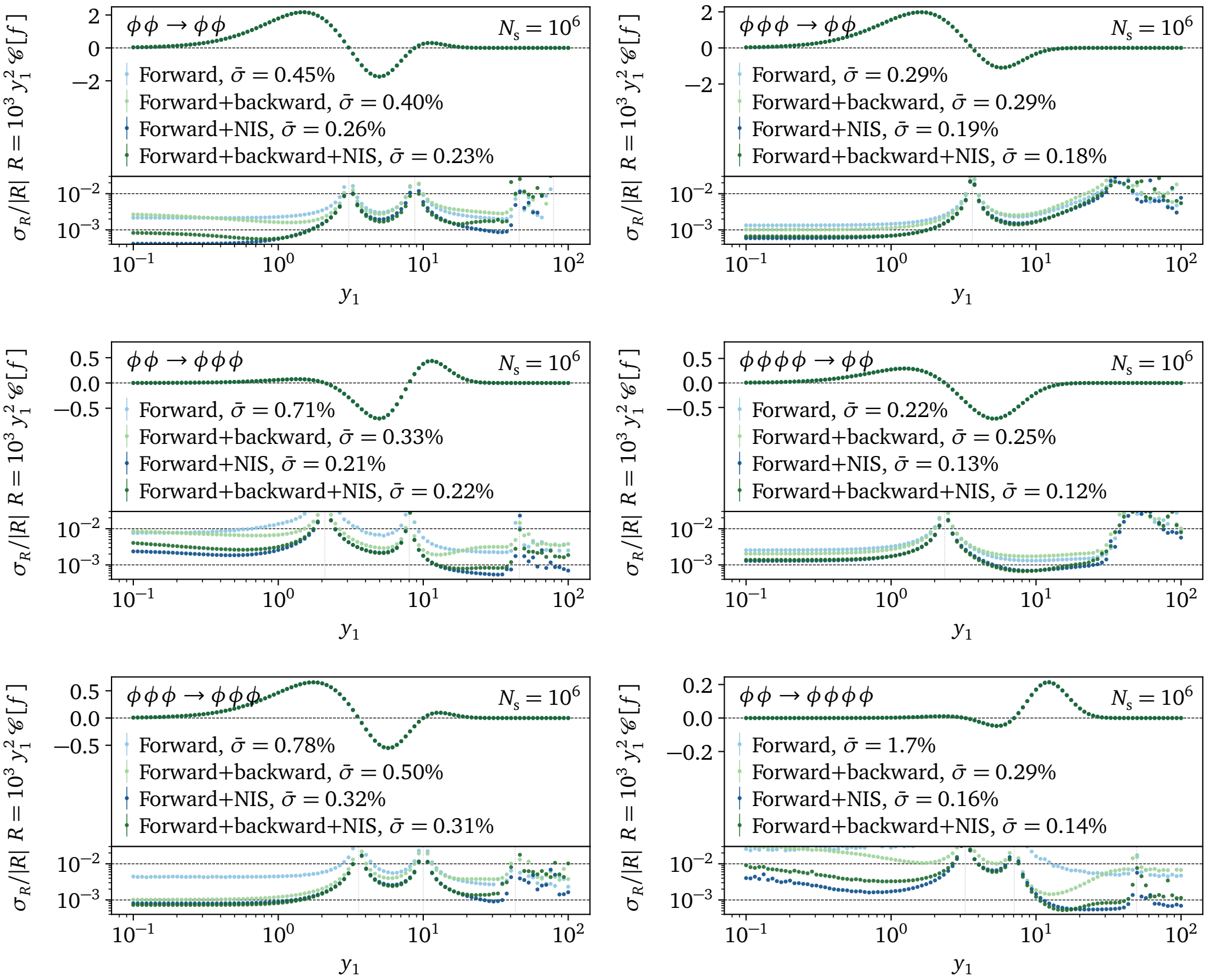

    \centering
    \includegraphics[width=0.45\linewidth,page=3]{figures/best_collision.pdf}
    \includegraphics[width=0.45\linewidth,page=4]{figures/best_collision.pdf}
    \includegraphics[width=0.45\linewidth,page=5]{figures/best_collision.pdf}
    \includegraphics[width=0.45\linewidth,page=6]{figures/best_collision.pdf}
    \includegraphics[width=0.45\linewidth,page=7]{figures/best_collision.pdf}
    \includegraphics[width=0.45\linewidth,page=8]{figures/best_collision.pdf}
    \caption{Rescaled collision integral, $R = 10^3 y_1^2 \mathcal{C}[f](y_1)$, and the relative Monte Carlo uncertainty, $\sigma_R/|R|$, for $\phi^n\to\phi^m$ processes and a non-equilibrium distribution function. In each panel, we compare the different phase space generation options discussed in the text.}
    \label{fig:collision_scaling}
\end{figure}

We now study the properties of this algorithm for collision integral contributions from processes of the type $\phi^n\to \phi^m$, with a constant matrix element and using $f(y)=(e^{(y-3)/2}+1)^{-1}$ as a test distribution function. This study was first performed using the Boltzmann Equation Solver for Thermalization (\texttt{BEST}) phase space generator~\cite{Yoon:2026rce} and then compared with the NBE approach using only the forward channel~\cite{Spinner:2026ytq}. In Figure~\ref{fig:collision_scaling} we show the rescaled collision integral value $R=10^3y^2\mathcal{C}[f]$, as well as the relative Monte Carlo uncertainty $\sigma_R/|R|$ for processes with 4, 5, and 6 particles. For each process, we compare four variants of the approach, using either the forward channel alone, or both channels, in each case with and without NIS refinement. In particular, we find that the backward channel helps for processes with many final state particles as the gain term distribution function factors cancel poorly in the forward channel. Enhancing the forward channel with neural importance sampling increases the precision beyond the forward channel alone, and also achieves higher precision than the two channel approach for these examples. As one might expect, combining the two channel approach with neural importance sampling yields the highest precision. We also note that the integral precision only marginally decreases at higher multiplicity. In general, however, including either the backward channel or neural importance sampling slows down the collision integral evaluation, and so we evaluate whether to include them on a case-by-case basis.

\subsection{Training algorithm}
\label{sec:training}

Given the distribution function parameterisation of Section~\ref{sec:ansatz} and the collision operators of Section~\ref{sec:collision}, we now discuss the algorithm for solving the Boltzmann equation, illustrated in Figure~\ref{fig:overview}. We first introduce the fit function $h(y)=y^2f(y)$ and the rescaled collision operator $s=y^2\mathcal{C}[f]/H$, such that the rescaled Boltzmann equation can be compactly written as
\begin{equation}\label{eq:fit-equation}
    \frac{\partial h}{\partial \log x} = s(h).
\end{equation}
We solve this equation sequentially in time, starting at an initial point $x_\mathrm{init}$ with the network weights $\theta_\mathrm{init}$ pre-trained on an initial distribution function, $f_\mathrm{init}(y)$, and subsequently fitting the network weights $\theta_n$ at each time step, $x_n$, until we arrive at the final point, $x_\mathrm{final}$.\footnote{We find that training the network at all $x$ simultaneously significantly reduces the precision of our method, as it fails to make use of the causal structure of the problem.}
To that end, we write the Boltzmann equation \eqref{eq:fit-equation} for the function $h_m(y)\equiv h(y;\theta_m)$ as an implicit equation for $h_{n+1}$ in terms of the previous solutions $h_n, h_{n-1},\dots$
\begin{align}\label{eq:discretisation}
    s(h_{n+1}) &= \frac{h_{n+1}-A(h_n,h_{n-1},\dots )}{\gamma \Delta_n},\quad \Delta_l=\log x_{l+1}-\log x_l,\\
    \text{Implicit Euler:}\quad A&=h_n,\quad \gamma=1,\notag\\
    \text{BDF-$k$:}\quad A&=\sum_{j=0}^{k-1}\frac{\gamma \Delta_n}{H_j}\left(\prod_{\substack{m=0\\ m\neq j}}^{k-1} \frac{H_m}{H_m-H_j}\right) h_{n-j},\quad
      \gamma=\Big(\sum_{j=0}^{k-1}\frac{\Delta_n}{H_j}\Big)^{-1},\quad
      H_j=\sum_{i=0}^{j}\Delta_{n-i}.\notag
\end{align}
The discretisation scheme $(A, \gamma)$ specifies how previous solutions are included in the equation for $h_{n+1}$, with $(A,\gamma) =(h_n,1)$ corresponding to the implicit Euler method. We find that the backward differentiation formula (BDF) scheme of order $k$, BDF-$k$, improves the accuracy of the evolution, and use BDF-4 by default. This closely resembles the multistep implicit ODE solvers commonly used to solve Boltzmann equations.

\subsubsection*{Fixed-point iteration}
We aim to solve the implicit equation \eqref{eq:discretisation}, or equivalently $0=G(h_{n+1})=h_{n+1}-A-\gamma \Delta_n s(h_{n+1})$, to obtain the parameters $\theta_{n+1}$ in $h_{n+1}(y)=h(y;\theta_{n+1})$. This equation can be solved using iterative updates,
\begin{equation}\label{eq:fixed-point}
    h'_{n+1} = T(h_{n+1}) = h_{n+1}-M^{-1}G(h_{n+1}),
\end{equation}
where the function $M$ controls how quickly the algorithm converges, but leaves the fixed point unchanged. The naive choice of $M=1$, or Picard iteration, becomes unstable for processes deep in equilibrium, where the gain and loss contributions in the collision operator nearly cancel. The optimal choice for the linearised problem is the Newton iteration $M=\partial G/\partial h=1-\gamma \Delta_n \partial s/\partial h$, which requires a derivative of the collision operator with respect to the distribution function, significantly increasing the time and memory requirements of the algorithm and making it effectively intractable. We instead use an efficient approximation of this derivative,
\begin{align}\label{eq:kappa-trick}
    \frac{\partial s_1}{\partial h_1} &= \frac{\partial}{\partial f_1}\frac{1}{2E_1Hg_1^\mathrm{sum}}\sum_{k\in\text{proc.}}\int \dd\Phi_{k\setminus 1}|\mathcal{M}_k|^2\left(\prod_{i\in k_\mathrm{out}}f_i\prod_{j\in k_\mathrm{in}}\tilde f_j-\text{(in$\leftrightarrow$out)}\right),\\
    &= \frac{\partial}{\partial f_1}\frac{1}{2E_1Hg_1^\mathrm{sum}}\sum_{k\in\text{proc.}}\int \dd\Phi_{k\setminus 1}|\mathcal{M}_k|^2\left(\tilde f_1\prod_{i\in k_\mathrm{out}}f_i\prod_{j\in k_\mathrm{in}\setminus 1}\tilde f_j-f_1\text{(in$\leftrightarrow$out)}\right),\notag\\
    &\simeq -\frac{1}{2E_1Hg_1^\mathrm{sum}}\sum_{k\in\text{proc.}}\int\dd\Phi_{k\setminus 1}|\mathcal{M}_k|^2\left(-\kappa_1 \prod_{i\in k_\mathrm{out}}f_i\prod_{j\in k_\mathrm{in}\setminus 1}\tilde f_j+\text{(in$\leftrightarrow$out)}\right) \equiv -\mathcal{D}_1.\notag
\end{align}
In the last step, we retain only the explicit dependence of the statistical factor, $\Lambda_k[f]$, on the distribution function of the observed particle,  $f_1$, neglecting contributions from variations of the distribution functions on the remaining legs. The quantity $\mathcal{D}$ can be evaluated efficiently together with the scaled collision operator $s(h)$ by using the same Monte Carlo samples and simply replacing the statistical factor $\Lambda_k[f]$ with the bracketed expression on the last line of~\eqref{eq:kappa-trick}. The resulting approximation to $\partial s(y)/\partial h(y')$ is exact on the diagonal, $y=y'$. We  additionally set $\mathcal{D} = \max (\mathcal{D}, 0)$ for bosons to avoid the possibly unstable regime $\mathcal{D} <0$. The parameter $\gamma\Delta_n\mathcal{D}(h_{n+1})$ quantifies the stiffness of the system. By inserting $M$ and $G(h_{n+1})$ into \eqref{eq:fixed-point}, we obtain the effective update rule 
\begin{equation}\label{eq:effective-update}
    h'_{n+1} = T(h_{n+1}) = \frac{A + \gamma \Delta_n (s(h_{n+1})+\mathcal{D}(h_{n+1}) h_{n+1})}{1+\gamma \Delta_n \mathcal{D}(h_{n+1})}.
\end{equation}
This relation defines the target function, $h_\mathrm{target}(y)=h'_{n+1}(y)$, which needs to be turned into an update of the network weights, $\theta_{n+1}$. This is done by first sampling a set of test momenta, $y$, and evaluating the corresponding target values. From there, we use the natural gradient algorithm to turn the target in function space into a target in network weight space. This procedure is outlined in Algorithm~\ref{alg:time-step}. The classical approach to solving the Boltzmann equation on a momentum grid emerges as the special case where the test momenta are the grid points and the network weights, $\theta_{n+1}$, correspond to the distribution function values at the grid points. In this case, we simply apply~\eqref{eq:effective-update} directly to update $h_{n+1}(y)$ on the grid, without the need for natural gradient optimisation. However, this approach is not very flexible due to the limited expressivity of a discretised distribution function and a fixed momentum grid, as we discuss in Section~\ref{sec:other_solvers}. 

\begin{algorithm}[tb]
  \caption{Boltzmann solver step $x_n\to x_{n+1}$}
  \label{alg:time-step}
  \begin{algorithmic}[1]
    \Require condition prior $p_\mathrm{prior}(\xi)$, weights from previous steps $\theta_n$, $\theta_{n-1}, \dots$
    \State $\theta_{n+1}\gets \theta_n$ \Comment{warm-start from previous step}
    \Repeat
      \State $\xi_i \sim p_\mathrm{prior}(\xi)$ for $i=1,\dots,B$ \Comment{sample conditions}
      \State $\xi\gets (\xi_1,\dots ,\xi_B)$ \Comment{batched evaluation}
      \State $\Theta_l\gets \mathrm{NN}(\xi; \theta_l)$ for $l=n+1,n,\dots$ \Comment{cache distribution function parameters}
      \For{species $a = 1,\dots,N_\mathrm{species}$} \Comment{update each species independently}
        \State $y \sim p_\mathrm{test}(\,\cdot\, | \Theta_{n+1,a})$ \Comment{sample test momenta}
        \State $s(y),\, \mathcal{D}(y)\gets $ $s(y)$ from Section~\ref{sec:collision}, $\mathcal{D} (y)$ from \eqref{eq:kappa-trick}
        \State $A(y),\, \gamma, \Delta_n \gets$ scheme coefficients from \eqref{eq:discretisation}
        \State $h_\mathrm{target}(y) \gets T(h(y;\Theta_{n+1,a}); s(y), \mathcal{D} (y), A (y), \gamma, \Delta_n)$ from \eqref{eq:effective-update}
        \State $r\gets h(y;\Theta_{n+1,a}) - h_\mathrm{target}(y)$, $w \gets \big[ p_\mathrm{test}(y |\Theta_{n+1,a})\, h(y;\Theta_{n+1,a}) \big]^{-1}$
        \State $J\gets \frac{\partial h(y;\Theta (\theta))}{\partial\theta}\Big\rvert_{\theta=\theta_{n+1,a}}$ using autodiff
        \State $W\gets \mathrm{diag} (w)$, $F\gets J^\top WJ$
        \State $\theta_{n+1,a} \gets \theta_{n+1,a} - F^{-1} J^\top W r$ \Comment{natural-gradient step \eqref{eq:eff-update}}
      \EndFor
    \Until{convergence criterion satisfied}
  \end{algorithmic}
\end{algorithm}

\subsubsection*{Test momentum generation}
The test momenta, $y$, should ideally be chosen to maximise the information gained about the shape of the target function, $h'_{n+1}(y)$. The naive choice is to sample momenta from the density defined by the target function, \textit{i.e.} the skewed density $p_{\ell = 1}(y)$ defined in \eqref{eq:skewed-density}, with $h(y) = (4\pi^2/g) \mathbb{E}_{y\sim p(y)}[E]\, \eta\, p_{\ell=1}(y)$.\footnote{We note that using the unskewed density, $p_{\ell=0}(y)$, gives worse results with $h=y^2f$ as the fit function, in particular for massless particles.} This approach probes $h(y)$ in the regime where it is currently populated and dynamically adapts to changes in the shape of the distribution function. However, this approach is blind to effects in regions where $h(y)\simeq 0$, and therefore struggles to capture features in the tail. To better resolve these regions, we use Algorithm~\ref{alg:collision-sampling} to generate full events and retain only the momentum of the relevant outgoing particle. Specifically, we sample $y_1\sim p_1(y_1|\xi)$ and generate events using the forward channel $1T\to K$. We repeat this for each process and weight them by their contributions to the collision operator. In the notation of~\eqref{eq:proposal-density} for the implicit density defined by the phase space generation, we obtain for the test momentum density\footnote{One can choose the relative weight of the two contributions dynamically to reduce the integral uncertainty by a factor of up to $\sqrt{2}$. We defer this refinement to future work.}
\begin{align}\label{eq:p_test}
    p_\mathrm{test}(y|\xi) &= \frac{1}{2}\left(p_{\ell=1}(y|\xi) + \sum_{k\in\text{proc.}}\alpha_k q_k(y|\xi)\right),\notag\\
    q_k(y|\xi) &= \mathbb{E}_{y_1\sim p_1(y_1|\xi), (\hat\Omega_1,\vec y_2,\dots ,\vec y_n)\sim p_{1T\to K}}\left[\delta (y-|\vec y_\mathrm{observed}|)\right],\notag\\
    \alpha_k &= \frac{\Gamma_k}{\sum_{j\in\text{proc.}}\Gamma_j},\qquad \Gamma_k = \int\dd y|s_k(y)|\frac{q_k(y)}{p_{\ell =1}(y)+q_k(y)}.
\end{align}
Here, $\vec y_\mathrm{observed}$ denotes the momentum of the observed particle in the generated event, and the weights $\alpha_k$ are determined by the average absolute value of the collision operator per process, $|s_k(y)|$, of the previous time step. We do not use neural importance sampling in this case. After drawing a batch of test momenta, $y\sim p_\mathrm{test}(y|\xi)$, we use the same samples to evaluate a Monte Carlo estimate of $p_\mathrm{test}(y|\xi)$, averaging over the condition $\xi$ for conditional runs.

\subsubsection*{Natural gradient update}
\begin{figure}
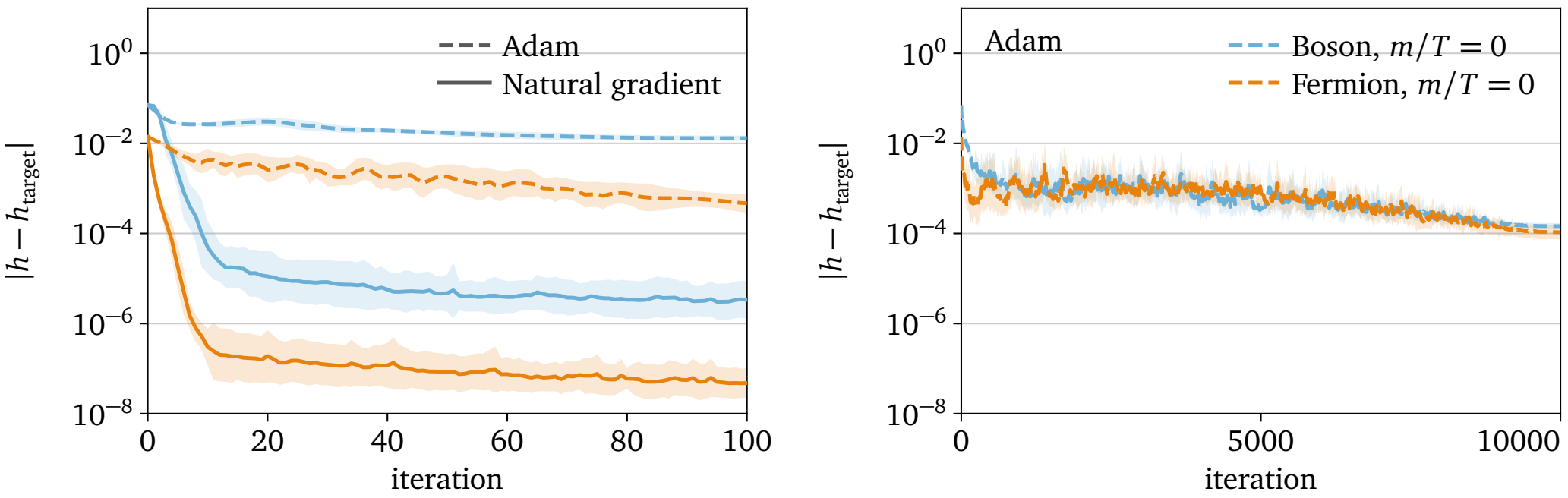

    \centering
    \includegraphics[width=0.45\linewidth,page=2]{figures/equilibrium.pdf}
    \includegraphics[width=0.45\linewidth,page=3]{figures/equilibrium.pdf}
    \caption{Evolution of the mean absolute error of the fit function $h(y)$ using the natural gradient approach and the Adam optimiser, for massless bosons and fermions. The left panel shows both optimisers, and the right panel shows the gains of the Adam optimiser in the limit of many iterations. The panels share the same legend. The natural gradient approach is used as the default in the NBE framework.}
    \label{fig:equilibrium_training}
\end{figure}

Having determined the target fit function, $h_\mathrm{target}(y)$, we must update the network parameters, $\theta\in \mathbb{R}^N$, such that the residual $r(y;\theta)=h(y;\theta)-h_\mathrm{target}(y)$ is minimised. We formalise this as a weighted least-squares problem with objective $L(\theta)$,
\begin{equation}\label{eq:loss}
    \theta_* = \mathrm{argmin}_\theta\, L(\theta),\qquad L(\theta )=\frac{1}{2}\int\dd y\, W(y) r(y;\theta)^2,\qquad W(y) = \frac{1}{h(y;\theta_0)}.
\end{equation}
We construct the weight $W(y)$ such that the objective $L(\theta)$ is invariant under transformations that leave the measure $h(y;\theta)\, \dd y$ invariant: for $y\to y'$ with $\partial y'/\partial y\equiv m(y)$, we require $h(y;\theta)\to h'(y';\theta) = h(y;\theta) / m(y)$, fixing $W(y)=1/h(y;\theta)$ up to a constant. The motivation for this choice is that $h(y;\theta)$ is a phase space density and the choice of momentum-dependent prefactor is unphysical. We additionally exclude the $\theta$ dependence in $W(y)$ from the optimisation and instead set $\theta$ to a fixed value, $\theta\to\theta_0$. From the above, the set of parameters that minimise the loss satisfy
\begin{equation}\label{eq:natgrad_condition}
    0 = \frac{\partial L(\theta)}{\partial\theta_a} = \int\dd y\, J_a(y;\theta)W(y) r(y;\theta),\qquad J_a(y;\theta)=\frac{\partial h(y;\theta)}{\partial \theta_a}.
\end{equation}
The Jacobian, $J_a(y;\theta)$, can be evaluated with automatic differentiation. Note that the naive condition $r(y;\theta)=0$ overconstrains the $N$ network parameters with an infinite number of conditions, whereas \eqref{eq:natgrad_condition} contains only $N$ conditions. Writing $\theta=\theta_0+\delta\theta$, we expand the fit function about the current network parameters, $\theta_0$, in terms of the small perturbation $\delta\theta$, as
\begin{equation}
    h(y;\theta) = h(y;\theta_0) + J_a(y;\theta_0)\delta\theta_a + \mathcal{O}\left((\delta\theta)^2\right).
\end{equation}
Inserting this expression into~\eqref{eq:natgrad_condition} and neglecting $\mathcal{O}((\delta\theta)^2)$ terms, we find for the infinitesimal change in the fit function $\delta h(y;\theta)$
\begin{align}\label{eq:g_update}
    F_{ab}(\theta_0)\delta\theta_b &= -\int\dd y\, J_a(y;\theta_0) W(y) r(y;\theta_0),\quad F_{ab}(\theta_0) = \int\dd y\, J_a(y;\theta_0) W(y) J_b(y;\theta_0)\notag\\
    \implies\quad \delta h(y;\theta) &= J_a(y;\theta_0)\delta\theta_a = -J_a(y;\theta_0) F_{ab}^{-1}(\theta_0)\int\dd y'\, J_b(y';\theta_0) W(y') r(y';\theta_0).
\end{align}
The Fisher matrix, $F_{ab}(\theta)$, captures the geometry of the function $h(y;\theta)$, and, as a result, the form of the update $\delta h(y;\theta)$ is invariant under reparameterisations of the network parameters, $\theta\to \theta' (\theta)$. The operator applied to $r(y;\theta_0)$ on the right-hand side acts as a projector that removes information about directions of the function space of $h(y;\theta)$ that leave the condition of \eqref{eq:natgrad_condition} unchanged. This expression also yields the parameter update $\delta\theta$ in terms of the previous parameters $\theta_0$,
\begin{equation}\label{eq:update}
    \delta\theta_a = -F_{ab}^{-1}(\theta_0)\int\dd y\, J_b(y;\theta_0)W(y)r(y;\theta_0).
\end{equation}
In practice, we evaluate the integrals in the formalism above using a set of $B$ test momenta, generated using the algorithm described above. Using matrix notation, with $F\in\mathbb{R}^{N\times N}$, $J\in\mathbb{R}^{B\times N}$, and $r\in \mathbb{R}^B$,~\eqref{eq:update} reads
\begin{equation}\label{eq:eff-update}
    \delta\theta = -F^{-1}(\theta_0) J^\top (\theta_0) W r(\theta_0),\qquad W = \mathrm{diag}_y\left(\frac{1}{h(y;\theta_0)p_\mathrm{test}(y;\theta_0)}\right).
\end{equation}
Standard gradient descent corresponds to the approximation $F=\mathbb{I}$, which fully neglects the function space geometry, whilst the popular Adam optimiser uses a diagonal Fisher matrix alongside moving averages of the gradients to adapt the learning rate for each parameter. For diagonal Fisher matrices, the update of~\eqref{eq:eff-update} can be computed for each parameter in parallel, without the need to construct and invert an $N\times N$ matrix. For neural distribution functions, the Fisher matrix has a non-trivial geometry due to the gamma distribution derivatives, and we therefore find that the natural gradient update of \eqref{eq:eff-update} achieves significantly higher precision than naive gradient descent, see Figure~\ref{fig:equilibrium_training}. Additionally, the time and memory costs of the Fisher matrix inversion are subleading compared to the collision operator evaluation.

As the Fisher matrix is typically rank deficient, we rely on regularisation techniques to ensure numerical stability. Specifically, we use Levenberg damping~\cite{levenberg1944method}, that is we invert $(F+\lambda \mathbb{I})$ with $\lambda$ a small constant that we typically set to $10^{-5}$ times the value of the largest eigenvalue of $F$. We additionally use a symmetric eigendecomposition to invert the matrix, and to avoid overshooting in the update of~\eqref{eq:eff-update}, we introduce a learning rate $\gamma_\mathrm{lr}$ that multiplies the right-hand side, initialised to $\gamma_\mathrm{lr}=1$ and decreased by factors of $2$ until the update decreases the objective $L(\theta)$ of \eqref{eq:loss}. For large networks, $N\gg B$, we rewrite $F^{-1}J^\top W=(J^\top WJ)^{-1}J^\top W=J^\top (J J^\top)^{-1}$ and invert the Gram matrix $JJ^\top\in\mathbb{R}^{B\times B}$ instead~\cite{Chen:2023njx}.

We find that the target fit function of \eqref{eq:effective-update} performs poorly when the collision operator conserves moments of the distribution function such as number density and energy density, and the system is in a stiff regime, i.e. $\gamma\Delta_n\mathcal{D}(h_{n+1})\gg 1$ in \eqref{eq:effective-update}. The large damping factor $\gamma\Delta_n\mathcal{D}(h_{n+1})$ then suppresses the small feedback on the moment value, and noise dominates the evolution of the conserved moment. To overcome this limitation of the target function of \eqref{eq:effective-update} due to the approximated collision operator derivative, we extend the formalism above to better control conserved moments in stiff regimes. We consider a list of $L$ weighting functions $\psi =(\psi_1,\dots ,\psi_L)$ that define moments $\Psi [h]=\int\dd y\, \psi (y)h(y)$. This formalism is designed to conserve moments to high precision when they are not modified by the collision operator, $\Psi [s(h)]=0$, but it can also be applied when moments are not conserved, $\Psi [s(h)]\neq 0$. The $L$ parameters $\vartheta$ in $\partial h(y)/\partial\vartheta = h(y)\psi (y)$ control how $f(y)$ changes with the moments $\Psi$. We use $\psi =(1,E-\rho/n)$, with $\rho$ and $n$ the energy and number density, to handle number and energy density conservation in stiff regimes.

We first construct a more robust moment target, $\Psi_\mathrm{target}$, using the same approach as discussed above, but using the exact collision operator derivative instead of the efficient approximation of \eqref{eq:kappa-trick},
\begin{equation}
    \Psi_\mathrm{target} = \Psi [h_{n+1}] - M_\Psi^{-1} \Psi [G(h_{n+1})],\qquad M_\Psi = 1 - \gamma \Delta_n \frac{\partial\Psi [s]}{\partial\vartheta}\left(\frac{\partial\Psi [h]}{\partial\vartheta}\right)^{-1}.
\end{equation}
However, for the moment update only the $L$ parameters $\vartheta$ are required, and we can evaluate the collision operator derivative $\partial\Psi [s]/\partial\vartheta$ analytically for using the relation $\partial h(y)/\partial\vartheta = h(y)\psi (y)$. We then perform the parameter update in two steps: first, we update the parameters based on the shape information using the formalism above with the boundary condition $\Delta\Psi = \Psi [h(y;\theta )]-\Psi_\mathrm{target}=0$, and then we perform the more precise update including the moment information. Enforcing the condition $D\delta\theta = -\Delta\Psi$ with $D=\partial\Delta\Psi/\partial\theta$ using a Lagrange multiplier, $S=DF^{-1}D^\top$, and $\delta\theta_\mathrm{naive}$ from \eqref{eq:eff-update}, we factorise the update into a shape step and a moment step,
\begin{equation}
    \delta\theta = \left(\mathbb{I} - F^{-1}D^\top S^{-1} D\right)\delta\theta_\mathrm{naive} - F^{-1}D^\top S^{-1}\Delta\Psi \equiv \delta\theta_\mathrm{shape} + \delta\theta_\mathrm{moment}.
\end{equation}
The two steps commute only up to $\mathcal{O}((\delta\theta)^2)$ effects, and we therefore first apply the shape update $\delta\theta_\mathrm{shape}$ that leaves the moments unchanged, $D\delta\theta_\mathrm{shape}=0$. Afterwards, we construct the moment update $\delta\theta_\mathrm{moment}$ to ensure that the final parameters satisfy $\Delta\Psi=0$ to high precision, using $\delta\theta_\mathrm{moment} = -F^{-1}D^\top\delta\vartheta$, with $\delta\vartheta = S^{-1}\Delta\Psi$.

We demonstrate the efficiency of this approach by using it to fit equilibrium distribution function shapes, as required for the initialisation step. In Figure~\ref{fig:equilibrium_training} we compare the mean absolute error on the fit function, $|h-h_\mathrm{target}|$, using both natural gradient optimisation and the Adam optimiser, for massless bosons and fermions. We find that the Adam fits converge slowly and reach a mean absolute error of $10^{-4}$ after around 10000 iterations, whereas the natural gradient approach reaches a floor at the $10^{-6}$ level after only 10 iterations. The fermion case reaches a lower floor with natural gradient and converges more quickly with Adam, because it can be represented with a single mixture component as discussed in Section~\ref{sec:ansatz}.

\subsubsection*{Convergence criterion}
We now discuss the criterion used to determine when the fixed-point iteration of \eqref{eq:fixed-point} has converged. We ideally do this dynamically to terminate simple time steps quickly and optimise the compute allocation. For conditional runs, our current implementation uses a fixed number of iterations for robustness. For unconditional runs, we instead use a dynamic algorithm that extrapolates the remaining shift in the fit function, $h(y)$, based on previous iterations, as we discuss below. In all cases, we perform one additional iteration after the convergence criterion is met to avoid bias.

At time step $x_{n+1}$, we write $h_n$ and $h_{n-1}$ for the fit functions of the last two accepted steps, and $h_{n+1,k+1}$ and $h_{n+1,k}$ for the last two iterations. To assess convergence, we then compare the change in $h$ over the most recent iteration with the total change since $x_n$. Measuring both relative to the change over the previous time step, $h_n - h_{n-1}$, we define
\begin{align}\label{eq:criterion_defs}
    a_k &= \Big\rvert \frac{\int\dd y\, (h_{n+1,k+1}-h_{n+1,k})(h_n-h_{n-1})}{\int\dd y\, (h_n-h_{n-1})^2}\Big\rvert ,\notag\\
    a_\mathrm{max}&=\Big\rvert \frac{\int\dd y\, (h_{n+1,k+1}-h_n)(h_n-h_{n-1})}{\int\dd y\, (h_n-h_{n-1})^2}\Big\rvert .
\end{align}
The object $a_k$ quantifies the relative shift during the last iteration, and we terminate the fixed-point iteration once $a_k$ falls below a threshold value. A natural convergence criterion is therefore to require that the change in $h$ over the most recent iteration is smaller than a fraction $\epsilon_\mathrm{rel}$ of the total change since $x_n$, \textit{i.e.} $a_k < \epsilon_\mathrm{rel} a_\mathrm{max}$. We refine this approach by estimating the effect of later iterations with a geometric series, by assuming that $\rho \equiv \frac{a_k}{a_{k-1}}$ is a constant correction factor in $a_{k+1+l}=a_{k+1}\rho^l$. The estimated remainder after one additional iteration is then $a_k\rho^2/(1-\rho)$, and we obtain the convergence criterion
\begin{equation}
    a_k\frac{\rho^2}{1-\rho} < \epsilon_\mathrm{rel}a_\mathrm{max}.
\end{equation}

\subsubsection*{Step size control}
Having obtained the fit functions, $h_{n+1}(y)$, the next step is to determine the step size, $\Delta_{n+1}=\log x_{n+2}-\log x_{n+1}$, for the next time step, $x_{n+1}\to x_{n+2}$. We implement an extension of the standard proportional integral (PI) algorithm~\cite{Gustafsson:1991,Soderlind:2003} for this purpose, in which the relative change in step size, $\Delta_{n+1}/\Delta_n$, is determined by the ratio of the estimated error to the target uncertainty,
\begin{align}\label{eq:step_controller}
    \zeta_n &= \max_\mathrm{species}\mathbb{E}_{y\sim p_\mathrm{test}(y)}\left[\left(\frac{h_{n+1}(y)-h_n(y)-\frac{\Delta_n}{\Delta_{n-1}}(h_n(y)-h_{n-1}(y))}{\epsilon_\mathrm{abs}\max_{y'} h_n(y') + \epsilon_\mathrm{rel}h_n(y) + c\sigma_h(y)}\right)^2\right]^{1/2},\notag\\
    \Delta_{n+1} &= \Delta_n\beta\zeta_n^{-k_I/2}\left(\frac{\zeta_{n-1}}{\zeta_n}\right)^{k_P/2}.
\end{align}
Following~\cite{Gustafsson:1991, Soderlind:2003}, we use the controller values $\beta =0.9$, and $k_P=0.4$, alongside $k_I=0.7$ and $c = 2$, which we find works well in practice. The Monte Carlo uncertainty contribution $c\sigma_h(y)$ in the denominator introduces a noise floor that suppresses unnecessary reductions in step size when the numerator is dominated by noise, where $\sigma_h(y)=\gamma \Delta_n\sigma_s(y)/(1+\gamma \Delta_n \mathcal{D})$, with $\sigma_s(y)$ the Monte Carlo uncertainty of the collision integral estimate $s(y)$. The choice $c=2$ corresponds to a $2\sigma$ noise band. In practice, the target uncertainty is typically dominated by the relative error $\epsilon_\mathrm{rel}$, with $\epsilon_\mathrm{rel}\sim 10^{-3}$. To make the update more robust, we clip the step size $\Delta_{n+1}$ proposed by \eqref{eq:step_controller} to lie between a given minimum and maximum. Additionally, we reject steps with $\zeta_n\ge 1$ and retry them with half the step size. Finally, as neither $h_{n-1}$ nor $\zeta_{n-1}$ is available during the first time step, we instead use the minimum step size from the clamp.

\subsubsection*{Neural importance sampling}
If neural importance sampling is used to improve the collision integral evaluation as described in Section~\ref{sec:collision} then we train the normalising flows alongside the neural distribution functions. After initialising the distribution function, we initialise the normalising flow to minimise the collision operator variance for the initial distribution functions. At each fixed-point iteration, we use the normalising flow to preferentially sample the regions of phase space that contribute most to the collision integral, before updating the normalising flow itself. We denote the sampling density of the normalising flow in Algorithm~\ref{alg:collision-sampling} with
\begin{equation}
    q(u|y_1,\xi)=\frac{q_\mathrm{latent}(u|\xi)}{J_\mathrm{flow}(u,y_1,\xi)},
\end{equation}
where $u$ collectively denotes all generated quantities mapped to the unit hypercube, $q_\mathrm{latent}(u|\xi)$ is the factorised density used to sample the individual quantities, and $J_\mathrm{flow}(u,y_1,\xi)$ is the absolute value of the Jacobian determinant of the normalising flow transformation. We then train the normalising flow to minimise the variance of its collision integral contribution. Writing $s(u)$ for the integrand as a function of the integration variables $u$, we have
\begin{equation}
    \mathcal{L} = \mathbb{E}_{\xi\sim p_\mathrm{prior}(\xi),y_1\sim p_\mathrm{test}(y_1|\xi),u\sim q(u|y_1,\xi)}\left[\left(\frac{s(u)}{p_\mathrm{test}(y_1|\xi)q(u|y_1,\xi)}\right)^2\Big\rvert_\text{no-grad}\frac{q(u|y_1,\xi)\rvert_\text{no-grad}}{q(u|y_1,\xi)}\right].
\end{equation}
The subscript `no-grad' denotes quantities that are held fixed when differentiating the loss, and we emphasise that no collision operator derivatives are required to evaluate this loss. We only use a single event from the collision operator evaluation for each test momentum to train the normalising flow. 

Having studied collision integrals of a single scalar with constant matrix elements in Section~\ref{sec:collision}, we now evolve the system in time and study the thermalisation of the scalar particle with mass $m=1$. We map our expanding Universe formalism to the non-expanding formalism of~\cite{Yoon:2026rce} by making the replacement $\log x\to t$, with $t$ the time, and setting $H\to 1$, leading to the effective Boltzmann equation
\begin{equation}
    \frac{\partial f^{(\phi)}}{\partial \log x} = \frac{\mathcal{C}^{(\phi)}[f]}{H}\qquad\to\qquad \frac{\partial f^{(\phi)}}{\partial t}=\mathcal{C}^{(\phi)}[f], 
\end{equation}
where we include $2\leftrightarrow 3$ interactions in the collision operator. For the specified initial distribution function, the $3\to 2$ process dominates over $2\to 3$ and drives the particle number down to the equilibrium value $n_{t\to\infty}/n_{t=0}\approx 0.900272$. The rate at which this equilibrium is reached depends on the coupling, $\lambda$, and so we train the network conditional on the coupling with a log-uniform prior, $p_\mathrm{prior}(\log_{10}\lambda^2 )=\mathcal{U}(-0.25, 0.25)$. This model provides a particularly simple test of conditional training, as the collision operator is exactly proportional to $\lambda^2$, such that a change in the coupling of $\lambda\to c\lambda$ is equivalent to rescaling the time variable as $t\to c^2t$.

\begin{figure}
    \centering
    \includegraphics[width=0.49\linewidth,page=1]{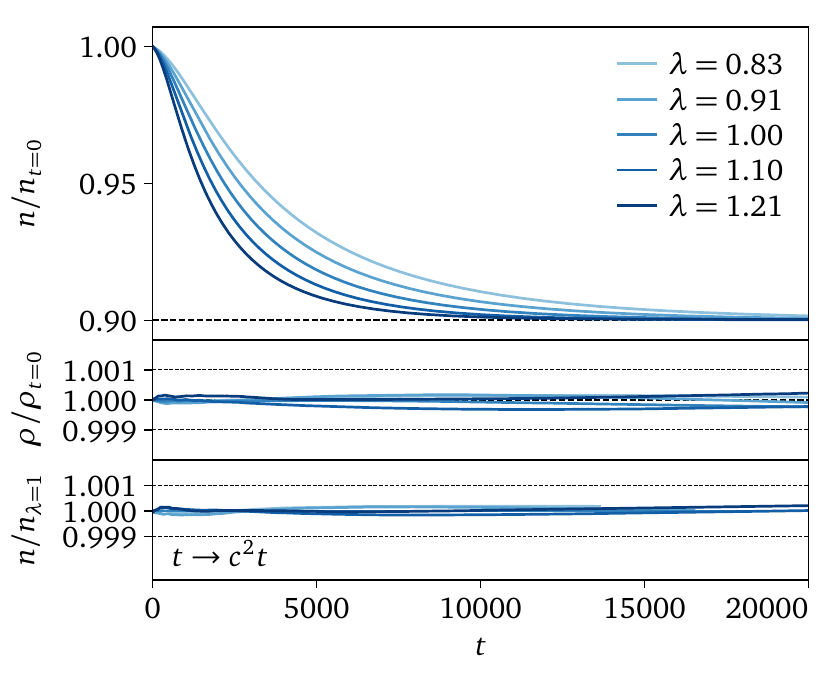}
    \caption{Time evolution of the scalar thermalisation study, for an NBE trained conditionally on a range of coupling values. This result should be compared with Figure 4 of \cite{Yoon:2026rce}.}
    \label{fig:best_evolution}
\end{figure}

We show the evolution of the number density and energy density in Figure~\ref{fig:best_evolution}. The number density decreases and plateaus at the known asymptotic value at a rate determined by the coupling, whilst the energy density remains constant up to deviations at the 0.1\% level as no energy can be transferred to other particles. To test the consistency of conditional training, we show the ratio $n/n_{\lambda=1}$ together with the rescaled time axis $t' = c^2 t$ in the last panel. This ratio should remain at 1 due to the arguments above, which we find to the 0.1\% level.

Finally, to demonstrate the importance of adaptive test momentum sampling, we consider the bimodal freeze-in model of~\cite{Kahlhoefer:2026fpf}, in which a light scalar DM candidate, $\phi_1$, is produced through decays of a significantly more massive scalar, $\phi_2 \to \phi_1\phi_1$. At early times, $\phi_2$ is kept in equilibrium with the thermal bath through annihilations in a third, massless scalar, $\phi_3$. Importantly, the DM candidate is produced both whilst $\phi_2$ is in equilibrium with the thermal bath and long after it freezes out. As such, by the time the last $\phi_2$ decay to $\phi_1$, the $\phi_1$ produced at early times have redshifted considerably, leading to a bimodal momentum distribution. The heavy scalar $\phi_2$ is kept in equilibrium through the process $\phi_2\phi_2\leftrightarrow\phi_3\phi_3$ with a massless scalar $\phi_3$. We additionally include the number-changing self-interactions $\phi_1 \phi_1 \leftrightarrow \phi_1\phi_1\phi_1$, which further modify the shape of the DM distribution.

\begin{figure}
    \centering
    \includegraphics[width=0.32\linewidth,page=1]{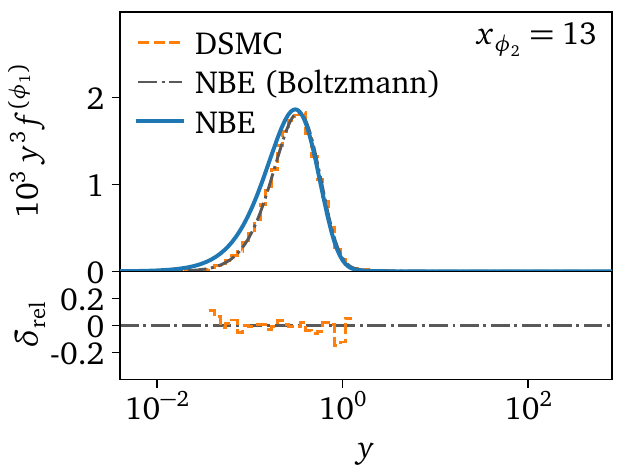}
    \includegraphics[width=0.32\linewidth,page=2]{figures/bimodal.pdf}
    \includegraphics[width=0.32\linewidth,page=3]{figures/bimodal.pdf}
    \includegraphics[width=0.32\linewidth,page=4]{figures/bimodal.pdf}
    \includegraphics[width=0.32\linewidth,page=5]{figures/bimodal.pdf}
    \includegraphics[width=0.32\linewidth,page=6]{figures/bimodal.pdf}
    \caption{Evolution of the bimodal distribution function of $\phi_1$ at three different time steps. In the upper panels, we compare the distribution functions found using NBEs to those using DSMC in Figure 12 of~\cite{Kahlhoefer:2026fpf}. In the lower panels, we show the individual contributions to the test momentum density, $p_\mathrm{test}(y)$.}
    \label{fig:bimodal_evolution}
\end{figure}

We show our results in Figure~\ref{fig:bimodal_evolution} at the benchmark point $m_{\phi_2}=1\,\mathrm{TeV}$, $m_{\phi_1}=10\,\mathrm{keV}$, $\Gamma (\phi_2\to\phi_1\phi_1)=10^{-17}\,\mathrm{GeV}$, and $|\mathcal{M}_{23}|^2=2\cdot 10^{-11}\,\mathrm{GeV}^{-2}$, where we represent $\phi_1$ with \nbef, $\phi_2$ with \nbemuT, and $\phi_3$ is fixed at the bath temperature $T$ and has $\mu=0$. We show the distribution functions after $\phi_2$ freeze-out ($x_{\phi_2}=13$), during late decays ($x_{\phi_2}=220$), and once all decays have happened ($x_{\phi_2}=1.4\cdot 10^4$). Adopting Maxwell-Boltzmann statistics as in~\cite{Kahlhoefer:2026fpf}, we find that our distribution functions match the binned DSMC results of~\cite{Kahlhoefer:2026fpf} at the 10\% level in the bulk. Quantum statistics have a relatively small effect at early times, but more than double the height of the dominant peak in $y^3 f^{(\phi_1)}$ at late times. In the lower panels we visualise the contributions to the test momentum density $p_\mathrm{test}(y)$. Following~\eqref{eq:p_test}, we sample half of the test momenta from the skewed density $p_{\ell=1}(y)$, and the remainder from events generated for the individual processes. In particular, we see that the late-time decays $\phi_2\to\phi_1\phi_1$ populate a momentum region around $y\sim m_{\phi_2}/(2T)=x_{\phi_2}/2$, with $T$ the bath temperature at the time of decay, that is only sparsely sampled by $p_{\ell = 1}(y)$. Only sampling from the skewed distribution would therefore miss this momentum region, which we find when repeating our evolution with $p_\mathrm{test}(y) = p_{\ell = 1}(y)$. 

\subsection{Comparison with other Boltzmann solvers}
\label{sec:other_solvers}

In this section we review other approaches to solving the Boltzmann equation for early-Universe problems, and compare them to our NBE framework. Although the underlying problem is the same, Boltzmann solvers oriented towards specific problems such as \textit{e.g.} dark matter production or neutrino decoupling have developed similar approaches independently of one another. Despite this, to the best of our knowledge no previous code has attempted to solve several of these problems at the same time.


\subsubsection*{Moment-based Boltzmann solvers}
Most processes in the early Universe happen in or close to thermal equilibrium. As such, rather than solving for the momentum-resolved distribution function, $f(y)$, an equilibrium distribution described by just two parameters, the temperature $T$ and chemical potential $\mu$, may suffice to accurately describe the system. Explicitly, this is the distribution function,
\begin{equation}
    f_\mathrm{eq}(y) = \frac{1}{e^{(E-\mu )/T}-\kappa},
\end{equation}
with $\kappa = +1$ for bosons, and $-1$ for fermions. Particles in kinetic equilibrium share a common temperature, whilst chemical equilibrium requires that the sums of the chemical potentials for all ingoing and outgoing particles are the same. These simplified systems are described by differential equations for a combination of their temperatures and chemical potentials, which can be derived by computing moments of the Boltzmann equation. For example, integrating~\eqref{eq:boltzmann} with measure $g_a\int\dd^3y/(2\pi)^3$ yields
\begin{equation}
    Hx \frac{\partial n^{(a)}}{\partial x} = \mathcal{I}^{(a)}[f] = g_a\int\frac{\dd^3y_1}{(2\pi)^3}\mathcal{C}_1^{(a)}[f].
\end{equation}
Assuming that the distribution function has equilibrium shape and its temperature evolution is known, \textit{e.g.} for a DM species in kinetic equilibrium with the SM bath, the chemical potential is uniquely determined by the number density, $n^{(a)}$. This allows us to express the collision integral in terms of the number densities of the participating species, making the system far more tractable. Similar sets of equations can be derived by keeping any combination of $T$ and $\mu$ fixed during the evolution and considering the evolution of different moments. This equilibrium approach can still be applied if the system deviates from equilibrium during its evolution, where it may still provide a good approximation to the true solution. However, when such behaviour is known, the approximation should ultimately be checked with a full Boltzmann solver.

Neural distribution functions are based on the equilibrium shape and allow generic modifications, but also include an option to fix the equilibrium form and vary only temperature $T$ and chemical potential $\mu$, as we discuss in Section~\ref{sec:ansatz}. This allows us to emulate the moment-based approach using NBEs by solving the full Boltzmann equation with a constrained ansatz for the distribution function. We will demonstrate this several times in our example sections, where we will distinguish between the different approaches with the following notation:
\begin{itemize}
    \item $\mathrm{NBE}_\mu$: Equilibrium shape with fixed $T$ evolution and $\mu$ evolved freely.
    \item $\mathrm{NBE}_{\mu,T}$: Equilibrium shape with both $T$ and $\mu$ evolved freely.
    \item $\mathrm{NBE}_f$: Unconstrained gamma mixture distribution function shape. 
\end{itemize}
Unless otherwise specified, we take NBE to mean \nbef, and we use $\delta_\mathrm{rel} = (X-X_\mathrm{NBE})/X_\mathrm{NBE}$ to denote the relative deviation of a quantity $X$ from the corresponding NBE prediction.

\begin{table}[tb]
    \centering    {\fontsize{10.95pt}{14pt}\selectfont
    \setlength{\tabcolsep}{5pt}
    \begin{tabular}{l ccc}
    \toprule
    & Method of lines & NBEs & Direct simulation MC \\
    \midrule
    $f(y)$ & discretised & continuous ansatz & set of individual particles \\
    Test momenta & grid & adaptive sampling & physical distribution \\
    Main benefit & simple & flexible & handles sharp features \\
    Main limitation & momentum grid & update algorithm & $1/\sqrt{N}$ scaling \\
    Conditional & \ding{55} & \ding{51} & \ding{55} \\
    \bottomrule
    \end{tabular}}
    \caption{Overview of properties of the three momentum-resolved Boltzmann solver classes. The individual points are described in the text in more detail.}
    \label{tab:method_comparison}
\end{table}

\subsubsection*{Method of lines}
The standard approach to solving the full Boltzmann equation without equilibrium approximations is to discretise the distribution function on a momentum grid, and treat the evolution of the distribution function at each grid point as a coupled system of differential equations~\cite{Dolgov:1997mb,Mangano:2005cc,Hannestad:2012ky,Binder:2017rgn}. Once discretised, the system is typically evolved using off-the-shelf ODE solvers, which benefits from the stability and efficiency of these tools. The collision integral is evaluated on the same momentum grid, using either quadrature methods that rely on a previous analytic reduction, or in some cases Monte Carlo integration~\cite{Yoon:2026rce}. The collision integral may also be cached on a grid prior to the evolution. This method is implemented in several state-of-the-art codes, such as \texttt{FortEPiaNO}~\cite{Bennett:2020zkv} for neutrino decoupling and \texttt{DRAKE}~\cite{Binder:2021bmg} for dark matter production. We group these methods under the name \emph{method of lines}~\cite{Schiesser:1991mol,Schiesser:2009mol,Hundsdorfer:2003mol}.

\begin{figure}
    \centering
    \includegraphics[width=0.49\linewidth,page=3]{figures/distribution_function.pdf}
    \includegraphics[width=0.49\linewidth,page=1]{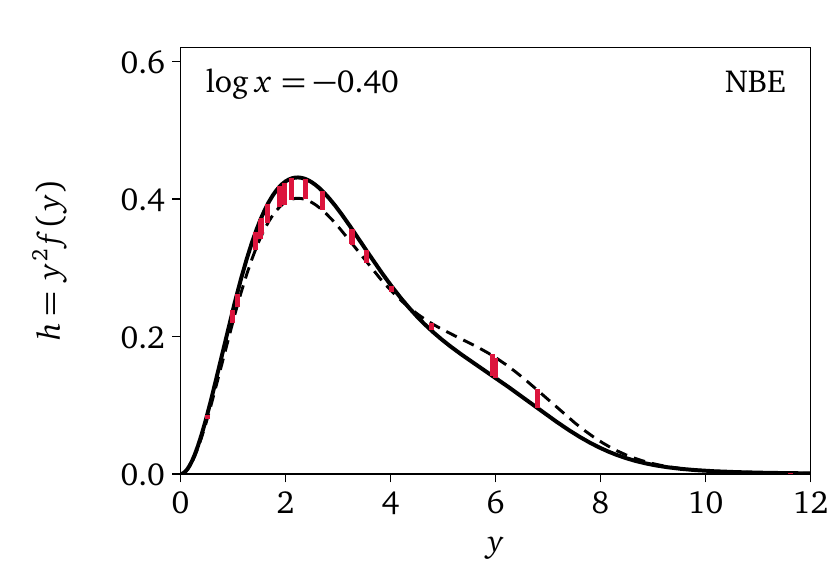}
    \includegraphics[width=0.49\linewidth,page=4]{figures/distribution_function.pdf}
    \includegraphics[width=0.49\linewidth,page=2]{figures/distribution_function.pdf}
    \caption{Visualisation of one time step using the discretised distribution functions of the method of lines (left), and NBEs (right), at two different times (top and bottom). We consider a toy system where the distribution function starts in equilibrium and builds up a spectral distortion. Each panel visualises the learned distribution function as a solid black line, and the target distribution function as a dashed black line. The update is based on distribution function evaluations on a given set of momentum values, indicated with red lines for the optimal update. For the classical approach these momentum values are specified by the bin positions, whereas for NBEs they are dynamically sampled from the density $p_\mathrm{test}(y)$ of \eqref{eq:p_test}.}
    \label{fig:classical_vs_nbe}
\end{figure}

The momentum grid that makes this approach particularly simple is also the main limitation. Choosing the right grid range and binning requires prior knowledge about the expected distribution function shape, and adapting the grid is tedious. With that said, it is possible to use \textit{e.g.} Gauss-Laguerre quadrature nodes to define a non-uniform momentum grid~\cite{Bennett:2020zkv}, which may have higher resolution in more challenging regions of momentum space. A very fine grid almost always achieves sufficient precision eventually, however, as every grid point requires its own collision operator evaluation,  the computation cost of this approach scales rapidly with the number of grid points. NBEs overcome this problem by replacing the discretised distribution function with a continuous ansatz, and interpret the distribution function as a density that can be sampled efficiently to obtain test momenta. We visualise this effect in Figure~\ref{fig:classical_vs_nbe} for a toy problem, where NBEs use a continuous distribution function shape and sample test momenta adaptively, favouring those which provide the most information for the update. NBEs are also capable of handling distribution functions that are multimodal or undergo significant shape changes during the evolution without additional tuning. We summarise the differences between the method of lines and NBEs in Table~\ref{tab:method_comparison}. The NBE framework can also express the discretised ansatz of the method of lines approach by replacing \eqref{eq:gamma-mixture} and \eqref{eq:Theta} with a categorical density:
\begin{equation}
    p(y) = \frac{y}{ET}\sum_{m=1}^M w_m \Theta_\mathrm{step} (\varepsilon - \varepsilon_{m,\mathrm{min}})\Theta_\mathrm{step} (\varepsilon_{m,\mathrm{max}}-\varepsilon),\qquad \Theta = \left\{\eta, (w_m)_{m=1}^M\right\} = \mathrm{NN}(\xi).
\end{equation}
Here $\Theta_\mathrm{step}(x)$ denotes the Heaviside step function, with $\Theta_\mathrm{step} (x\ge 0)=1$ and $\Theta_\mathrm{step} (x<0)=0$, the weights $w_m$ determine the distribution function values in each energy bin, and the bin edges $\varepsilon_{m,\mathrm{min}/\mathrm{max}}$ are fixed. The training algorithm of Section~\ref{sec:training} allows us to evolve this distribution function with dynamically sampled momentum values on the grid and conditional training, but is limited by the expressivity of this ansatz.

\subsubsection*{Direct simulation Monte Carlo}
Direct simulation Monte Carlo (DSMC) was first proposed to simulate the evolution of classical gases~\cite{Bird:1963,Bird:1970}, and only recently applied to early-Universe Boltzmann equations, first for neutrino decoupling~\cite{Ovchynnikov:2024rfu,Ovchynnikov:2024xyd,Akita:2026xwu} and later to dark matter production~\cite{Kahlhoefer:2026fpf}.
This approach represents the distribution function as a large number of individual particles and their momentum values, and observables such as moments of the distribution function are obtained from weighted moments of the particle momenta. In DSMC, the system is evolved by simulating individual interactions of the particle system to add and remove particles from, and is arguably the most physically intuitive approach, nor does it suffer from any limitations on the range of kinematic ranges in processes or distribution function shapes that can be expressed. In particular, this approach can naturally handle monochromatic insertions and sharp peaks in the distribution functions~\cite{Akita:2026xwu}. In contrast to the method of lines and NBE approaches, DSMC readily generalises to anisotropic and inhomogeneous systems where the distribution function $f(\vec y,\vec x)$ depends on the spatial momentum, $\vec y$, as well as the position, $\vec x$, by adding these additional variables to the particle states. However, DSMC struggles with systems deep in equilibrium, where the gain and loss terms in the collision operator cancel to high precision, leaving a small remainder that determines the evolution. Resolving this remainder above the statistical fluctuations can require a prohibitively large number of simulated particles. NBE and the method of lines both evaluate these contributions at the same phase space points, allowing the contributions to cancel before Monte Carlo averaging. Significant changes in particle number due to \textit{e.g.} decoupling processes are also expensive to simulate with DSMC, as a large number of simulated particles is required to describe the system to high precision at all stages. In addition, the memory requirements of DSMC can be large because all particles have to be tracked throughout the evolution, and the statistical uncertainty of DSMC scales as $1/\sqrt{N}$ for $N$ simulated particles. We compare the properties of DSMC with the method of lines and NBE approaches in Table~\ref{tab:method_comparison}. However, in contrast to the parameterised distribution function approach, DSMC was only recently proposed for early-Universe applications, and a systematic comparison of the benefits and limitations of these approaches has yet to be done.

\section{Neutrino Decoupling}
\label{sec:neff}
Approximately one second after the Big Bang, as the primordial plasma cools below a temperature of around $1\,\mathrm{MeV}$, weak interactions become too feeble to keep neutrinos in equilibrium with electrons, positrons, and photons. As the temperature drops further, below the electron mass, electron-positron annihilation begins to dominate over the inverse process. If the overlap of these two processes is neglected, then all of the entropy released by annihilation goes into photons, reheating them relative to the neutrino bath in a ratio $T_{\nu}/T_{\gamma} = (4/11)^\frac{1}{3}$. At late times, the surviving photons and neutrinos comprise the CMB and C$\nu$B, respectively, and the ratio of their energy densities determines the effective number of relativistic species,
\begin{equation}
    N_\mathrm{eff} = \frac{8}{7}\left(\frac{11}{4}\right)^\frac{4}{3} \left(\frac{\rho_r - \rho_\gamma}{\rho_\gamma}\right),
\end{equation}
with $\rho_r$ the total relativistic energy density, equal to $\rho_\gamma + \rho_\nu$ when higher order plasma corrections are neglected and in the absence of new physics. In the instantaneous decoupling approximation, the resulting temperature ratio leads to $N_\mathrm{eff} = 3$ exactly. 

However, deviations from instantaneous decoupling, departures from equilibrium, and beyond leading order interactions all modify this picture. As weak interactions between electrons and neutrinos are still marginally present during annihilation, a small fraction of the released entropy reheats neutrinos and modifies their spectral shape, driving $N_\mathrm{eff}$ up to approximately $N_\mathrm{eff} = 3.034$~\cite{Bennett:2020zkv,Akita:2020szl,Cielo:2023bqp,Spinner:2026ytq}. Accounting for finite temperature corrections to the QED plasma~\cite{Bennett:2019ewm,Bennett:2020zkv,Akita:2020szl,Escudero:2025kej,Spinner:2026ytq}, and the much smaller effect of neutrino flavour oscillations~\cite{deSalas:2016ztq,Bennett:2020zkv,Froustey:2020mcq,Cielo:2023bqp,Spinner:2026ytq} result in an additional net increase of its Standard Model (SM) value to $N_\mathrm{eff} \simeq 3.0440$~\cite{Bennett:2020zkv, Froustey:2020mcq, Drewes:2024wbw, Ihnatenko:2025kew, Escudero:2025kej, Spinner:2026ytq}, with a small spread across determinations due to numerical uncertainty at the $10^{-4}$ level.

Simulating neutrino decoupling to this precision is not just an academic exercise. The Standard Model correction, $\Delta N_\mathrm{eff} \simeq 0.044$, is rapidly becoming comparable to experimental uncertainties. Combined analyses of CMB, baryon acoustic oscillation, and primordial abundance data find $N_\mathrm{eff} = 2.990 \pm 0.070$~\cite{Goldstein:2026iuu}, with the Simons Observatory expected to decrease this uncertainty down to $\sigma( N_\mathrm{eff}) \simeq 0.05$~\cite{SimonsObservatory:2018koc}. Decoupling also plays a key role in Big Bang nucleosynthesis (BBN). Electron neutrinos directly contribute to neutron-proton conversion, such that the combination of their total density and spectral shape sets the neutron-to-proton ratio at freeze-out~\cite{Froustey:2021azz, Froustey:2026klr}, and by extension the primordial helium abundance, $Y_p$, which is now determined at the $0.5\%$ level~\cite{Aver:2026dxv, Yeh:2026pil}. Additionally, effects that are negligible in the SM calculation, \textit{e.g.} neutrino oscillations, can become important in new physics scenarios~\cite{deSalas:2016ztq}, and so must be included to set meaningful constraints. Robust constraints therefore require a solver that can determine non-thermal neutrino spectra to Standard Model precision, whilst remaining efficient and flexible enough to explore new physics scenarios. In this section, we apply NBEs to neutrino decoupling and demonstrate that they satisfy both criteria.

\subsection{Standard Model calculation}
\label{sec:neff_sm}
We begin by applying NBEs to the SM calculation of $N_\mathrm{eff}$. Accounting for oscillations between flavour eigenstates $\alpha,\beta \in \{e,\mu,\tau\}$, and neglecting lepton asymmetries, the neutrino density matrix evolves according to the QKE given in~\eqref{eq:qke-general}, with effective Hamiltonian matrix
\begin{equation}\label{eq:nu-effective-hamiltonian}
    \mathcal{H}_{\mathrm{eff}} = \frac{U M^2 U^\dagger}{2y} - \frac{4G_F y}{\sqrt{2} m_W^2} (\rho_e + P_e) \Pi_e - \frac{8\sqrt{2}  G_F y}{3 m_Z^2} \varrho_\nu,
\end{equation}
with $\Pi_e = \operatorname{diag}(1,0,0)$ the electron-flavour projector, and $m_W$ and $m_Z$ the weak gauge boson masses. The first term governs vacuum neutrino oscillations, with $U$ the Pontecorvo-Maki-Nakagawa-Sakata (PMNS) mixing matrix~\cite{Pontecorvo:1957qd,Maki:1962mu}, and $M^2 = \operatorname{diag}(m_1^2,m_2^2,m_3^2)$ is the diagonal matrix of squared neutrino masses. Since $\mathcal{H}_\mathrm{eff}$ only appears under a commutator, any contributions proportional to the identity vanish in the QKE. As such, we are free to make the replacement $M^2 \to \Delta M^2 = \operatorname{diag}(0,\Delta m_{21}^2,\Delta m_{31}^2)$, allowing us to compute the effective Hamiltonian using the experimentally determined neutrino squared mass splittings, $\Delta m_{ij}^2 = m_i^2 -m_j^2$. The second and third terms in~\eqref{eq:nu-effective-hamiltonian}, which are proportional to the Fermi constant, $G_F$, account for the coherent forward scattering of neutrinos on electrons and other neutrinos in the plasma. 

The neutrino energy density matrix is given by
\begin{equation}
    \varrho_\nu = \int \frac{\dd^3y}{(2\pi)^3} y\left[F^{(\nu)}(y) + \bar F^{(\nu)}(y)\right] = 2 \int \frac{\dd^3y}{(2\pi)^3} y \operatorname{Re}\left[F^{(\nu)}(y)\right],
\end{equation}
where $\bar F^{(\nu)}$ is the antineutrino density matrix, and the rightmost equality holds in the absence of CP violation and lepton asymmetries, in which case $\bar F^{(\nu)} = (F^{(\nu)})^T$. The presence of non-negligible lepton asymmetries introduces additional terms proportional to their magnitude into the effective Hamiltonian~\cite{Mangano:2011ip}. However, the magnitude of these asymmetries is expected to be of the same order as the observed baryon asymmetry, and so are typically neglected in SM computations of $N_\mathrm{eff}$. The total neutrino energy density contributing to gravitational interactions, $\rho_\nu$, is simply $\rho_\nu = \operatorname{Tr}[\varrho_\nu]$.

At $\mathcal{O}(G_F^2)$, there are five processes contributing to the neutrino collision operator, namely 
\begin{equation}
    \nu e^- \leftrightarrow \nu e^-,\quad \nu e^+ \leftrightarrow \nu e^+, \quad \nu \bar\nu \leftrightarrow e^- e^+,\quad  \nu  \nu \leftrightarrow \nu \nu, \quad \nu \bar \nu \leftrightarrow \nu \bar \nu.  
\end{equation}
Of these, the three involving electrons are related by crossing symmetry, and their gain kernels can be written in terms of the matrix map
\begin{equation}
    \mathcal{W}_{(a,b,c)}[X] = (a-m_e^2)^2 G_L X G_L + (b-m_e^2)^2G_R XG_R + m_e^2 c (G_L X G_R + G_R X G_L),
\end{equation}
with $G_L = \operatorname{diag}(g_L, \tilde g_L, \tilde g_L)$ and $G_R = g_R \mathbb{I}$ the left and right coupling matrices~\cite{Bennett:2020zkv}, respectively, as
\begin{equation}
    \mathcal{K}_\mathcal{G}^{(\nu e;\nu e)} = 32 G_F^2 \tilde f^{(e)}_2 f_4^{(e)} \mathcal{W}_{(s,u,t)}\left[F_3^{(\nu)}\right], \quad  \mathcal{K}_\mathcal{G}^{(\nu \bar \nu;e \bar e)} = 32 G_F^2 f^{(e)}_3 f_4^{(e)} \mathcal{W}_{(u,t,s)}\left[\left(\widetilde F_2^{(\nu)}\right)^T\right].
\end{equation}
Here $s = (Y_1 + Y_2)^2$, $t = (Y_1 - Y_3)^2$, and $u = (Y_1 - Y_4)^2$ are the usual Mandelstam variables, and the kernel for $\nu e^+ \leftrightarrow \nu e^+$ is found by replacing $(s,u,t) \to (u,s,t)$ in $\mathcal{K}_\mathcal{G}^{(\nu e;\nu e)}$. The remaining two processes have gain kernels
\begin{align}
    \mathcal{K}_\mathcal{G}^{(\nu\nu;\nu\nu)} &= 4 G_F^2 s^2\left( F_3^{(\nu)} \mathcal{T}\left[\widetilde{F}^{(\nu)}_2 F^{(\nu)}_4\right] + F_4^{(\nu)} \mathcal{T}\left[\widetilde{F}^{(\nu)}_2 F^{(\nu)}_3\right]\right), \notag\\
    \mathcal{K}_\mathcal{G}^{(\nu\bar\nu;\nu\bar\nu)} &= 8 G_F^2 u^2\left( \mathcal{T}\left[\left(\widetilde{F}^{(\nu)}_2\right)^T \left(F^{(\nu)}_4\right)^T\right] F_3^{(\nu)}  + \mathcal{T}\left[F_3^{(\nu)}\left(F^{(\nu)}_4\right)^T\right] \left(\widetilde{F}^{(\nu)}_2\right)^T\right),
\end{align}
with the relative factor of two arising due to the symmetry factor in the four neutrino process, and the trace map defined by $\mathcal{T}[X] = X + \operatorname{Tr}[X]\mathbb{I}$. Following~\cite{Bennett:2020zkv}, we use the values $g_L = 0.727$, $\tilde g_L = -0.273$, and $g_R = 0.233$, which include one-loop electroweak radiative corrections to the low energy neutrino-electron couplings~\cite{Erler:2013xha, Kumar:2013yoa}. Finally, as only left-helicity neutrino, and right-helicity antineutrino states are populated in the early Universe, we use $g_\nu^{\mathrm{sum}} = g_\nu^{\mathrm{spin}} = 1$.

During the MeV epoch, electromagnetic interactions are efficient enough that electrons and photons remain in equilibrium throughout decoupling. As a result, the QED plasma is described entirely by its combined temperature, $T_\mathrm{EM}$, in the absence of any chemical potentials. The equation governing the evolution of $T_\mathrm{EM}$ follows from requiring that the total stress-energy tensor is conserved, \textit{i.e.} $\nabla_\mu T^{\mu\nu} = 0$, where $\nabla$ denotes the covariant derivative. For a perfect fluid, $T^{\mu\nu} = \operatorname{diag}(\rho,P,P,P)$, with $\rho$ and $P$ the total energy density and pressure, respectively, such that the timelike component of the divergence gives the familiar fluid equation
\begin{equation}\label{eq:stress-energy-conservation}
    \nabla_\mu T^{\mu0} = Hx\left[\frac{\partial \rho}{\partial x} - \frac{\rho - 3P}{x}\right] = 0.
\end{equation}
This expression relates the evolution of the electromagnetic bath to that of neutrinos, and can be rewritten in terms of the neutrino collision operator after integrating and taking the trace of~\eqref{eq:qke-general}, as
\begin{equation}\label{eq:EMbath}
    \frac{\partial\rho_\mathrm{EM}}{\partial x} = \frac{\rho_\mathrm{EM} -3P_\mathrm{EM}}{x} - \frac{2}{Hx} \int \frac{\dd^3y_1}{(2\pi)^3}y_1 \operatorname{Tr}\left[\operatorname{Re}\left[\mathcal{C}^{(\nu)}_1[F]\right]\right],
\end{equation}
where we have used $\rho_\nu = 3P_\nu$ for massless neutrinos, and that the trace of the commutator is zero. At leading order, the electromagnetic energy density and pressure, $\rho_\mathrm{EM}$ and $P_\mathrm{EM}$, respectively, are just the sum of those for the electron and photon. However, as discussed at length in~\cite{Bennett:2019ewm}, finite temperature corrections to the QED equation of state introduce additional contributions starting at $\mathcal{O}(e^2)$, with $e$ the magnitude of the electron charge. We list the corrections up to $\mathcal{O}(e^5)$ in Appendix~\ref{app:FTQED}. As a final note, we handle neutrino oscillations using the adiabatic transfer of averaged oscillations (ATAO) method introduced in~\cite{Froustey:2020mcq}.

In our implementation, we simultaneously evolve the distribution functions for the three neutrino flavours alongside the temperature of the electromagnetic bath, $T_\mathrm{EM}$, assuming that all species begin in equilibrium. We additionally set $m_0 = m_{e,\mathrm{phys}}$, and choose our oscillation parameters following NuFIT-6.1~\cite{NuFIT61}, assuming normal mass ordering and fixing $\delta_\mathrm{CP} = 0$. 

\begin{figure}[t]
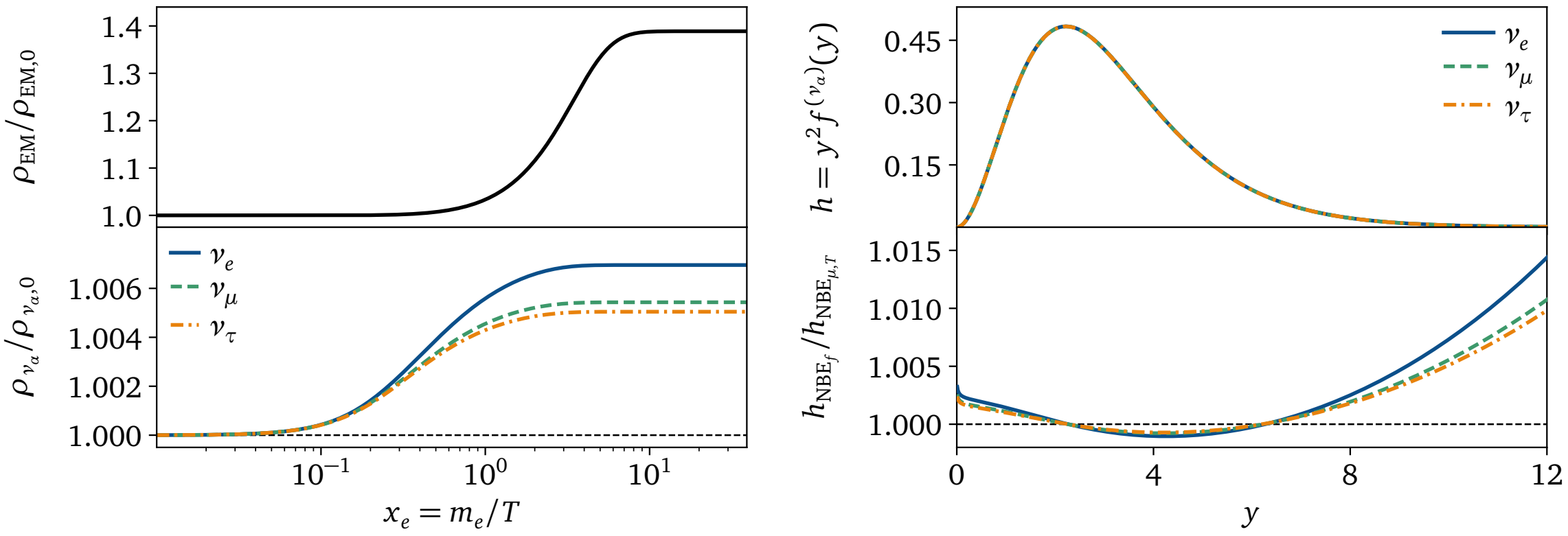

    \centering
    \includegraphics[width=0.49\linewidth,page=3]{figures/neff_evolution.pdf}
    \includegraphics[width=0.49\linewidth,page=4]{figures/neff_evolution.pdf}
    \caption{Left: Evolution of the electromagnetic and neutrino energy densities, normalised by their initial values. Right: Spectral shapes for each of the three neutrino flavours following decoupling. In both panels we use $m_0 = m_{e,\mathrm{phys}}$.}
    \label{fig:neff_evolution}
\end{figure}

Figure~\ref{fig:neff_evolution} shows the results of our SM neutrino decoupling calculation. In the left panel, we show the evolution of the comoving energy densities for the electromagnetic bath and each of the three neutrino species, normalised by their initial densities. As expected, the dominant effect of electron-positron annihilation is to reheat the electromagnetic bath, increasing its energy density by $38.89\%$. This corresponds to an increase in the comoving photon temperature of $39.80\%$, which sits just below the instantaneous decoupling prediction of approximately $40.10\%$. The remaining energy is transferred to the neutrino bath through weak interactions between electrons and neutrinos, increasing the energy densities of $\nu_{e}$, $\nu_\mu$ and $\nu_\tau$ by approximately $0.70\%$, $0.54\%$, and $0.50\%$, respectively. The additional reheating of $\nu_e$ is a consequence of their charged current interactions with electrons, which allow them to remain in equilibrium for slightly longer than the other two flavours.

Importantly, as the neutrino interaction rates increase with energy, those with larger momenta decouple later and consequently experience a greater degree of reheating. This is made readily apparent in the right panel of Figure~\ref{fig:neff_evolution}, where we show the normalised late-time distribution functions for each of the three neutrino species obtained using \nbef and \nbemuT. Whilst the difference between the distributions found using the two methods is negligible near the peak of the distribution, $\sim 0.1\%$, spectral distortions become important at large $y$, rising to an enhancement of approximately $1\%$ near $y = 12$. Once again, we also see preferential heating of electron neutrinos as a consequence of their enhanced coupling to the electromagnetic plasma.

To demonstrate the precision that is attainable using NBEs, we repeated our calculations using three sets of solver parameters, which we refer to as `fast', `default', and `precision', and which we list in Table~\ref{tab:neff-solver-settings}. In order of increasing computational cost, we find for each of the three settings
\begin{equation}\label{eq:sm-neff}
    N_\mathrm{eff} =\begin{cases}
        3.043939 \pm 0.000109, &\qquad \mathrm{fast}, \\
        3.043915 \pm 0.000010, &\qquad \mathrm{default}, \\
        3.043921 \pm 0.000002, &\qquad \mathrm{precision},
    \end{cases} 
\end{equation}
where the quoted uncertainties are purely numerical and estimate the $1\sigma$ interval. To estimate these uncertainties, we increased the precision of each component of our solver individually and added the resulting shifts in quadrature, whilst accounting for the additional uncertainty due to the random initialisation of our network. In each case, we use ten seeds for the base settings and six seeds for each variation in Table~\ref{tab:neff-solver-settings}. We show each of the individual contributions to the numerical uncertainty in Table~\ref{tab:neff-uncertainty-solver2}, and find that the largest contribution is due to the step size in $x$ for all three settings. The higher-precision results are within the uncertainties of the lower-precision results, validating this approach of quantifying numerical uncertainties. These calculations achieve a target precision in significantly less time compared to previous solvers: the `fast' calculation takes 8 minutes on a laptop CPU, and the `default' and `precision' calculations take 18 minutes and 91 minutes on an NVIDIA A30 GPU, respectively.

\begin{table}[tb]
    \centering
    {\fontsize{10.95pt}{14pt}\selectfont
    \setlength{\tabcolsep}{5pt}
    \begin{tabular}{llll}
    \toprule
    Setting & Precision & Default & Fast \\
    \midrule
 Batch size & $4000 \to 8000$ & $1000 \to 2000$ & $200\to 400$ \\
    Collision integral samples & $400 \to 800$ & same & $1000\to 2000$ \\
    \midrule
    Neutrino moment quadrature & $32 \to 64$ & same & $16\to 32$ \\
    EM-sector moment quadrature & $64 \to 128$ & same & $32\to 64$ \\
    Photon series truncation & $1000 \to 2000$ & same & same \\
    QED two-dimensional quadrature & $32 \to 64$ & same & $16\to 32$ \\
    \midrule
    $x_\mathrm{min}$ & $0.01 \to 0.005$ & $0.05 \to 0.025$ & $0.082\to 0.041$ \\
    \midrule
    $\Delta \log x_\mathrm{max}$ & $0.025 \to 0.0125$ & $0.1 \to 0.05$ & $0.1\to 0.05$ \\
    $\Delta \log x_\mathrm{min}$ & $0.02 \to 0.01$ & $0.06 \to 0.03$ & $=\Delta \log x_\mathrm{max}$ \\
    Relative tolerance $\epsilon_\mathrm{rel}$ & $10^{-6} \to 5\cdot 10^{-7}$ & $10^{-5} \to 5\cdot 10^{-6}$ & $10^{-3}\to 5\cdot 10^{-4}$\\
    Absolute tolerance $\epsilon_\mathrm{abs}$ & $10^{-8} \to 5\cdot 10^{-9}$ & same & $10^{-6}\to 5\cdot 10^{-7}$ \\
    \midrule
    Minimum fixed-point iterations & $0 \to 10$ & same & same \\
    \bottomrule
    \end{tabular}
    \caption{Solver settings varied for the uncertainty estimate of Table~\ref{tab:neff-uncertainty-solver2}. We write $a\to b$ for each entry, with $a$ the default value and $b$ the increased-precision value used for the solver uncertainty estimate. Here, `same' indicates that both values coincide with those in the `Precision' column.}
    \label{tab:neff-solver-settings}}
\end{table}

\begin{table}[t]
    \centering
    \begin{tabular}{lrrr}
    \toprule
    Uncertainty [$10^{-6}$] & Precision & Default & Fast \\
    \midrule
    Seed statistics (single run) & $\pm 1.2$ & $\pm 4.2$ & $\pm 65$ \\
    \midrule
    Monte Carlo sampling (batch size) & $\pm 0.8$ & $\pm 2.2$ & $\pm 33$ \\
    Monte Carlo sampling (collision integral) & $\pm 0.6$ & $\pm 2.2$ & $\pm 33$\\
    Moment quadrature & $\pm 0.6$ & $\pm 2.2$ & $\pm 4$ \\
    Evolution starting point & $\pm 0.6$ & $\pm 2.2$ & $\pm 39$\\
    Step size controller & $\pm 1.2$ & $\pm 7.1$ & $\pm 53$ \\
    Fixed-point iteration convergence & $\pm 0.6$ & $\pm 2.2$ & $\pm 33$ \\
    \midrule
    Total & $\pm 2.2$ & $\pm 9.6$ & $\pm 109$ \\
    \bottomrule
    \end{tabular}
    \caption{Contributions to the solver uncertainties given in~\eqref{eq:sm-neff} from each identifiable source, and for each of the three solver settings. The totals are found by adding each of the individual contributions in quadrature. We use ten seeds for the default configs and six seeds for each of the variations in Table~\ref{tab:neff-solver-settings}.}
    \label{tab:neff-uncertainty-solver2}
\end{table}

In the same spirit, we investigate the sensitivity of our result to the neutrino oscillation parameters by varying each within its $3\sigma$ experimental confidence interval following \cite{Bennett:2020zkv}, as well as considering those for both the normal and inverted mass hierarchy. We find that the largest uncertainty arises due to the solar mixing angle, $\theta_{12}$. We summarise the individual contributions in Table~\ref{tab:neff-uncertainty-experiment}, and combining all contributions in quadrature, our final result is
\begin{equation}\label{eq:Neff-best}
     N_\mathrm{eff}=3.043921 \pm 0.000002\,(\mathrm{solver})\pm 0.000019 \, (\mathrm{experiment}).
\end{equation}

\begin{table}[t]
    \centering
    \begin{tabular}{l r}
    \toprule
    Uncertainty [$10^{-6}$] \\
    \midrule
$\sin^2\theta_{12}$ ($3\sigma$ band) & $\pm 18$ \\
    $\sin^2\theta_{13}$ ($3\sigma$ band) & $\pm 3$ \\
    $\Delta m^2_{21}$ ($3\sigma$ band) & $\pm 2$ \\
    Neutrino mass ordering (NO $\to$ IO) & $+7$ \\
    \midrule
    Total & $\pm 19$ \\
    \bottomrule
    \end{tabular}
    \caption{Contributions to the experimental uncertainty given in~\eqref{eq:Neff-best}. Here, NO and IO refer to the normal and inverted mass hierarchies, respectively, and the total uncertainty is found by adding each of the individual contributions in quadrature.}
    \label{tab:neff-uncertainty-experiment}
\end{table}

Finally, to make the comparison with previous works apparent, we repeat our precision calculation using the same choice of neutrino oscillation parameters as~\cite{Bennett:2020zkv} and truncating the finite-temperature corrections at $\mathcal{O}(e^3)$ to yield
\begin{equation}
    N_\mathrm{eff} = 3.043899 \pm 0.000002\,(\mathrm{solver}) \pm 0.000041\,(\mathrm{experiment)},
\end{equation}
which is in excellent agreement with their result. Whilst the updated NuFIT-6.1 oscillation parameters roughly halve the experimental uncertainty in our prediction for $N_\mathrm{eff}$, our numerical uncertainty remains an order of magnitude smaller.

We stress, however, that the uncertainties quoted above do not account for the remaining theoretical uncertainties in the determination of $N_\mathrm{eff}$, which arise from \textit{e.g.} higher order corrections to the neutrino-electron interaction rates~\cite{Jackson:2023zkl,Drewes:2024wbw}, the incomplete treatment of electron mass effects in the $\mathcal{O}(e^4)$ and $\mathcal{O}(e^5)$ finite-temperature corrections to the QED equation of state~\cite{Bennett:2020zkv,Escudero:2025kej}, positronium formation~\cite{Binder:2024vmy}, and self-refraction via resolved anisotropy~\cite{Hansen:2020vgm}. The first, for example, has been estimated to contribute at around the $10^{-5}$ level~\cite{Drewes:2024wbw}, an order of magnitude larger than our numerical uncertainty. However, whilst the increased precision from NBEs may have little impact on the present SM determination of $N_\mathrm{eff}$, it will allow the individual contributions of each correction to be meaningfully included in the calculation once they become available.

\subsection{Axion-like particle production}
Axion-like particles (ALPs) are a promising DM candidate that arise in a plethora of extensions to the SM, and are a general prediction of models with spontaneously broken global symmetries~\cite{Marsh:2015xka,OHare:2024nmr}. At low masses, axions are typically produced non-thermally in the early Universe via the misalignment mechanism. However, axions with electromagnetic or leptonic couplings may also be produced via lepton scattering or the Primakoff process. Importantly, axions produced via these mechanisms may be relativistic through neutrino decoupling and BBN, and as a result, contribute to $N_\mathrm{eff}$.

In this section we apply NBEs to the ALP production models of~\cite{Barbieri:2026ewj}, who consider the effective Lagrangian for ALPs coupled to leptons and photons,
\begin{equation}\label{eq:ALPLagrangian}
    \mathcal{L}_{a}\supset \sum_\ell c_\ell \frac{\partial_\mu a}{2f_{a}}\bar\ell \gamma^\mu\gamma^5\ell + \frac{1}{4} g_{a\gamma} a F_{\mu\nu}\tilde F^{\mu\nu},
\end{equation}
where $f_{a}$ denotes the axion decay constant, $c_\ell$ is the dimensionless coupling to each lepton, $\ell = \{e,\mu,\tau\}$, and $g_{a\gamma}$ is the axion-photon coupling strength. Here $F_{\mu\nu}$ is the photon field strength tensor, whilst $\tilde F_{\mu\nu}$ is its dual. Following~\cite{Barbieri:2026ewj}, we choose the axion mass such that they are effectively massless, $m_{a,\mathrm{phys} }= 10^{-3}\,\mathrm{eV}$, and consider the two scenarios in which just one of the couplings to leptons or photons is active. In the first, ALPs are produced in the processes lepton pair annihilation, $\ell^+\ell^- \leftrightarrow a \gamma$, and Compton scattering, $\ell^\pm \gamma \leftrightarrow \ell^\pm a$, for which the squared amplitudes are given by
\begin{align}
    \left|\mathcal{M}^{(a\gamma;\ell\bar \ell)}\right|^2 =& \frac{4c_\ell^2 e^2}{f_a^2} \frac{m_\ell^2}{(m_\ell^2 - t)^2(m_\ell^2 -u)^2} \bigg\{s^2(m_\ell^2 -u)(-m_\ell^2 +s+u)-m_a^6(3m_\ell^2-u) \notag \\
    &- m_a^4\left[m_\ell^4 -m_\ell^2 (5s+2u)+u(s+u)\right]-m_a^2s^2(3m_\ell^2-u)\bigg\}, \notag\\
    \left|\mathcal{M}^{(a\ell;\gamma \ell)}\right|^2 =& \frac{4c_\ell^2 e^2}{f_a^2} \frac{m_\ell^2}{(m_\ell^2 - s)^2(m_\ell^2 -u)^2} \bigg\{-t^2(m_\ell^2 -u)(-m_\ell^2 +t+u)+m_a^6(3m_\ell^2-u) \notag \\
    &+ m_a^4\left[m_\ell^4 -m_\ell^2 (5t+2u)+u(t+u)\right]+m_a^2t^2(3m_\ell^2-u)\bigg\}.
\end{align}
In the second scenario, we assume that ALPs are produced solely via the Primakoff process, $q\gamma \leftrightarrow qa$, with $q$ some charged SM particle, for which the amplitude is
\begin{align}
    \left|\mathcal{M}^{(aq;\gamma q)}\right|^2 =& \frac{N^c_q e^2 Q^2_q g_{a\gamma}^2}{(t-m_\gamma^2)^2} \bigg\{-2m_q^2 m_a^4 -t\left[m_a^4 +2(s-m_q^2)^2 -2m_a^2(s+m_q^2)\right] \notag\\
    &-2t^2(s-m_a^2) - t^3\bigg\}.
\end{align}
Here $Q_q$ and $N^c_q$ denote the electric charge and number of colours of species $q$, we have summed over both the spins and colours of all species, and the propagator is normalised by the effective plasma mass
\begin{equation}
    m_\gamma^2 = e^2 \sum_{i} Q_i^2 \frac{n_i^2}{\rho_i}, 
\end{equation}
which reduces to the usual plasma frequency in the non-relativistic limit, $\rho_i \simeq m_i n_i$. 

In line with~\cite{Barbieri:2026ewj}, we set $c_\ell = 1$, assume that the SM background remains in thermal equilibrium throughout, and that both quarks and leptons contribute above $1\,\mathrm{GeV}$, whilst only leptons contribute below $100\,\mathrm{MeV}$, interpolating the plasma mass in the intermediate region. Additionally, we assume that the population of relativistic ALPs contributing to gravitational interactions during their production is negligible. The Hubble parameter therefore evolves as
\begin{equation}
    H^2 = \frac{\rho_\mathrm{SM}}{3M_\mathrm{Pl}^2} = \frac{\pi^2}{90M_\mathrm{Pl}^2} g_{*\rho}T_\mathrm{SM}^4,
\end{equation}
with $g_{*\rho}$ the effective number of degrees of freedom contributing to energy density which we evolve according to~\cite{Saikawa:2018rcs}, and $M_\mathrm{Pl}$ the reduced Planck mass. The contribution to $N_\mathrm{eff}$ from ALPs at late times is then given by
\begin{equation}
    \Delta N_\mathrm{eff} = \frac{8}{7}\left(\frac{11}{4}\right)^\frac{4}{3} \frac{\rho_a}{\rho_\gamma}.
\end{equation}
To determine $\rho_a$, we evolve the full ALP distribution function using \nbef, assuming a vanishing initial abundance.

\begin{figure}
    \centering
    \includegraphics[width=0.49\linewidth,page=1]{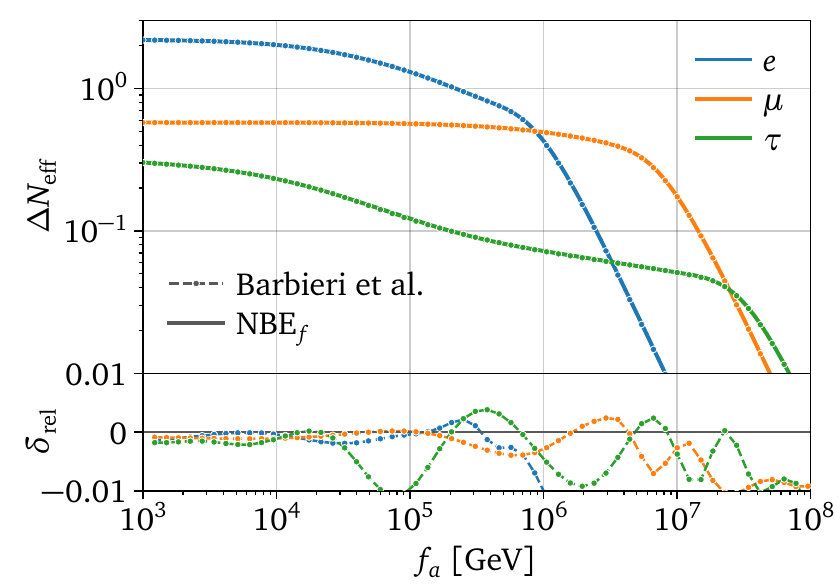}
    \includegraphics[width=0.49\linewidth,page=2]{figures/neff_alp.pdf}
    \caption{Contributions to $N_\mathrm{eff}$ from ALP production. In the left panel, we show the change in $N_\mathrm{eff}$ for an ALP coupled to each of the charged leptons, with each run conditioned on the ALP decay constant, $f_{a,\mathrm{phys}}$. In the right panel, we show how $N_\mathrm{eff}$ is modified by Primakoff ALP production across five initial temperatures, $T_{0,\mathrm{phys}} = \{0.1,1,10,100,10^3\}\,\mathrm{GeV}$, with each run conditioned on the axion-photon coupling strength, $g_{a\gamma,\mathrm{phys}}$. The comparison curves are taken from~\cite{Barbieri:2026ewj} after correcting a phase space sampling error. See the main text for more details.
    }
    \label{fig:neff_alp}
\end{figure}

Figure~\ref{fig:neff_alp} shows the results of our evolution. In the left panel, we show the contribution to $N_\mathrm{eff}$ from ALPs coupled to each of the three lepton flavours, with distribution functions conditioned on $f_{a,\mathrm{phys}}$. Despite the ALP couplings to leptons scaling with the lepton mass, we find that electrophilic ALPs give the largest contribution to $N_\mathrm{eff}$. Whilst this may initially seem counterintuitive, it follows naturally once one realises that electrophilic ALPs stay in equilibrium with the SM bath for longer, and so receive a larger fraction of the entropy released as SM species annihilate. 

In the right panel, we show the corresponding results for Primakoff ALP production. As the Primakoff production rate grows more rapidly with temperature than Hubble, ALP production is heavily dependent on the initial temperature. In line with~\cite{Barbieri:2026ewj}, we therefore train a separate \nbef conditioned on $g_{a\gamma,\mathrm{phys}}$ for five initial temperatures $T_{0,\mathrm{phys}} \in \{0.1,1,10,100,10^3\}\,\mathrm{GeV}$.

In both scenarios, we find percent level agreement with~\cite{Barbieri:2026ewj} after correcting for an incorrect angular integration range in their implementation. Importantly, we obtain each of our curves with just a single Boltzmann solve, demonstrating that NBEs are capable of accurately screening entire parameter spaces.

\subsection{Low-scale reheating}
We now turn our attention to the problem of low-scale reheating. The radiation-dominated era of the Universe is typically thought to arise through a process known as reheating, where the decay of a heavy, non-relativistic particle populates the SM thermal bath. This is typically assumed to have occurred at very high temperatures, with the non-relativistic particle an ultra-massive inflaton. However, it is entirely possible that a long-lived particle other than the inflaton existed in the early Universe, in which case its decay could have been responsible for a so-called low-scale reheating. If this late reheating occurs near the MeV epoch, it can have a significant impact on neutrino decoupling. Self-refraction caused by anisotropies can further enhance this effect~\cite{Ovchynnikov:2026vlq}.

In~\cite{Barbieri:2025moq} the authors consider such a model, where a late-decaying ultra-massive scalar field, $\phi$, decays exclusively to electromagnetic species. It follows that for sufficiently late reheating, neutrinos will not fully thermalise with the electromagnetic bath before decoupling entirely, modifying $N_\mathrm{eff}$. In comoving variables, the evolution of the  non-relativistic scalar field with decay width $\Gamma_\phi$ is
\begin{equation}\label{eq:phi-evolution}
    Hx \frac{\partial\rho_\phi}{\partial x} = (H-\Gamma_\phi) \rho_\phi.
\end{equation}
We therefore find that the SM electromagnetic energy density evolution,~\eqref{eq:EMbath}, acquires the modified form
\begin{equation}\label{eq:EMbath-reheating}
    \frac{\partial\rho_\mathrm{EM}}{\partial x} = \frac{\rho_\mathrm{EM} -3P_\mathrm{EM}}{x} + \frac{1}{Hx}\left\{\Gamma_\phi\rho_\phi- 2\int \frac{\dd^3y_1}{(2\pi)^3}y_1 \operatorname{Tr}\left[\operatorname{Re}\left[\mathcal{C}^{(\nu)}_1[F]\right]\right]\right\},
\end{equation}
whilst the neutrino collision operator takes its usual form. Prior to radiation domination, the heavy species dominates the total energy density, such that its physical energy density evolves according to
\begin{equation}
    \rho_{\phi,\mathrm{phys}}(t) = \frac{4}{3t^2} M_{\mathrm{Pl,phys}}^2,
\end{equation}
with $t$ the physical time parameter. We therefore choose the initial comoving energy density, $\rho_{\phi}(x_0)$ to coincide with that at $T = 20\,\mathrm{MeV}$, long before the reheating epoch near $1\,\mathrm{MeV}$, or equivalently $t \simeq 1\,\mathrm{s}$. To evolve $\rho_\phi$, we note that the solution to~\eqref{eq:phi-evolution} is
\begin{equation}
    \rho_{\phi}(x) = \rho_\phi(x_0)\left(\frac{x}{x_0}\right) \exp\left[-\frac{\Gamma_\phi (x_0)}{H(x_0)}l(x)\right], \qquad l(x) = \frac{H(x_0)}{x_0}\int_{x_0}^{x} \frac{\dd x'}{H(x')}. 
\end{equation}
Taken alone, the above expression is easy to evaluate, as it features a 1d integral that solely depends on the previous time steps. However, the evolution of $\rho_\phi$ depends implicitly on the late reheating temperature, $T_\mathrm{RH}$, through the scalar decay rate as
\begin{equation}
    T_{\mathrm{RH,phys}} \simeq 0.7\,\mathrm{MeV} \left[\frac{\Gamma_{\phi,\mathrm{phys}}}{\mathrm{s}^{-1}}\right]^{\frac{1}{2}}.
\end{equation}
This would appear to preclude runs conditional on $T_\mathrm{RH}$, as at each $x$ point we would require a set of solutions at all previous $x$ with the same $T_\mathrm{RH}$, necessitating one full solve for each value of the parameter. However, we can also notice that $l(x)$ satisfies its own differential equation
\begin{equation}
    \frac{\partial l}{\partial\log x} = \frac{x}{x_0} \frac{H(x_0)}{H(x)}, \qquad l(x_0) = 0,
\end{equation}
which can be treated in the same manner as the Boltzmann equation, with $l(x)$ now a prediction of the neural network. In practice, as $l(x)$ grows rapidly with $x$, $\sim x^{3/2}$ during matter domination, and $\sim x^2$ during radiation domination, we instead predict the $\mathcal{O}(1)$ parameter
\begin{equation}
    \lambda(x) = 1 + \log\left(1+l(x)\right), \qquad \frac{\partial\lambda}{\partial\log x} = e^{{1-\lambda}} \frac{\partial l}{\partial\log x},\qquad \lambda(x_0) = 1.
\end{equation}

\begin{figure}
    \centering
    \includegraphics[width=0.49\linewidth,page=1]{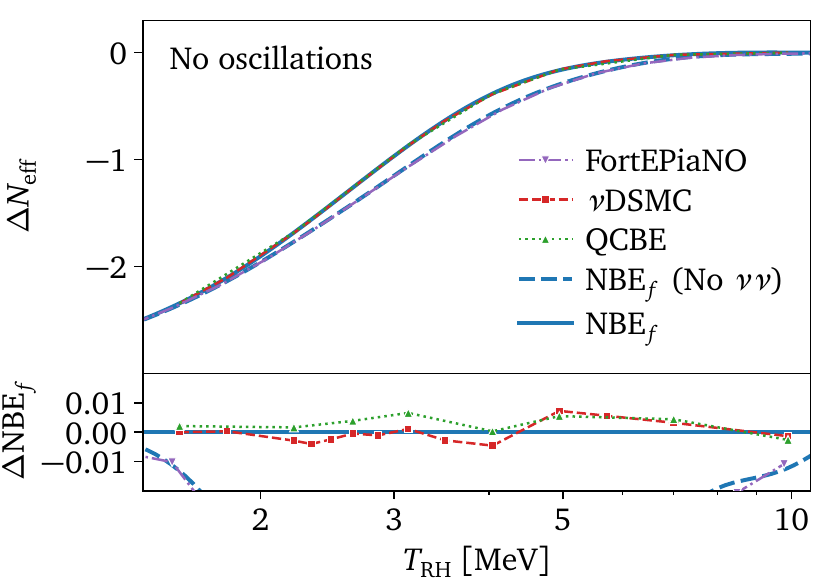}
    \includegraphics[width=0.49\linewidth,page=2]{figures/neff_reheating.pdf}
    \caption{Modifications to $N_\mathrm{eff}$ in the late-reheating scenario, without (left) and with (right) neutrino oscillations included in the evolution. The \texttt{FortEPiaNO}, $\nu$\texttt{DSMC}, and \texttt{QCBE} comparison curves are taken from~\cite{Barbieri:2025moq} and~\cite{Akita:2026xwu}. In the lower panels, we show the difference $\Delta\mathrm{NBE}_f = N_\mathrm{eff} - N_\mathrm{eff}^{\mathrm{NBE}_f}$ from the full \nbef prediction in each scenario. See the text for more details about the remaining curves.}
    \label{fig:neff_reheating}
\end{figure}

Figure~\ref{fig:neff_reheating} shows the modifications to $N_\mathrm{eff}$ due to late reheating as a function of the reheating temperature, $T_\mathrm{RH,phys}$. In the left panel, we neglect neutrino oscillations and find excellent agreement with both $\nu$\texttt{DSMC} and~\texttt{QCBE}~\cite{Akita:2026xwu}. On the other hand, we find a significant disagreement between our results and those of~\cite{Barbieri:2025moq}, which is alleviated once we neglect neutrino self-interactions from our evolution. As neutrino self-interactions conserve the total energy density in the neutrino bath, it may seem unusual that they can have such a large impact on $N_\mathrm{eff}$. Upon closer inspection, however, the reason for this shift becomes clear. The entropy injected into the electromagnetic bath by decays of the massive scalar is transferred to the neutrino bath through annihilations and scattering, with a mild preference for electron neutrinos through the additional charged current vertex. As such, electron neutrinos are produced at a slightly larger rate than $\nu_\mu$ and $\nu_\tau$, and the momentum modes that are most efficiently populated by annihilations eventually become Pauli blocked, slowing entropy transfer to the neutrino bath. Neutrino self-interactions redistribute this entropy between different momentum modes, alleviating Pauli blocking and suppressing inverse annihilations, allowing entropy to flow more efficiently into the neutrino bath.

In the right panel of Figure~\ref{fig:neff_reheating} we include oscillations in our analysis, which provide a secondary mechanism through which the population of electron neutrinos can be redistributed throughout the neutrino bath. In line with our reasoning above, this increases $\Delta N_\mathrm{eff}$ at intermediate reheating temperatures, \textit{e.g.} by approximately $0.061$ at $T_\mathrm{RH,phys} = 2.8\,\mathrm{MeV}$, as well as reducing the discrepancy between NBEs and~\texttt{FortEPiaNO} to a maximum of $0.017$ across all values of $T_\mathrm{RH,phys}$. We again find excellent agreement with the $\nu$\texttt{DSMC} results of \cite{Akita:2026xwu}, with a maximum deviation in $\Delta N_\mathrm{eff}$ below 0.01, and highlight that each of the curves in Figure~\ref{fig:neff_reheating} is obtained with just a single training, despite the expansion of the Universe itself depending on the conditioning parameter. 

\section{Leptogenesis}
\label{sec:leptogenesis}
The origin of the baryon-antibaryon asymmetry in the observable Universe has yet to be explained. Its late-time magnitude, however, is known to better than $1\%$. Combining measurements of the CMB and primordial element abundances, the most precise determination to date finds the net baryon to photon ratio
\begin{equation}
    \eta_B \equiv \frac{n_B - n_{\bar B}}{n_\gamma} = (6.120 \pm 0.038)\cdot10^{-10},
\end{equation}
where $n_B$ and $n_{\bar{B}}$ are the baryon and antibaryon number densities, respectively~\cite{Yeh:2026pil}. Generating this asymmetry from an initially baryon-symmetric Universe requires the three Sakharov conditions to be met: baryon number must be violated, $CP$ symmetry must be violated, and there must be a departure from thermal equilibrium. 

One possibility is that early-Universe baryon number violating processes are directly responsible for this asymmetry. Alternatively, this asymmetry may have originated in the lepton sector, a mechanism known as leptogenesis. In leptogenesis models, the lepton asymmetry is typically generated through oscillations between sterile neutrinos~\cite{Akhmedov:1998qx}, or via the asymmetric decay of a heavy Majorana neutrino~\cite{Fukugita:1986hr}. This asymmetry is then transferred to the baryon sector at very high temperatures via sphaleron processes, which interconvert baryons and leptons whilst conserving $B-L$, the difference between the baryon and lepton numbers, $B$ and $L$, respectively. Notably, however, at these same high temperatures, processes such as inverse decays can \textit{wash out} the lepton asymmetry, and by proxy any baryon asymmetry. The surviving baryon asymmetry at late times is therefore that which is present when the sphaleron process freezes out. 

Predicting the late-time baryon asymmetry from leptogenesis therefore requires us to track both the production of a lepton asymmetry and its complex interplay with the baryon sector as the Universe cools. Owing to the third Sakharov condition, a leptogenesis solver must also be sensitive to non-equilibrium behaviour. In this section we apply NBEs to the problem of so-called \textit{vanilla} leptogenesis, in which the asymmetry is generated by a heavy Majorana neutrino decay.

\subsection{Vanilla leptogenesis}

In this section we consider the vanilla leptogenesis model discussed in~\cite{Granelli:2026goh}, in which an unflavoured, heavy Majorana neutrino, $N_1$, is coupled to the left-handed lepton, and Higgs doublets, $L$ and $H$, respectively, through the type-I seesaw Lagrangian
\begin{equation}
    \mathcal{L}_\mathrm{Type-I} \supset - y_{\alpha 1} \bar L_\alpha \tilde H P_R N_1 + \mathrm{h.c.},
\end{equation}
where $y_{\alpha 1}$ are the components of the Yukawa matrix for lepton flavour $\alpha \in \{e,\mu,\tau\}$, $P_R$ is the right-chiral projection operator, and $\tilde H = i \sigma_2 H^*$, with $\sigma_2$ the second Pauli matrix. As a result of interference between tree-level and one-loop decay amplitudes, the decay rates for $N_1 \to L H$ and $N_1 \to \bar LH^*$ differ, leading to a lepton asymmetry. Following~\cite{Hahn-Woernle:2009jyb} and~\cite{Granelli:2026goh}, we parameterise this asymmetry as
\begin{equation}
    \varepsilon_{N_1} = \frac{\sum_\alpha \left(\Gamma_{N_1\to\bar L_\alpha H^*} - \Gamma_{N_1\to L_\alpha H}\right)}{\Gamma_{N_1}^{\mathrm{tot}}}, \qquad \Gamma_{N_1}^{\mathrm{tot}} = \sum_\alpha \left(\Gamma_{N_1\to L_\alpha H} + \Gamma_{N_1\to\bar L_\alpha H^*}\right),
\end{equation}
which counts the net change in $B-L$ per $N_1$ decay. Owing to its large Yukawa coupling, $y_{\phi_2 t} \sim \mathcal{O}(1)$, the top quark also plays a key role in the evolution of the asymmetries through the scattering process $N_1 L \leftrightarrow \bar t_R Q$ and its permutations, where $Q$ and $t_R$ are the third generation quark doublet and the right-handed top quark, respectively. In addition to populating and depleting the bath of $N_1$, these processes change $L$ by one unit. With an excess of leptons over antileptons, processes that deplete lepton number proceed faster than their charge conjugates, whilst those that produce leptons are more strongly Pauli blocked. The opposite is true with an overabundance of antileptons, such that the total lepton number, and consequently $n_{B-L}$, the density of $B-L$, is always driven towards zero by top quark scattering processes. 

To evolve the lepton asymmetry, it is particularly convenient to define the lepton asymmetry distribution function $f^{(\Delta L)} \equiv f^{(\bar L)} - f^{(L)}$. Taking the difference between the Boltzmann equations for the lepton and antilepton doublets, we therefore find that the asymmetry distribution evolves according to the Boltzmann equation
\begin{equation}\label{eq:LBmL-boltzmann}
    Hx \pderiv{f_1^{(\Delta L)}}{x} = \mathcal{C}^{(\bar L)}_1[f] - \mathcal{C}^{(L)}_1[f].
\end{equation}
As we do not evolve the baryon asymmetry, the number density associated with this distribution function can be identified with $B-L$. As such, integrating~\eqref{eq:LBmL-boltzmann} and normalising by the photon density, we obtain the evolution equation for $N_{B-L} = n_{B-L}/n_\gamma$
\begin{equation}\label{eq:BmLevo}
    \frac{\dd N_{B-L}}{\dd x} = \frac{\mathcal{I}^{(\bar L)}[f]-\mathcal{I}^{(L)}[f]}{Hx n_\gamma} \equiv \varepsilon_{N_1} S(x) - W(x) N_{B-L}, \quad \mathcal{I}^{(a)}[f] = g_a \int \frac{d^3y_1}{(2\pi)^3} \mathcal{C}^{(a)}_1[f].
\end{equation}
The first term accounts for $B-L$ production from heavy neutrino decays, whilst the latter accounts for washout from all sources. To obtain $S(x)$, we first separate the Boltzmann equation for $N_1$ into its decay and scattering terms
\begin{equation}
    Hx\pderiv{f^{(N_1)}_1}{x} = \mathcal{C}_{\mathrm{dec},1}^{(N_1)}[f] + \mathcal{C}_{\mathrm{scat},1}^{(N_1)}[f],
\end{equation}
where the decay term also includes inverse decays. The normalised, net decay rate is therefore
\begin{equation}
    S(x) = -\frac{1}{n_\gamma} \frac{\dd n_{N_1}}{\dd x}\Bigg|_\mathrm{dec} = -\frac{\mathcal{I}_\mathrm{dec}^{(N_1)}[f]}{Hx n_\gamma}.
\end{equation}
The washout term follows from setting $\varepsilon_{N_1} = 0$ in~\eqref{eq:BmLevo}, and is given by
\begin{equation}
    W(x) N_{B-L} = \frac{\mathcal{I}^{(L)}[f]-\mathcal{I}^{(\bar L)}[f]}{Hx n_\gamma} \Bigg|_{\varepsilon_{N_{1}} = 0}.
\end{equation}
Following~\cite{Hahn-Woernle:2009jyb}, we assume that the asymmetries have equilibrium shape. Physically, this is the assumption that the fractional asymmetry at each momentum is constant, and that the Standard Model bath remains in equilibrium throughout the evolution. It follows that $f^{(\Delta L)}_1 = (4/3) N_{B-L} f_{1,\mathrm{eq}}^{(L)}$, where the factor of $4/3$ is the ratio of photon to ultrarelativistic lepton number densities at equilibrium. The relevant set of amplitudes entering our collision integrals is
\begin{align}
    \left|\mathcal{M}^{(N_1;LH)}\right|^2&= 16\pi \Gamma_{N_1}^{\mathrm{tot}} m_{N_1}, \notag\\
    \left|\mathcal{M}^{(N_1 L;\bar t_R Q)}\right|^2 &= 96\pi y_{\phi_2 t}^2 \frac{\Gamma^{\mathrm{tot}}_{N_1}}{ m_{N_1}} \left(1-\frac{ m_{N_1}^2}{s}\right), \notag\\
    \left|\mathcal{M}^{(N_1 Q; L t_R)}\right|^2 &= \left|\mathcal{M}^{(N_1 \bar t_R; L \bar Q)}\right|^2 = 96\pi y_{\phi_2 t}^2 \frac{\Gamma^{\mathrm{tot}}_{N_1}}{ m_{N_1}} \left(1-\frac{ m_{N_1}^2}{t}\right),
\end{align}
where we have summed over all spin channels, and both isospin components of the lepton doublet, and we fix $y_{\phi_2 t} = 0.95$ in line with~\cite{Granelli:2026goh}. The amplitudes for scattering on the charge conjugate partners, \textit{e.g.} $N_1 \bar L \leftrightarrow t_R \bar Q$ take the same form, and must be included in the collision integrals separately.

In our implementation, we simultaneously evolve the distribution function of $N_1$ and the normalised $B-L$ density, $N_{B-L}$, and following~\cite{Granelli:2026goh}, we parameterise the strength of $N_1$ interactions through the washout parameter
\begin{equation}
    K = \frac{\Gamma_{N_1}^\mathrm{tot}}{H}\Bigg|_{T = m_{N_1}}.
\end{equation}
We additionally assume that there is no primordial $B-L$ asymmetry, and solve the system for both a vanishing initial $N_1$ density, and for $N_1$ beginning in equilibrium with the SM thermal bath.

\begin{figure}
    \centering
    \includegraphics[width=0.49\linewidth,page=1]{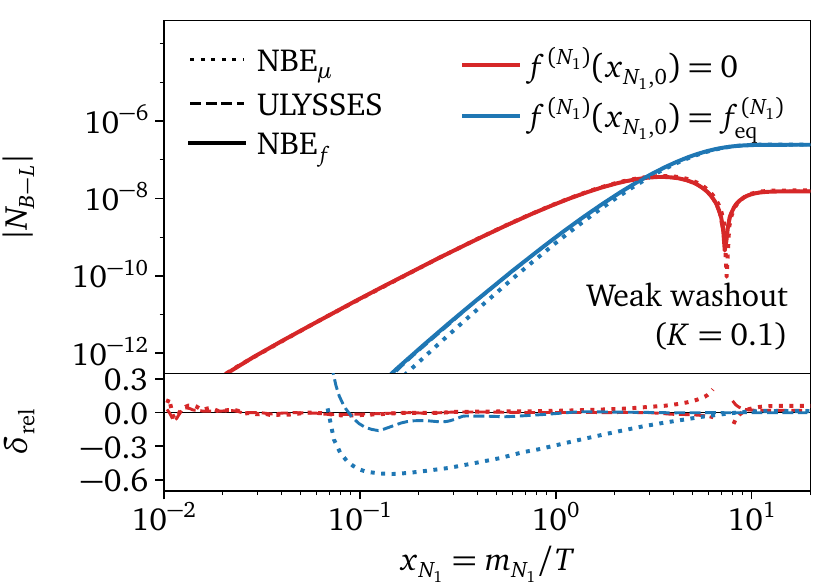}
    \includegraphics[width=0.49\linewidth,page=2]{figures/vanilla_leptogenesis.pdf}
    \caption{Evolution of the normalised $B-L$ density, $|N_{B-L}|$ in our vanilla leptogenesis model, left) for the weak washout scenario, and right) for the strong washout scenario, where $K$ is the washout parameter. The blue curves show the evolution when the heavy neutrino, $N_1$, begins in equilibrium with the SM, whilst the red curves show the evolution when $N_1$ has vanishing initial abundance. The comparison curves show the results using~\texttt{ULYSSES}~\cite{Granelli:2026goh}. See the main text for more details.}
    \label{fig:ulysses}
\end{figure}

\begin{figure}
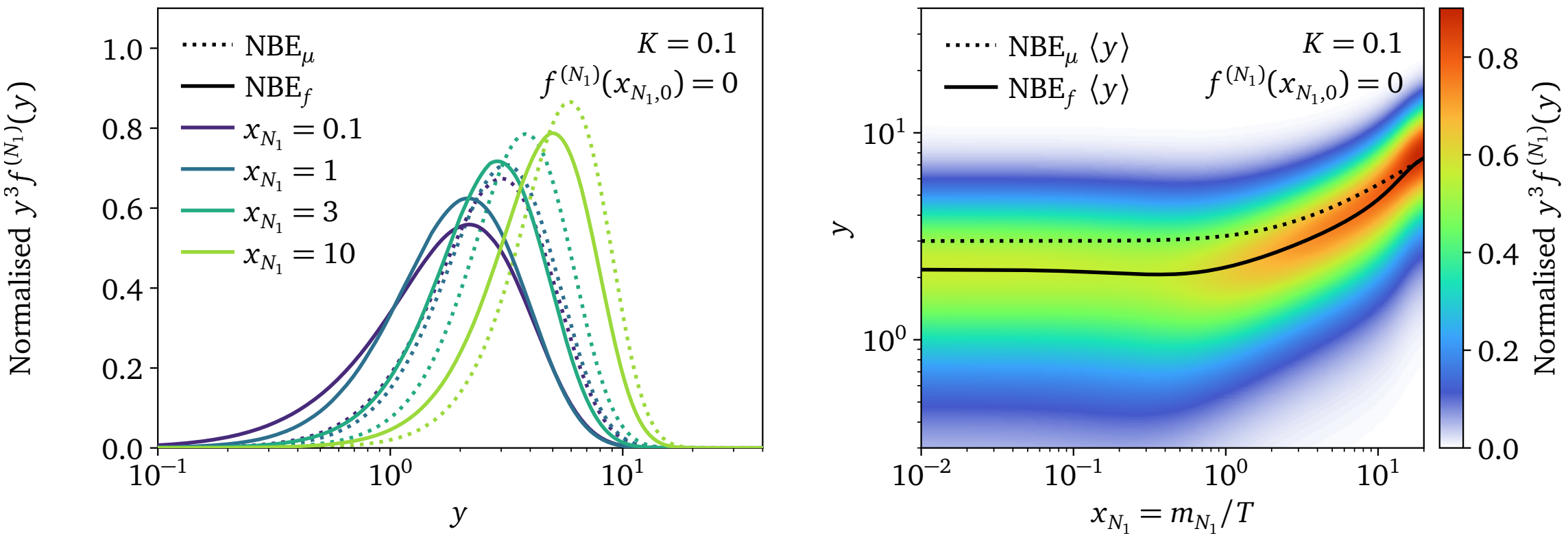

    \centering
    \includegraphics[width=0.49\linewidth,page=3]{figures/vanilla_leptogenesis.pdf}
    \includegraphics[width=0.49\linewidth,page=4]{figures/vanilla_leptogenesis.pdf}
    \caption{Heavy neutrino distribution functions during leptogenesis for the weak washout scenario, assuming vanishing initial $N_1$ abundance. In the left panel, we show the distribution functions using \nbemu and \nbef at several fixed $x_{N_1}$. In the right panel we instead show the full evolution using \nbef and overlay the mean momentum found using \nbemu with a dotted curve.}
    \label{fig:vanilla_f}
\end{figure}

Figure~\ref{fig:ulysses} shows the evolution of $|N_{B-L}|$ as a function of the variable $x_{N_1} = m_{N_1}/T$ for the weak and strong washout regimes, which correspond to $K = 0.1$ and $K = 10$, respectively. In both regimes, we find excellent late-time agreement between \nbef and \texttt{ULYSSES v3.0.2}, with the discrepancies at early times attributable to differences in numerical precision. Additionally, in the scenarios with no initial abundance, we see characteristic `dips' in $N_{B-L}$, which occur at $x_{N_1} \simeq 7.3$ and $x_{N_1} \simeq 1.2$ in the weak and strong washout scenarios, respectively, where $N_{B-L}$ passes through zero. This is due to the fact that at early times, $B-L$ is primarily generated through inverse decays into $N_1$, with the opposite sign to the $B-L$ later induced by the decays of $N_1$.

Notably, with the exception of some slight differences at intermediate $x_{N_1}$, we find very few differences in the evolution of $N_{B-L}$ between the runs using \nbemu and \nbef, which might suggest that kinetic equilibrium is a good approximation. However, as we demonstrate in Figure~\ref{fig:vanilla_f}, the distribution functions for $N_1$ differ significantly between the two approaches. The reason that this has a relatively small impact on the final value of $|N_{B-L}|$ is simple: the decay of an $N_1$ generates the same amount of $B-L$ irrespective of its momentum. As such, once the inverse decays and washout become inefficient, the momentum distribution of $N_1$ determines the rate at which the asymmetry is generated, but not its magnitude, which is instead fixed by the abundance of $N_1$.

\begin{figure}
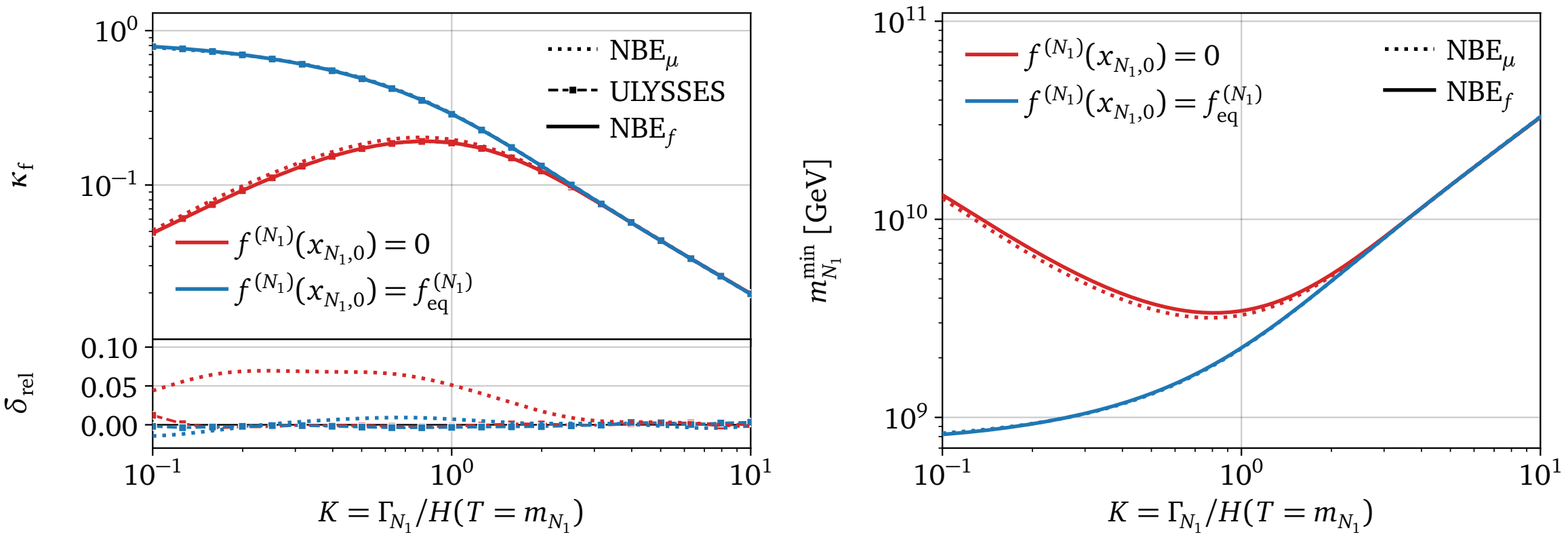

    \centering
    \includegraphics[width=0.49\linewidth,page=5]{figures/vanilla_leptogenesis.pdf}
    \includegraphics[width=0.49\linewidth,page=6]{figures/vanilla_leptogenesis.pdf}
    \caption{Parameter scans over the washout parameter, $K$, for vanilla leptogenesis. In the left panel, we show the leptogenesis efficiency, $\kappa_f$, and in the right, the minimum heavy neutrino mass needed to reproduce the observed baryon asymmetry using the Davidson-Ibarra bound~\cite{Davidson:2002qv}. The comparison curves are computed using \texttt{ULYSSES}~\cite{Granelli:2026goh}. See the main text for more details.}
    \label{fig:vanilla_scan}
\end{figure}

To quantify the impact of spectral distortions across both regimes, we solve the system conditioned on $K$ for each initial condition, and for both \nbemu and \nbef. Introducing the efficiency factor, $\kappa_f$, the late-time baryon asymmetry induced by a given $N_{B-L}$ value after leptogenesis is given by
\begin{equation}
    \eta_{B} = \frac{28}{79}\frac{86}{2387} N_{B-L}^{\mathrm{final}}, \qquad N_{B-L}^{\mathrm{final}} = \frac{3}{4} \varepsilon_{N_1} \kappa_f,
\end{equation}
where the factors of $28/79$ and $86/2387$ account for the fraction of $B-L$ converted to baryons by the sphaleron process, and its subsequent dilution relative to the photon bath at late times, respectively~\cite{Buchmuller:2004nz}. In the left panel of Figure~\ref{fig:vanilla_scan}, we show the efficiency of leptogenesis as a function of the washout parameter. For an initial equilibrium distribution of $N_1$, increasing the washout parameter naturally decreases the efficiency of leptogenesis. On the other hand, as it is precisely the inverse decay process that populates $N_1$ when there is no initial abundance, the efficiency of leptogenesis is instead maximised at $K \simeq 0.8$. Above this value, $N_1$ effectively thermalises with the SM thermal bath, such that any asymmetry generated at early times is washed out and the final efficiency is independent of the initial conditions. In the right panel of Figure~\ref{fig:vanilla_scan}, we instead use the Davidson-Ibarra bound on $\varepsilon_{N_1}$ to determine the minimum value of $m_{N_1,\mathrm{phys}}$ for which we reproduce the observed baryon asymmetry~\cite{Davidson:2002qv}, assuming a non-degenerate neutrino mass spectrum. For both sets of initial conditions, we find at most a $7\%$ discrepancy between the efficiencies predicted by \nbemu and \nbef, suggesting that spectral distortions play a relatively small role in vanilla leptogenesis.

\section{Dark Matter Production}
\label{sec:dm_production}
Despite the overwhelming evidence for DM on both galactic and cosmological scales~\cite{Rubin:1980zd,Clowe:2006eq,Rihtarsic:2026oew,AtacamaCosmologyTelescope:2025blo,DESI:2025zgx}, its microscopic nature and origin remain a mystery. This is primarily because all evidence for its existence comes from its gravitational interactions with the SM, which give little insight into the interactions through which it was produced. As a result, a wide range of DM candidates and production mechanisms have been proposed, which, whilst producing the correct relic abundance~\cite{AtacamaCosmologyTelescope:2025blo}
\begin{equation}
    \Omega_c h^2 = 0.118 \pm 0.001,
\end{equation}
can differ significantly in their thermal histories.

Predicting the relic abundance typically requires solving a system of Boltzmann equations for the particles involved in the DM production, which depending on the production mechanism can vary significantly in their complexity. For example, in conventional freeze-out models, elastic scattering processes keep DM in equilibrium with the SM bath, such that a single Boltzmann equation for its number density is sufficient to predict its late-time abundance. On the other hand, non-thermal corrections become important in coscattering models~\cite{DAgnolo:2017dbv}, as only sufficiently energetic DM can upscatter into the heavier state whose annihilations determine the relic density. Other models, such as those with self-interacting DM, may also feature number changing processes,  which require solving high-dimensional collision integrals. Additionally, for each new physics model, many combinations of the particle masses and couplings may correctly reproduce the observed relic density. With the exception of a few specialised cases, for example where the collision operator may be linear in a new coupling, computing the relic abundance for each set of masses and couplings requires a complete Boltzmann solve, which rapidly becomes inefficient as the complexity of the model increases.

In this section we apply NBEs to several DM production models, solving for the full momentum-resolved DM distribution function. For each model, we also compare our results with literature benchmarks, several of which make assumptions on the shape of the distribution function or evolve a set of moments. Where appropriate, we also condition our NBEs on model parameters and masses, and demonstrate that they are able to accurately and efficiently solve across new physics model parameter spaces.

\subsection{Sub-threshold annihilation}
\label{sec:sub-threshold} 
For our first example, we apply NBEs to the sub-threshold annihilation model given in~\cite{Binder:2021bmg}, in which a real scalar DM candidate $\phi_1$ couples to the top quark through the Lagrangian
\begin{equation}
    \mathcal{L}_\mathrm{sub} \supset -\frac{\lambda_{12}}{4} \phi_1^2 \phi_2^2 + y_{\phi_2 t} \phi_2 \bar t t,
\end{equation}
where $\lambda_{12}$ and $y_{\phi_2 t}$ are a dimensionless coupling and the top quark Yukawa coupling, respectively, and $\phi_2$ is a second, slightly heavier real scalar field with mass $m_{\phi_2} > m_{\phi_1}$. In this model, both $\phi_1$ and $\phi_2$ start in equilibrium with the SM, and $y_{\phi_2 t}$ is assumed to be large enough for $\phi_2$ to remain in equilibrium throughout freeze-out. As the Universe expands and cools, the abundance of $\phi_2$ is Boltzmann suppressed, leaving a relative excess of $\phi_1$. As a result of this excess, the annihilation process $\phi_1 \phi_1 \leftrightarrow \phi_2 \phi_2$ is dominated by the $\phi_1 \to \phi_2$ direction, depleting the DM abundance. However, as $m_{\phi_2} > m_{\phi_1}$, only those $\phi_1$ pairs for which $s \geq 4 m_{\phi_2}^2$ can annihilate, such that annihilation preferentially depletes the high-momentum tail of the DM distribution. At the same time, the elastic scattering process $\phi_1 \phi_2 \leftrightarrow \phi_1 \phi_2$ redistributes momenta within the distribution of $\phi_1$, in doing so replenishing the high-momentum tail through indirect scattering with the SM bath. 

Eventually, the Universe cools sufficiently that the abundance of $\phi_2$ is insufficient for $\phi_1$ to remain in kinetic equilibrium with the SM, whilst $\phi_1 \to \phi_2$ annihilations remain active. This drives the distribution of $\phi_1$ away from equilibrium until annihilations eventually freeze out, which occurs when either the high-energy tail of the distribution has been entirely depleted, or when it has been redshifted sufficiently for the annihilation process to become kinematically forbidden. This interplay between the depletion and repopulation of the high-energy tail necessitates the use of a momentum-resolved solver for sub-threshold annihilation.

The relevant amplitudes for the annihilation and scattering processes are, in turn
\begin{equation}
    \left|\mathcal{M}^{(\phi_1 \phi_1;\phi_2 \phi_2)}\right|^2 = \frac{\lambda_{12}^2}{4}, \qquad \left|\mathcal{M}^{(\phi_1 \phi_2;\phi_1 \phi_2)}\right|^2 = \lambda_{12}^2,
\end{equation}
where the former includes the symmetry factor for identical initial and final states. For the annihilation process, we additionally multiply the collision operator by a factor of two, which accounts for the fact that either of the $\phi_1$ in the process can be assigned to leg 1.

To compare with \texttt{DRAKE}~\cite{Binder:2021bmg}, we fix the physical DM mass, $m_{\phi_1,\mathrm{phys}}$, to $100\,\mathrm{GeV}$ and begin our evolution at an initial temperature $T_{0,\mathrm{phys}} = 10\,\mathrm{GeV}$. We additionally introduce the ratio $r_\phi = m_{\phi_{2}}/m_{\phi_1}$, and fix $\lambda_{12}$ at each value of $r_\phi$ such that we recover the observed relic abundance under the assumption of kinetic equilibrium. For completeness, we also consider scenarios with $r_\phi < 1$, for which $\phi_1 \to \phi_2$ annihilations can proceed with both initial states at rest. 

\begin{figure}
    \centering
    \includegraphics[width=0.49\linewidth,page=1]{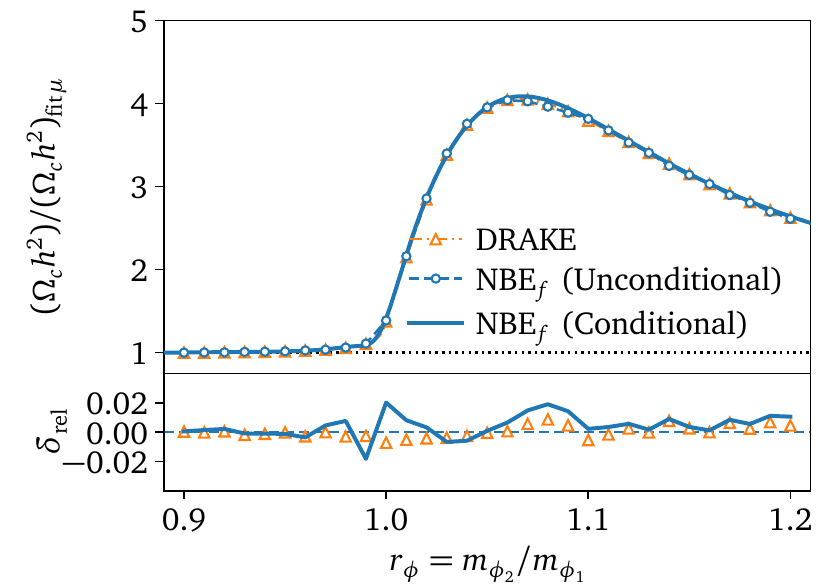}
    \caption{Relic abundance in the sub-threshold annihilation model as a function of the scalar mass ratio, $r_\phi = m_{\phi_2}/m_{\phi_1}$, normalised by the abundance assuming kinetic equilibrium. At each point, the coupling $\lambda_{12}$ is fixed such that the observed relic density is reproduced under the assumption of kinetic equilibrium. Each circle or triangle represents the result of an unconditioned \nbef or \texttt{DRAKE} run using the momentum-resolved solver~\cite{Binder:2021bmg}, whilst the blue curve shows the result of a single \nbef run conditioned on $r_\phi$.}
    \label{fig:forbidden_dm}
\end{figure}

Figure~\ref{fig:forbidden_dm} shows the final relic abundance as a function of $r_\phi$, normalised by the relic abundance assuming kinetic equilibrium. For $r_\phi < 1$, annihilations proceed irrespective of the shape of the $\phi_1$ distribution function, such that the ratio of late-time abundances tends to unity. On the other hand, the assumption of kinetic equilibrium significantly underestimates the DM density when $r_\phi > 1$, as it overestimates the rate at which the high-momentum tail of $\phi_1$ is repopulated. The relative enhancement found using \nbef reaches its maximum at $r_\phi \simeq 1.07$, at which point it begins to decrease with increasing $r_\phi$. To understand this, first note that as $r_\phi$ is increased, the increasingly Boltzmann suppressed annihilation cross section must be compensated for by an exponentially larger coupling, $\lambda_{12}$, in order to reproduce the observed relic density. However, as the scattering cross section also depends on $\lambda_{12}$, the rate of elastic scattering between $\phi_1$ and $\phi_2$ increases in tandem, bringing the two species closer to kinetic equilibrium and narrowing the gap between \nbemu and \nbef.

Across the entire parameter range considered, we find excellent agreement between \nbef and \texttt{DRAKE}~\cite{Binder:2021bmg}, with a maximum discrepancy of $1\%$. Repeating the calculation with an \nbef conditioned on $r_\phi$, we similarly find agreement to within $1\%$ at all but seven parameter points compared to the conditional \nbef runs, of which the largest discrepancy of $2.0\%$ is at $r_\phi = 1$. This highlights a moderate challenge for conditional trainings, which must simultaneously learn the shape of potentially significantly different distribution functions across parameter space. As expected, this becomes particularly challenging near a kinematic threshold, here highlighted by the largest discrepancy occurring at $r_\phi = 1$. In general, conditional training can offer an excellent increase in efficiency, in particular for high dimensional parameter scans, where a complete conventional parameter scan may be entirely intractable. We demonstrate such a case in Section~\ref{sec:coscattering}.

\subsection{Co-SIMP production}
We now move onto the co-SIMP mechanism introduced in~\cite{Smirnov:2020zwf}, in which a DM particle scattering on a SM particle catalyses freeze-out. In traditional SIMP models, $3 \to 2$ DM processes convert DM rest energy into the kinetic energy of the outgoing particles, heating the dark sector unless it is able to efficiently redistribute its energy to the SM bath via an additional vertex. In the co-SIMP model, a significant fraction of the rest energy is instead carried away by an outgoing SM particle. The same process also produces a promising experimental signature: a pair of non-relativistic DM particles can produce an almost monochromatic target recoil. 

Here we focus on the electrophilic model of \cite{Smirnov:2020zwf}, where a complex scalar DM candidate with a $\mathbb{Z}_3$ symmetry couples to electrons through the effective dimension-6 Lagrangian
\begin{equation}
    \mathcal{L}_\mathrm{Co-SIMP} \supset \frac{1}{\Lambda_{\chi}^2} \chi^3 \bar e e + \mathrm{h.c.},
\end{equation}
with $\Lambda_{\chi}$ the new physics scale. In this model, $\chi$ and $\bar\chi$ begin in equilibrium with the SM bath, following which the expansion of the Universe cools the primordial plasma such that the process $\chi \chi e^\pm \leftrightarrow \bar\chi e^\pm$ is favoured in the $3 \to 2$ direction. This depletes the DM abundance until the scattering rate, proportional to the density of DM-electron pairs, falls below the expansion rate.

Much like the sub-threshold annihilation mechanism discussed in Section~\ref{sec:sub-threshold}, this process is sensitive to the high-momentum tails of the incoming distributions, as an energetic $\bar \chi$-$e^\pm$ pair with $\sqrt{s} \geq  2 m_\chi + m_e$ can trigger the $2 \to 3$ process. However, contrary to sub-threshold annihilation, the forward ($3 \to 2$) process populates the high-energy tail of the DM distribution, rather than deplete it. For example, in our benchmark model with $m_{\chi,\mathrm{phys}} = 150\,\mathrm{keV}$, an outgoing $\bar \chi$ carries $108\,\mathrm{keV}$ of kinetic energy for stationary initial states, far above the initial bath temperature of $T_{0,\mathrm{phys}} = 18.75\,\mathrm{keV}$. At the same time, DM self-interactions $\chi \chi \leftrightarrow \chi\chi$ and $\chi\bar\chi\leftrightarrow\chi\bar\chi$ can redistribute momenta. As discussed in~\cite{Smirnov:2020zwf}, this occurs via a two-loop process, with constant total cross section $\sigma_{\chi\chi,\mathrm{phys}} \simeq 3.46 \cdot 10^{-33}\,\mathrm{cm}^{2}$ at the benchmark value of $m_\chi$. 

Including the co-SIMP process, the two relevant amplitudes are therefore
\begin{equation}
    \left|\mathcal{M}^{(\chi\chi e ; \bar{\chi}e)}\right|^2 = \frac{72}{\Lambda_\chi^4}(4m_e^2 -t_e), \qquad \left|\mathcal{M}^{(\chi\chi;\chi\chi)}\right|^2 = \frac{128\pi}{3} m_\chi^2 \sigma_{\chi\chi},
\end{equation}
where $t_e = (Y_3 -Y_5)^2$, and both expressions include symmetry factors for initial and final states. We also note that the collision operator for the co-SIMP process should be multiplied by a factor of 2 to account for the two possible assignments of $\chi$ to an incoming leg, and the latter by 3, which accounts for the additional $\chi\bar\chi$ channel. Additionally, we set $\Lambda_{\chi,\mathrm{phys}} = 410\,\mathrm{keV}$. Finally, since our evolution begins well after neutrino decoupling and electron-positron annihilation, we fix $g_{*\rho} = 3.36$ and $g_{*s} = 3.91$, where $g_{*s}$ denotes the effective number of relativistic degrees of freedom contributing to entropy density.

\begin{figure}
    \centering
    \includegraphics[width=0.49\linewidth,page=1]{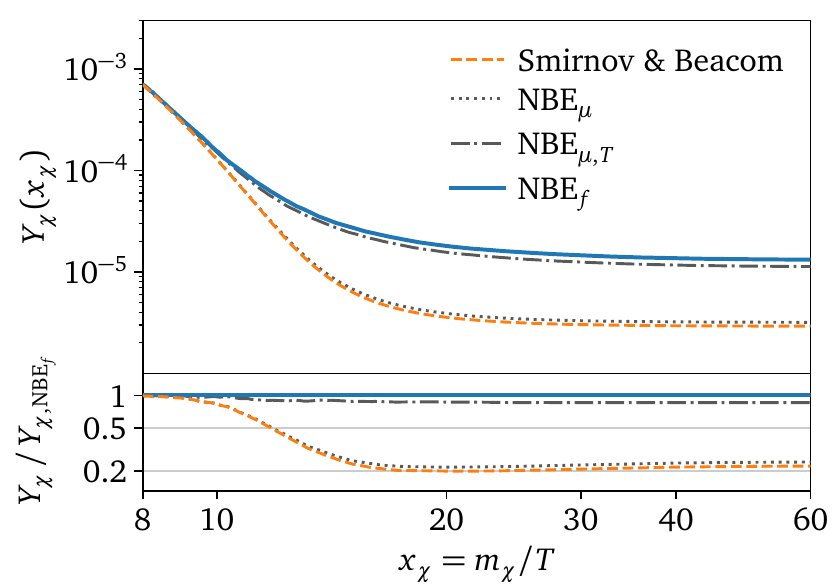}
    \includegraphics[width=0.49\linewidth,page=2]{figures/cosimp.pdf}
    \caption{Evolution of the dark matter yield (left) and distribution functions (right) for different Boltzmann solvers in the Co-SIMP model, assuming a DM candidate mass $m_{\chi,\mathrm{phys}} = 150\,\mathrm{keV}$ and new physics scale $\Lambda_{\chi,\mathrm{phys}} = 410\,\mathrm{keV}$.  We show the evolution for each of \nbemu, \nbemuT, and \nbef, and take the comparison curve from a moment-based solver following~\cite{Smirnov:2020zwf}. See the main text for more details.}
    \label{fig:cosimp}
\end{figure}

Figure~\ref{fig:cosimp} shows the results of our evolution. In the left panel we show the DM yield as a function of the parameter $x_{\chi} = m_{\chi}/T$ for each of \nbemu, \nbemuT, and \nbef alongside a moment-based calculation following~\cite{Smirnov:2020zwf}. Interestingly, despite \nbemu and the moment-based calculation based on~\cite{Smirnov:2020zwf} making the same assumptions about $f^{(\chi)}$, we find a small discrepancy of $\sim 9\%$ between the two results. The origin of this discrepancy is due to the treatment of the collision integral between our two approaches. Rather than fix the thermally averaged co-SIMP scattering cross section to its leading order, temperature independent value, we instead use the new physics scale $\Lambda_\chi$ that would reproduce their thermally averaged cross section in the limit $x_\chi \to \infty$ and evaluate the full collision operator. Expanding the co-SIMP collision operator in powers of $1/x_\chi$, our approach corresponds to the thermally averaged cross section
\begin{equation}
    \langle \sigma_{32} v^2\rangle_{\mathrm{phys}} = \langle\sigma_{32} v^2\rangle_{0,\mathrm{phys}} \left[1-\frac{1.986}{x_\chi}+ \mathcal{O}\left(x_\chi^{-2}\right)\right],
\end{equation}
with $\langle\sigma_{32} v^2\rangle_0$ the temperature independent value used in~\cite{Smirnov:2020zwf}, and the value of $1.986$ specific to our benchmark $m_{\chi,\mathrm{phys}}$. Including this correction and repeating the calculation of~\cite{Smirnov:2020zwf}, we find agreement with \nbemu to within 0.5\%. 

The consequences of relaxing the assumption of kinetic equilibrium are far more interesting. When allowing the temperature of the DM distribution to evolve independently of the SM bath, we find a late-time yield approximately $3.9\times$ larger, which rises to $4.5\times$ when allowing for spectral distortions. The origin of this extra abundance can be seen in the right panel of Figure~\ref{fig:cosimp}. As the Universe evolves, $3\to 2$ scattering processes continually reheat $\chi$, resulting in a final distribution at $x_\chi = 60$ that is significantly warmer than the SM bath. This in turn leads to a larger fraction of $\chi$ that are able to partake in the inverse process, thereby reducing the efficiency with which the DM abundance is depleted. As such, for the same choice of model parameters that reproduces the observed relic density in~\cite{Smirnov:2020zwf}, we instead find $\Omega_c h^2 = 0.54$ using \nbef. Additionally, we see that the \nbef approach resolves a secondary peak in the distribution function at $x_\chi=60$, $y\sim 10^2$, caused by the process $\chi\chi e^-\to \bar\chi e^-$.

\subsection{Semiproduction}
Until now, we have only considered models in which the DM begins in equilibrium with the SM thermal bath, following which its abundance decreases through scattering until an eventual freeze-out. In this section we focus on an alternative scenario in which the DM abundance is initially zero, and instead grows over time through interactions. In particular, we focus on the \textit{semiproduction} model of~\cite{Bringmann:2021tjr}, where an initially small population of DM produced via freeze-in grows exponentially through inelastic scattering on particles in the thermal bath. Importantly, this allows the transformation coupling to be significantly larger than the freeze-in coupling, such that a fraction of the DM may decay at late times and leave an imprint on the CMB. 

Following~\cite{Bringmann:2021tjr}, we consider a model with a pair of real scalar fields, $\phi_1$ and $\phi_2$, with the first a DM candidate, and the second in equilibrium with the SM thermal bath. The relevant interaction terms in the Lagrangian are
\begin{equation}
    \mathcal{L}_{\mathrm{semi}} \supset \frac{\lambda_\mathrm{fi}}{4} \phi_1^2 \phi_2^2 + \frac{\lambda_\mathrm{tr}}{6} \phi_1^3 \phi_2,
\end{equation}
where $\lambda_\mathrm{fi}$ and $\lambda_\mathrm{tr}$ are the dimensionless freeze-in and transformation couplings, respectively. The first term seeds the Universe with a small number of $\phi_1$ through the freeze-in process $\phi_1 \phi_1 \leftrightarrow\phi_2 \phi_2$, which proceed to rapidly convert the population of $\phi_2$ to $\phi_1$ through the transformation process $\phi_1 \phi_2 \leftrightarrow \phi_1 \phi_1$. Eventually, the exponential growth of $\phi_1$ stops once $\phi_2$ becomes non-relativistic and its equilibrium abundance is Boltzmann suppressed.

The point at which transformation becomes efficient depends heavily on the momenta of the $\phi_1$ particles produced during the freeze-in process. For relativistic scalars, the transformation cross section scales as $1/s$ with the Mandelstam variable $s$, such that a colder $\phi_1$ seed begins its exponential growth sooner. Now consider that the freeze-in cross section shares the same $1/s$ dependence. It follows that freeze-in will preferentially produce a low energy seed, and so assuming an equilibrium shape for the DM candidate can severely delay the onset of exponential growth. At late times, this results in a DM abundance that is several orders of magnitude too small. Semiproduction therefore represents a model where momentum-resolved spectra are essential for accurate results.

The relevant amplitudes for semiproduction are
\begin{equation}
    \left|\mathcal{M}^{(\phi_1\phi_1;\phi_2\phi_2)}\right|^2 = \frac{\lambda_\mathrm{fi}^2}{4}, \qquad \left|\mathcal{M}^{(\phi_1\phi_2;\phi_1\phi_1)}\right|^2 = \frac{\lambda_\mathrm{tr}^2}{2}, 
\end{equation}
which include the relevant symmetry factors. As in Section~\ref{sec:sub-threshold}, we additionally multiply the freeze-in collision integral by a factor of 2 to account for two possible assignments of $\phi_1$ to leg 1. We must similarly multiply the collision operator for the inverse transformation process, $\phi_1 \phi_1 \to \phi_1 \phi_2$, by the same factor. In line with~\cite{Bringmann:2021tjr}, we begin our evolution at a bath temperature of $T_\mathrm{0,phys} = 2\,\mathrm{TeV}$, whilst fixing the relevant masses and couplings to $m_{\phi_1,\mathrm{phys}} = 1\,\mathrm{GeV}$, $m_{\phi_2,\mathrm{phys}} = 2\,\mathrm{GeV}$, and $\lambda_\mathrm{fi} = 5.53\cdot 10^{-14}$, $\lambda_\mathrm{tr} = 5 \cdot 10^{-7}$, respectively.

\begin{figure}
    \centering
    \includegraphics[width=0.49\linewidth,page=1]{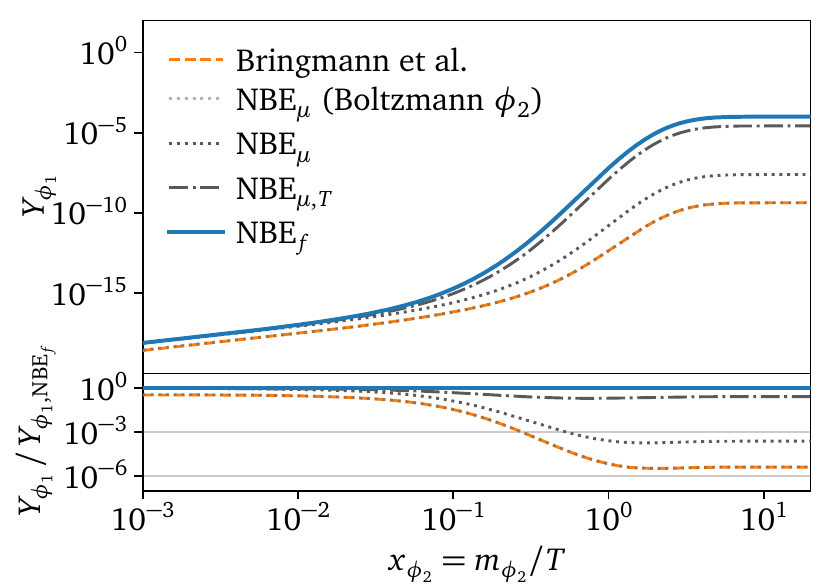}
    \includegraphics[width=0.49\linewidth,page=2]{figures/semiproduction.pdf}
    \caption{Dark matter yield (left) and distribution function shapes (right) for semiproduction, assuming real scalar masses $m_{\phi_1,\mathrm{phys}} = 1\,\mathrm{GeV}$ and $m_{\phi_2,\mathrm{phys}}= 2\,\mathrm{GeV}$, with transformation and freeze-in couplings $\lambda_\mathrm{tr}=5\cdot 10^{-7}$, $\lambda_\mathrm{fi}=5.53\cdot 10^{-14}$, respectively. We show the evolution for each of \nbemu, \nbemuT, and \nbef, and compare with the results of~\cite{Bringmann:2021tjr}. See the main text for more details.}
    \label{fig:semiproduction}
\end{figure}

Figure~\ref{fig:semiproduction} shows the results of our evolution. In the left panel, we show the DM yield as a function of the variable $x_{\phi_2} = m_{\phi_2}/T$ using \nbemu with Boltzmann statistics, and for \nbemu, \nbemuT, and \nbef with full quantum statistics. Without quantum statistics, our results for \nbemu are in excellent agreement with those of~\cite{Bringmann:2021tjr}. However, when relaxing the assumptions of thermal equilibrium and allowing for quantum statistics, the results are striking: accounting for the Bose-Einstein enhanced production of $\phi_1$ alone yields almost two orders of magnitude more DM, rising to just five orders of magnitude when allowing the temperature of $\phi_1$ to evolve separately from the SM thermal bath. Spectral distortions further increase the discrepancy to over five orders of magnitude. The right panel of Figure~\ref{fig:semiproduction} makes the origin of these discrepancies clear. At early times, $\phi_1$ particles produced through the freeze-in mechanism are significantly colder than the SM thermal bath, such that exponential growth becomes efficient almost an order of magnitude in $x_{\phi_2}$ sooner than predicted by the assumption of kinetic equilibrium. It should also be highlighted that whilst the differences between \nbemuT and \nbef are relatively small compared to \nbemu, they are still separated by a factor of 4, highlighting the importance of spectral distortions.

In light of the huge discrepancies between the results at different levels of theory, it is natural to ask how late-Universe constraints might also change. We therefore consider a second semiproduction scenario from~\cite{Bringmann:2021tjr}, in which $\phi_2$ is also coupled to the SM Higgs doublet, $H$, via the interaction Lagrangian
\begin{equation}
    \mathcal{L}_{\mathrm{semi},H} \supset \frac{\lambda_{H\phi_2}}{2} |H|^2 \phi_2^2,
\end{equation}
with $\lambda_{H\phi_2}$ a dimensionless coupling. With this additional coupling, $\phi_2$ with $m_{\phi_2} \simeq m_h/2$, where $m_h$ is the Higgs mass, can resonantly annihilate to SM particles. As before, $\phi_2$ remains in thermal equilibrium with the SM bath. However, in contrast to the previous example, the semiproduction process eventually becomes kinematically disfavoured once the Universe cools sufficiently. At this point, $\phi_2$ undergoes regular freeze-out through the Higgs portal to form part of a two component DM system alongside $\phi_1$. Following~\cite{Bringmann:2021tjr}, we choose $\lambda_{H \phi_2} = 3.9\cdot 10^{-4}$ and $m_{\phi_2} = m_h/2$, such that at late times $\phi_2$ constitutes approximately $20\%$ of the observed relic density. We then evolve the system conditioned on $\lambda_\mathrm{tr}$ and $m_{\phi_1,\mathrm{phys}}$, with $\lambda_\mathrm{fi}$ chosen such that $\phi_1$ reproduces the other $80\%$ of the relic density.

\begin{figure}[t]
    \centering
    \includegraphics[width=0.49\linewidth,page=4]{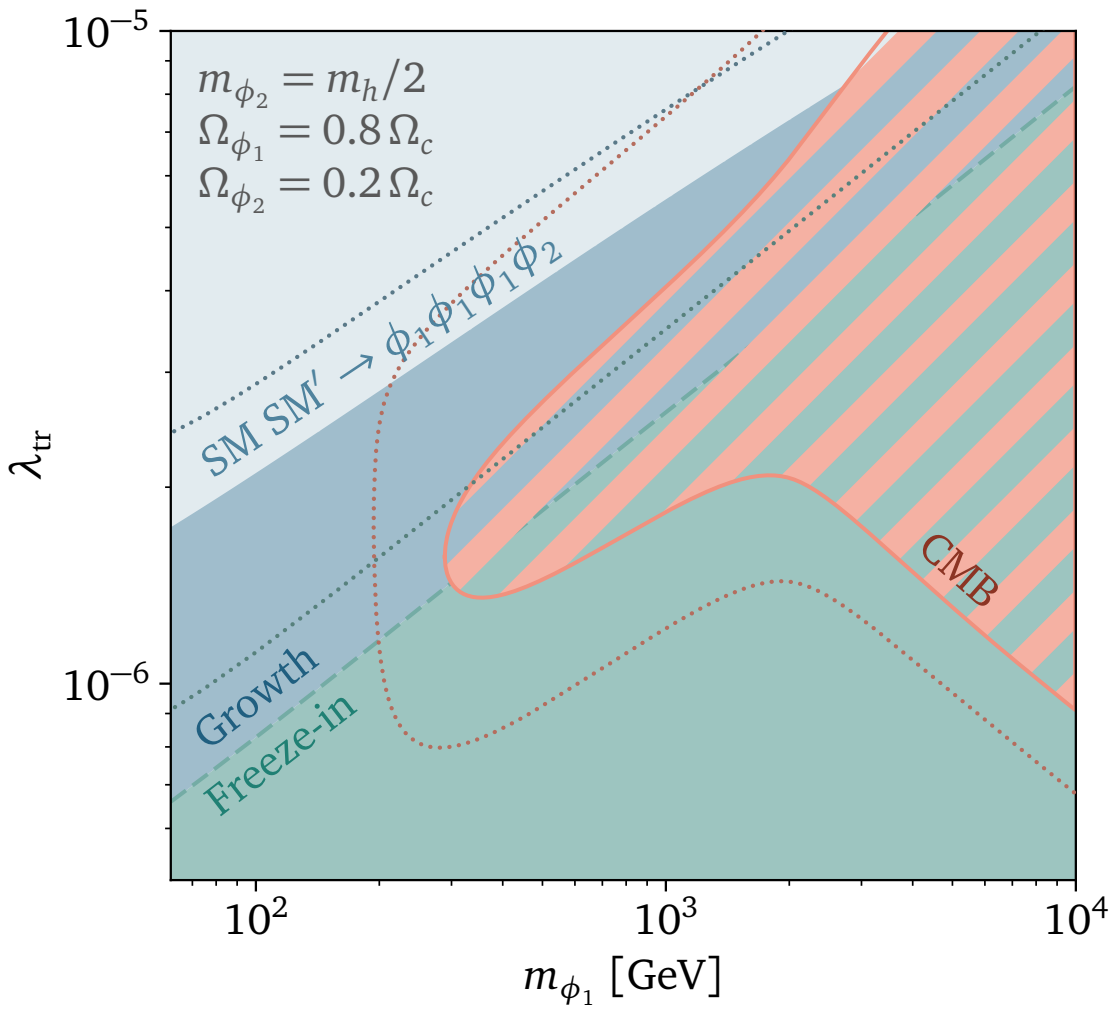}
    \caption{Constraints on the semiproduction model using \nbef with $\phi_2$ mass $m_{\phi_2}=m_h/2$, where $m_h$ is the Higgs mass, and where $\lambda_\mathrm{fi}$ is chosen such that $\phi_1$ and $\phi_2$ constitute 80\% and 20\% of DM, respectively. The green and blue regions indicate, in turn, the regions in which DM production is dominated by either freeze-in or exponential growth. In the light blue region, the freeze-in process $\mathrm{SM}\,\mathrm{SM}'\to \phi_1\phi_1\phi_1\phi_2$ dominates over $\phi_2\phi_2\to\phi_1\phi_1$ for the initial dark matter production and leads to an overabundance of dark matter. Red hatching indicates the region constrained by CMB measurements, and the dotted lines show the region boundaries found in~\cite{Bringmann:2021tjr} under the assumption of kinetic equilibrium.}
    \label{fig:semiproduction_scan}
\end{figure}

We show our results for the second semiproduction scenario in Figure~\ref{fig:semiproduction_scan}. We construct the condition prior $p_\mathrm{prior}(\xi)$ using an analytic freeze-in estimate of $\Omega_{\phi_1}$ such that $\Omega_{\phi_1}$ stays close to the target value. In the blue regions, the production of $\phi_1$ is dominated by the semiproduction mechanism, whilst in the green regions, more $\phi_1$ is produced through the initial freeze-in annihilation. For sufficiently large $\lambda_\mathrm{tr}$, shown in the light blue regions of Figure~\ref{fig:semiproduction_scan}, production of $\phi_1$ is instead dominated by freeze-in through SM annihilations, $\mathrm{SM}\,\mathrm{SM}' \to \phi_1 \phi_1 \phi_1 \phi_2$. Finally, in the red hatched region, we show the parameter values for which $\phi_1$ decays to the SM are excluded by CMB measurements. We also show the corresponding region boundaries found by~\cite{Bringmann:2021tjr} with a dotted curve, who assume kinetic equilibrium and Boltzmann statistics for $\phi_1$ throughout.

Similar to the first scenario, we find that the exponential growth from semiproduction is far more efficient than the simplifying assumptions would suggest, such that the boundary between the growth and freeze-in regions occurs at smaller $\lambda_\mathrm{tr}$. For the same reason, we find a much smaller region constrained by CMB measurements. To understand this, first notice that as a consequence of the increased efficiency of semiproduction, a smaller $\lambda_\mathrm{fi}$ is required at fixed $\lambda_\mathrm{tr}$ and $m_{\phi_1,\mathrm{phys}}$ in order for $\phi_1$ to constitute $80\%$ of the DM density. Then, since the rate of $\phi_1 \to \phi_2 \,\mathrm{SM}\, \mathrm{SM}'$ is proportional to $\lambda_\mathrm{fi}^2 \lambda_\mathrm{tr}^2$, $\phi_1$ is much longer lived, relaxing CMB constraints on the model.

\subsection{Coscattering}
\label{sec:coscattering}
For our final example, we consider the coscattering mechanism introduced in~\cite{DAgnolo:2017dbv}. In this model, a DM candidate, $\psi_1$, and a slightly heavier particle, $\psi_2$, begin in equilibrium with the SM thermal bath. Of the two particles, only $\psi_2$ can efficiently annihilate to the SM, whilst $\psi_1$ and $\psi_2$ interconvert through the interactions of the form $\psi_1\,\mathrm{SM} \leftrightarrow \psi_2\,\mathrm{SM}'$. This allows the initial equilibrium population of $\psi_1$ to be depleted indirectly through annihilations of $\psi_2$. 

If the conversions between $\psi_1$ and $\psi_2$ are efficient, then the two species remain in chemical equilibrium throughout and the final abundance of $\psi_1$, our DM candidate, is determined by the annihilation rate of $\psi_2$. This is the so-called \textit{coannihilation} mechanism~\cite{Griest:1990kh, Edsjo:1997bg}. On the other hand, if the couplings between $\psi_1$ and $\psi_2$ are small enough that conversions freeze out whilst annihilations are still efficient, then the abundance of $\psi_1$ is determined by the conversion rate. This is known as the \textit{coscattering} mechanism, which is particularly appealing as it allows DM to correctly reproduce the relic density whilst avoiding direct detection constraints due to its small SM couplings. 

Following~\cite{Brummer:2019inq}, we consider the specific realisation of coscattering where $\psi_1$ is a Majorana fermion and $\psi_2$ collectively denotes a set of slightly heavier particles, $\psi_2^0$ and $\psi_2^\pm$. These states arise from the mixing of $\hat \psi_1$ and $\hat \psi_2$, a fermionic singlet and triplet of $SU(2)_L$, respectively, with zero hypercharge and a $\mathbb{Z}_2$ symmetry. In the interaction basis, these are coupled to one another and the SM through the Lagrangian
\begin{align}
    \mathcal{L}_\mathrm{coscat} \supset& \frac{1}{2}\bar{\hat{\psi}}_1 (i\slashed\partial -\hat m_{\psi_1})\hat \psi_1 + \frac{1}{2}\sum_{a,b}\bar{\hat{\psi}}_2^a (i\slashed{D}^{ab} -\hat m_{\psi_2}\delta_{ab})\hat \psi_2^b \notag\\
    &+\frac{\lambda_\mathrm{mix}}{\Lambda_\mathrm{mix}} \sum_a \bar{\hat \psi}_{1} \hat\psi_2^a H^\dagger \tau^a H,
\end{align}
with $\lambda_\mathrm{mix}$ a dimensionless coupling controlling the strength of mixing between the singlet and triplet states, $\Lambda_\mathrm{mix}$ the new physics scale, and where $\tau^a$ denote the generators of $SU(2)$. The covariant derivative, $D^{ab}_\mu = \delta_{ab} \partial_\mu - g_2 \epsilon^{abc} W_\mu^c$, allows $\hat\psi_2$ to interact with the SM through the weak gauge fields, $W_{\mu}^{a}$, where $g_2$ is the weak gauge coupling. After electroweak symmetry breaking, the final term in the Lagrangian gives rise to mixing between $\hat \psi_1$ and the neutral triplet component, $\hat \psi_2^3$, into the neutral mass eigenstates
\begin{equation}
    \binom{\psi_1}{\psi_2^0} = \begin{pmatrix} \cos\theta_\psi & -\sin\theta_\psi \\ \sin\theta_\psi & \cos\theta_\psi \end{pmatrix} \binom{\hat \psi_1}{\hat \psi_2^3}, \qquad \tan2\theta_\psi = \frac{\lambda_\mathrm{mix}v_H^2}{2\Lambda_\mathrm{mix} \Delta m_{21}},
\end{equation}
with $\Delta m_{21} = \hat m_{\psi_2}- \hat m_{\psi_1}$ and $v_{H,\mathrm{phys}}= 246\,\mathrm{GeV}$ the Higgs vacuum expectation value. The charged components are unaffected by this mixing, and we only consider scenarios with $\theta_\psi \ll 1$ such that the mass eigenvalues are $m_{\psi_1} \simeq \hat m_{\psi_1}$ and $m_{\psi_2^0} \simeq m_{\psi_2^\pm} = \hat m_{\psi_2}$, up to small radiative corrections. Whilst negligible for the masses, mixing allows $\psi_1$ to interact weakly with the SM through the weak gauge bosons, via a coupling strongly suppressed by $\sin\theta_\psi$. Much like the sub-threshold annihilation mechanism discussed in Section~\ref{sec:sub-threshold}, the mass gap between $\psi_1$ and $\psi_2$ results in the preferential depletion of the high-energy tail of $\psi_1$. For coscattering, however, these processes are also responsible for maintaining equilibrium with the SM bath, and so once they freeze out the DM has no way of replenishing its high-momentum tail. 

\begin{table}[t]
    \centering
    \begin{tabular}{lcc}
        \toprule
        Process & Simplified & Full \\
        \midrule
        \multicolumn{3}{l}{\textit{Conversions}} \\
        $\psi_1 f \leftrightarrow \psi_2^\pm f'$ 
            & $\checkmark^{*}$ & $\checkmark$ \\
        $\psi_1 X^0 \leftrightarrow \psi_2^\pm W^\mp$ 
            & -- & $\checkmark$ \\
        $\psi_1 W^\pm \leftrightarrow \psi_2^\pm X^0,\, \psi_2^0 W^\pm$ 
            & -- & $\checkmark$ \\
        \midrule
        \multicolumn{3}{l}{\textit{Annihilations}} \\
        $\psi_2^0 \psi_2^0 \leftrightarrow W^+ W^-$ 
            & $s$-wave & $\checkmark$ \\
        $\psi_2^\pm \psi_2^\pm \leftrightarrow W^\pm W^\pm$ 
            & $s$-wave & $\checkmark$ \\
        $\psi_2^+ \psi_2^- \leftrightarrow f\bar f,\, W^+W^-,\, ZZ,\, Z\gamma,\, \gamma\gamma,\, Zh$ 
            & $s$-wave & $\checkmark$ \\
        $\psi_2^0 \psi_2^\pm \leftrightarrow f\bar f',\, W^\pm X^0$ 
            & $s$-wave & $\checkmark$ \\
        \bottomrule
    \end{tabular}
    \caption{Processes included in the simplified and full treatments of coscattering. Here, $X^0 \in \{\gamma,Z,h\}$ denotes an uncharged SM boson, $f$ denotes an SM fermion, and $f'$ denotes its weak isospin partner. Charge conjugate processes are included implicitly. In the simplified treatment, we neglect conversions involving third-generation quarks ($*$) and only include the $s$-wave contributions to the annihilation cross section.}
    \label{tab:coscattering_processes}
\end{table}

In our implementation, we solve the coupled Boltzmann equations for $\psi_1$ and $\psi_2$, assuming both start in equilibrium with the SM thermal bath. As $\psi_2$ has unsuppressed electroweak interactions with the SM, we additionally assume that it remains in kinetic equilibrium throughout, and evolve a single chemical potential $\mu_{\psi_2}$ for all three triplet components throughout. Correspondingly, we use $g_{\psi_1} = 2$ and $g_{\psi_2} = 6$ for the numbers of degrees of freedom of the two species. To compare with~\cite{Brummer:2019inq}, we first consider the simplified scenario in which the mass splitting between the neutral and charged components of $\psi_2$ due to radiative corrections is neglected, and only include $\psi_1 \leftrightarrow\psi_2$ interconversions via scattering on SM fermions. We additionally neglect conversions including third-generation quarks, and approximate the annihilation cross section of $\psi_2$ by its $s$-wave contribution
\begin{equation}
    \langle \sigma v\rangle_{\psi_2} \simeq \frac{37g_2^4}{192\pi m_{\psi_2}^2},
\end{equation}
which includes all triplet components. We then consider a more complete treatment in order to compare with the \texttt{micrOMEGAs} implementation in~\cite{Alguero:2022inz}, in which we include $\psi_2$ mass splittings due to radiative corrections along with several additional conversion and annihilation processes. The full list of processes for the two implementations is given in Table~\ref{tab:coscattering_processes}. Given the large number of amplitudes in even the simplified scenario, we will not list them here. 

\begin{figure}
    \centering
    \includegraphics[width=0.49\linewidth,page=1]{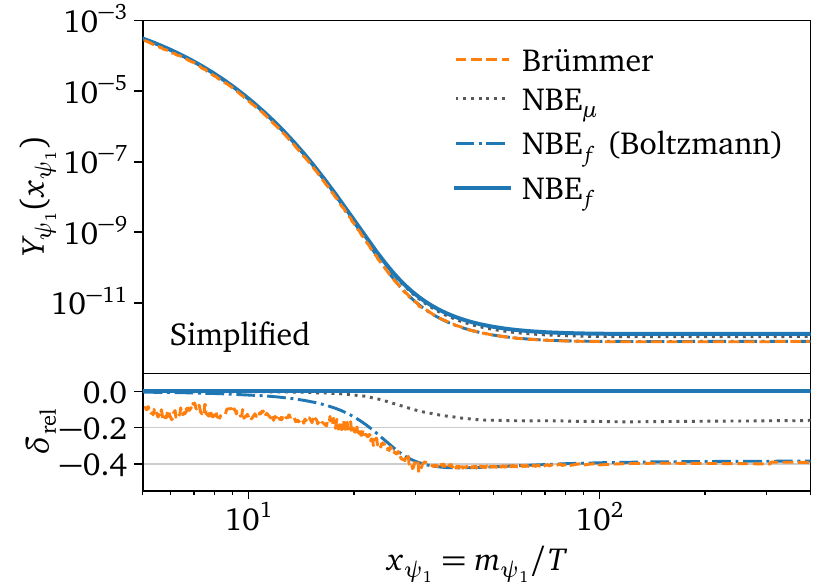}
    \includegraphics[width=0.49\linewidth,page=2]{figures/coscattering.pdf}
    \caption{Evolution of the dark matter yield in the coscattering model using \nbemu with Boltzmann statistics, alongside \nbemu and \nbef with quantum statistics. In both panels, we assume electroweak singlet and triplet masses $m_{\psi_1,\mathrm{phys}}=490\,\mathrm{GeV}$ and  $m_{\psi_2,\mathrm{phys}}=500\,\mathrm{GeV}$, respectively, alongside a mixing angle $\theta_\psi=1.22\cdot 10^{-6}$. The left panel uses the simplified setup of~\cite{Brummer:2019inq}, whilst the right panel includes all processes, following the approach of \texttt{micrOMEGAs}~\cite{Alguero:2022inz}. See Table~\ref{tab:coscattering_processes} for more details on the simplified and full treatments.}
    \label{fig:coscattering_brummer}
\end{figure}

\begin{figure}
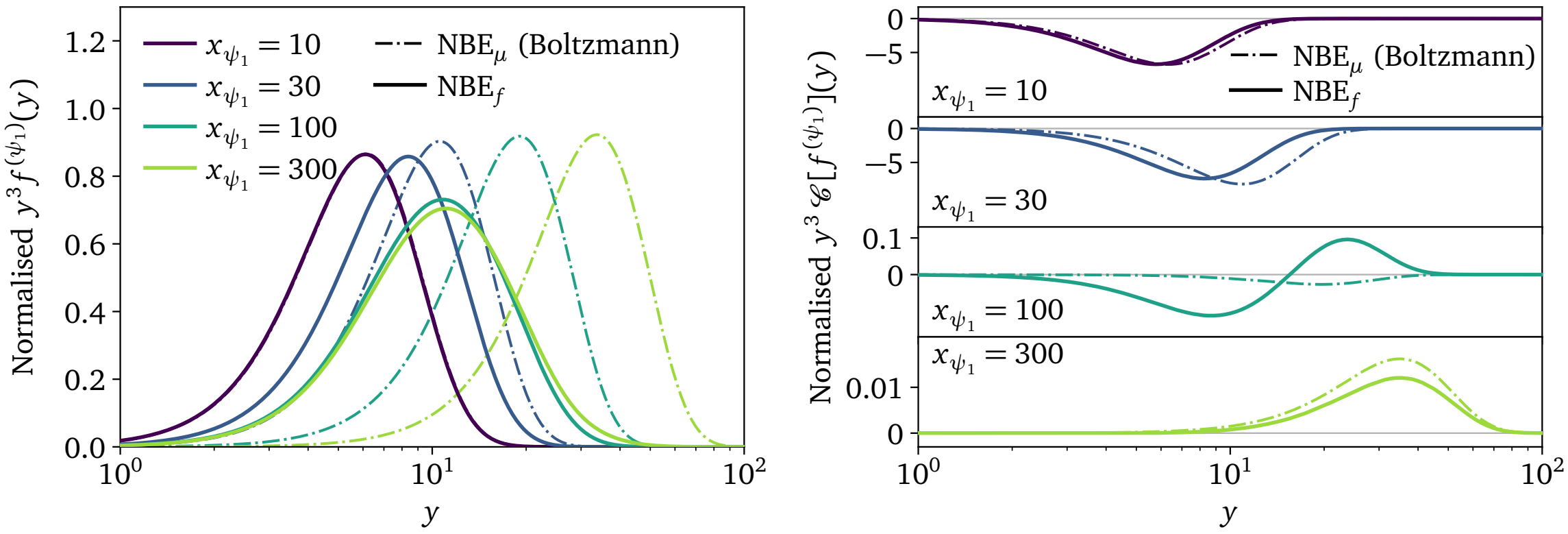

    \centering
    \includegraphics[width=0.49\linewidth,page=3]{figures/coscattering.pdf}
    \includegraphics[width=0.49\linewidth,page=4]{figures/coscattering.pdf}
    \caption{Evolution of the $\psi_1$ distribution function (left) and collision operator (right) during freeze-out, found using \nbemu (Boltzmann) and \nbef, the full treatment, and the same parameter set as in Figure~\ref{fig:coscattering_brummer}.}
    \label{fig:coscattering_f}
\end{figure}

Figure~\ref{fig:coscattering_brummer} shows the results of our evolution for $m_{\psi_1,\mathrm{phys}} = 490\,\mathrm{GeV}$ and $m_{\psi_2,\mathrm{phys}} = 500\,\mathrm{GeV}$, for both the simplified and full scenarios as a function of the variable $x_{\psi_1} = m_{\psi_1}/T$. In both cases, we see that the assumption of kinetic equilibrium between the two $\psi$ species underestimates the final yield by $\sim 10\%$, whilst evolutions neglecting quantum statistics underestimate the yield by $\sim 30\%$ relative to those including quantum statistics. This is the origin of the large, $\sim 40\%$, discrepancy between our \nbef curve and that of~\cite{Brummer:2019inq}, which solves for the momentum-resolved distribution but neglects quantum statistics. In the full scenario, we find almost perfect agreement between \nbemu with Boltzmann statistics and the comparable \texttt{micrOMEGAs} result, both of which underestimate the late-time abundance by approximately $32\%$.

Despite the relatively small differences in the late-time abundances, the underlying distribution functions differ significantly. In Figure~\ref{fig:coscattering_f}, we show the evolution of the normalised distribution functions using the full treatment at several $x_{\psi_1}$ values. At small $x_{\psi_1}$, the distributions from \nbemu and \nbef coincide almost exactly. However, at late times, \nbemu predicts much warmer particles in the $\psi_1$ bath. The origin of this lies in the difference between how free particles and those in equilibrium redshift. A freely propagating $\psi_1$ has a physical momentum which redshifts as $1/a$, such that its comoving momentum $y = ap$ remains constant. On the other hand, the typical momentum of a $\psi_1$ in kinetic equilibrium is $y \sim \sqrt{m_{\psi_1} T}$, such that $y/T\sim \sqrt{x_{\psi_1}}$. As such, the distribution predicted by \nbef remains approximately fixed following decoupling, whilst that of \nbemu continues to shift towards larger $y/T$. By $x_{\psi_1} = 300$ the mean momentum differs by around a factor of 3 between the two distributions, such that one might expect a larger difference between the late-time yields predicted by the two approaches in Figure~\ref{fig:coscattering_brummer}. However, as the DM density is largely fixed by the time of kinetic decoupling, this has a far smaller effect on the final abundance. We also show the evolution of the corresponding collision operator in the right panel of Figure~\ref{fig:coscattering_f}, where \nbemu and \nbef differ significantly in the intermediate regime, whereas at late times they differ only slightly due to the Boltzmann statistics approximation. In particular, we notice that at $x_\psi = 100$, the collision operator changes sign as a function of $y$, redistributing particles from low to high momenta. This is a consequence of $\psi_1$ becoming increasingly cold relative to $\psi_2$, such that residual interconversions between the two species act to restore kinetic equilibrium. Notably, these contributions also appear to approximately cancel upon integrating $y^3 \mathcal{C}[f]$ over $y$, and so can have a significant impact on the shape of the distribution and yet be entirely missed by \nbemu.

\begin{figure}
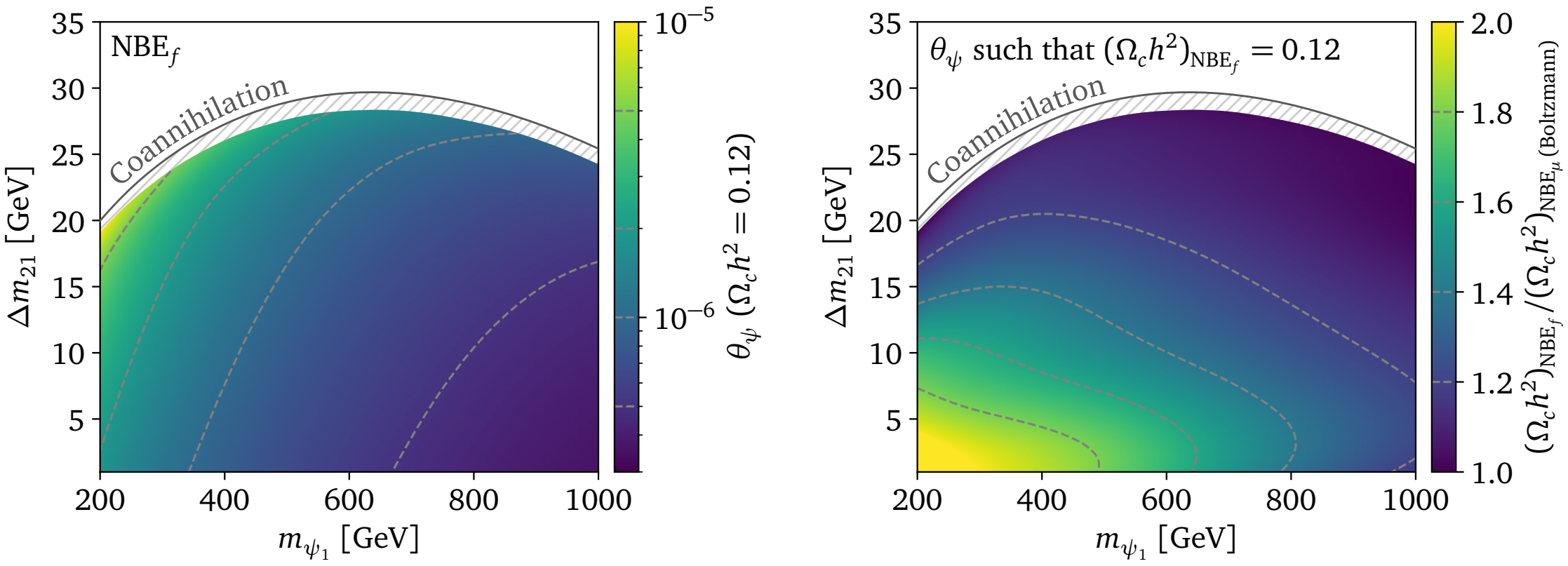

    \centering
    \includegraphics[width=0.49\linewidth,page=5]{figures/coscattering.pdf}
    \includegraphics[width=0.49\linewidth,page=6]{figures/coscattering.pdf}
    \caption{Conditional scans over the singlet mass, $m_{\psi_{1},\mathrm{phys}}$, singlet-triplet mass splitting $\Delta m_{21,\mathrm{phys}}$, and mixing angle, $\theta_\psi$, for the coscattering model, using \nbef. In the left panel, we show the mixing angle required to reproduce the observed DM relic density at each point in the mass plane. In the right panel, we show the ratio of the relic densities predicted using \nbef and \nbemu with Boltzmann statistics at the same parameter point, the latter of which we use as a proxy for the results of \texttt{micrOMEGAs}~\cite{Alguero:2022inz}. The hatched region shows the region at which the mixing angle becomes large enough to enter the coannihilation regime. See the text for more details.}
    \label{fig:coscattering_scans}
\end{figure}

Finally, we solve the system using \nbemu with Boltzmann statistics and \nbef, with both conditioned on $m_{\psi_1,\mathrm{phys}}$, $\Delta m_{21,\mathrm{phys}}$, and $\theta_{\psi}$ using the full treatment. We construct the condition prior $p_\mathrm{prior}(\xi)$ using analytic estimates for $\Omega_c$ from the coscattering and coannihilation processes such only conditions with $\Omega_c h^2\approx 0.12$ are considered. In the left panel of Figure~\ref{fig:coscattering_scans}, we show the mixing angle required to produce the observed relic abundance using \nbef, and in the right, the ratio of relic abundances using \nbef and \nbemu Boltzmann at the same mixing angle. Given the excellent agreement between our approach and that of~\cite{Alguero:2022inz} observed in the right panel of Figure~\ref{fig:coscattering_brummer}, we use the right panel of Figure~\ref{fig:coscattering_scans} as a comparison between \nbef and \texttt{micrOMEGAs}. Naturally, as the mass splitting is increased, the mixing angle must increase in tandem to account for the smaller number of $\psi_1$ in the high-momentum tails that can upscatter into $\psi_2$. This effect becomes less pronounced as $m_{\psi_1,\mathrm{phys}}$ increases at fixed $\Delta m_{21,\mathrm{phys}}$, and the relative mass gap decreases. For sufficiently large mass splittings, the mixing angle becomes large enough that we enter the coannihilation regime, where scatterings remain efficient throughout freeze-out, such that $\psi_1$ remains in kinetic equilibrium with the SM thermal bath. In this limit, we find excellent agreement between the \nbemu Boltzmann and \nbef results. On the other hand, we find a difference of a factor of 2 between the relic abundances predicted by the two approaches deep in the coscattering regime. Remarkably, using NBEs we are able to precisely quantify these effects over the entire three-dimensional parameter space with just two conditional runs.

\section{Discussion}
\label{sec:discussion}

Having demonstrated the performance of NBEs on several examples spanning neutrino decoupling, leptogenesis, and dark matter production, we now discuss general considerations when using NBEs, which reflect our experiences when developing the framework.

\subsubsection*{Precision and runtime}
In general, we choose hyperparameters with the goal of achieving roughly percent-level precision on the distribution function for all studies. For the SM neutrino decoupling calculation, where significantly more precision is required, we additionally perform a systematic assessment of the solver uncertainties. The hyperparameters were chosen in an iterative testing workflow and with the intent of not over-tuning anything. We give an overview of the main cost-related hyperparameters in Table~\ref{tab:cost-overview}, where we report the number of time steps, the number of fixed-point iterations, the batch size, the number of collision integral samples, the memory usage, and the runtime for the main results in the paper. Additional hyperparameters are discussed in Appendix~\ref{app:hyperparameters}. As a result of the different requirements of each experiment, there is a large range of values for each of the hyperparameters. 

\begin{figure}
    \centering
    \includegraphics[width=0.32\linewidth,page=1]{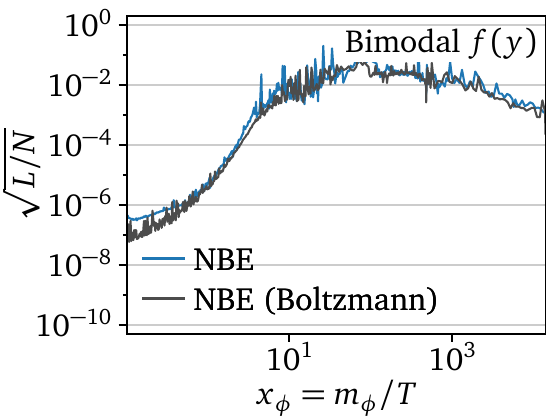}
    \includegraphics[width=0.32\linewidth,page=2]{figures/loss.pdf}
    \includegraphics[width=0.32\linewidth,page=3]{figures/loss.pdf}
    \includegraphics[width=0.32\linewidth,page=4]{figures/loss.pdf}
    \includegraphics[width=0.32\linewidth,page=5]{figures/loss.pdf}
    \includegraphics[width=0.32\linewidth,page=6]{figures/loss.pdf}
    \includegraphics[width=0.32\linewidth,page=7]{figures/loss.pdf}
    \includegraphics[width=0.32\linewidth,page=8]{figures/loss.pdf}
    \includegraphics[width=0.32\linewidth,page=9]{figures/loss.pdf}
    \includegraphics[width=0.32\linewidth,page=10]{figures/loss.pdf}
    \includegraphics[width=0.32\linewidth,page=11]{figures/loss.pdf}
    \includegraphics[width=0.32\linewidth,page=12]{figures/loss.pdf}
    \caption{Evolution of the relative fitting error,  $\sqrt{L/N}$, for the different examples considered in this work, where $L(\theta)$ is the objective defined in~\eqref{eq:loss}, and $N(\theta)=\int\dd y\,h(y;\theta)$ is the normalisation. Here, ``(C)'' denotes conditional runs.}
    \label{fig:loss}
\end{figure}

We show the relative fitting error on $h(y)=y^2 f(y)$ of the update steps for each of the different studies in Figure~\ref{fig:loss}, quantified as $\sqrt{L/N}$ with $L(\theta)$  the objective function from \eqref{eq:loss}, and $N(\theta)=\int\dd y\, h(y;\theta)$ the normalisation. The relative deviation varies from 5\% for the bimodal study to $10^{-6}$ for the precision $N_\mathrm{eff}$ calculation. We stress that these uncertainties quantify the quality of the fit at each time step, and so do not directly translate into uncertainties on the final observables. When comparing the different distribution function parameterisations $\mathrm{NBE}_f$, $\mathrm{NBE}_{\mu, T}$, $\mathrm{NBE}_\mu$, we see that the constrained parameterisations, \textit{i.e.} those that assume equilibrium, have a larger relative deviation, as the equilibrium ansatz is insufficient to accurately reproduce the target. This is evident in \textit{e.g.} the Co-SIMP study.

\begin{figure}
    \centering
    \includegraphics[width=0.45\linewidth,page=1]{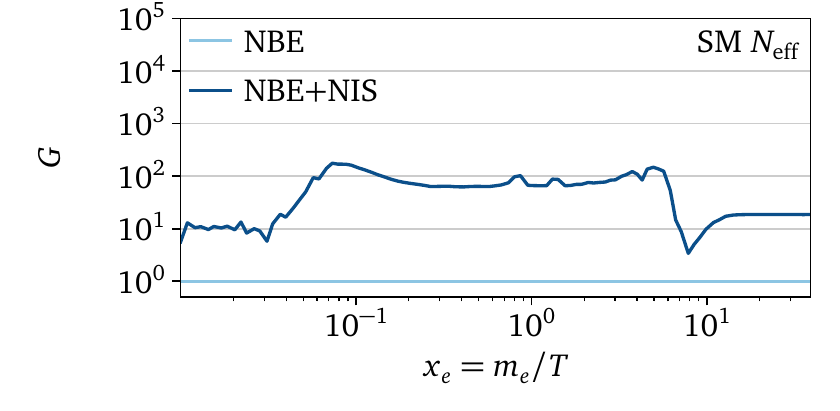}
    \includegraphics[width=0.45\linewidth,page=2]{figures/madnis.pdf}
    \includegraphics[width=0.45\linewidth,page=3]{figures/madnis.pdf}
    \includegraphics[width=0.45\linewidth,page=4]{figures/madnis.pdf}
    \includegraphics[width=0.45\linewidth,page=5]{figures/madnis.pdf}
    \includegraphics[width=0.45\linewidth,page=6]{figures/madnis.pdf}
    \caption{Effective sample gain, $G=N_\text{no-NIS}/N_\text{NIS}$, as a function of the time variable for each of the applications where we use neural importance sampling (NIS). In all cases, the sample counts, $N_\text{NIS}$ and $N_\text{no-NIS}$ are chosen to achieve the same overall integral precision.}
    \label{fig:madnis_gain}
\end{figure}

NBEs include neural importance sampling (NIS) as an option to increase the efficiency of evaluating the collision operator. We find that NIS is particularly helpful for conditional trainings, for cases with complex matrix elements, and for applications requiring a large number of Monte Carlo samples. For computationally inexpensive experiments, the overhead from NIS can outweigh the effective reduction in the required number of Monte Carlo samples. We use NIS only in cases where the gain is significant. The NIS gain, $G$, is quantified by the effective factor of Monte Carlo samples that are saved using this approach, typically $G\sim 10^2$, as we visualise in Figure~\ref{fig:madnis_gain} for the different experiments where we use NIS by default.

\begin{table}[tb]
    \centering
    {\fontsize{10.95pt}{14pt}\selectfont
    \setlength{\tabcolsep}{4pt}
    \begin{tabular}{lr rrrr c rrr}
    \toprule
    & & Steps & Iter. & $B$ & $N_s$ & NIS & GB & Min. & Runs\\
    \midrule
    \textit{Unconditional runs} &&&&&&&& \\
    Bimodal $f(y)$ & Figure~\ref{fig:bimodal_evolution} & 420-430 & 5 & 2000 & 4000 & \ding{55} & 16 & 46 & 2 \\
    SM $N_\mathrm{eff}$ (fast) & \eqref{eq:sm-neff} & 60 & 6 & 200 & 1000 & \ding{55} & 1 & 4 & 1 \\
    SM $N_\mathrm{eff}$ (default) & \eqref{eq:sm-neff} & 110 & 7 & 1000 & 400 & \ding{51} & 1 & 18 & 1 \\
    SM $N_\mathrm{eff}$ (precision) & \eqref{eq:sm-neff} & 400 & 9 & 4000 & 400 & \ding{51} & 3 & 91 & 1 \\
    Vanilla leptogenesis & Figure~\ref{fig:ulysses} & 150-320 & 5 & 1000 & 250 & \ding{55} & 1 & 3 & 8 \\
    Sub-threshold & Figure~\ref{fig:forbidden_dm} & 290-330 & 7 & 1000 & 500 & \ding{55} & 1 & 7 & 31 \\
    Co-SIMP & Figure~\ref{fig:cosimp} & 220-440 & 6 & 1000 & 1000 & \ding{55} & 2 & 9 & 3 \\
    Semiproduction & Figure~\ref{fig:semiproduction} & 220-510 & 5 & 4000 & 250 & \ding{55} & 2 & 5 & 4 \\
    Coscattering (simplified) & Figure~\ref{fig:coscattering_brummer} & 490-500 & 5 & 1000 & 64 & \ding{51} & 1 & 12 & 3 \\
    Coscattering (full) & Figure~\ref{fig:coscattering_brummer} & 540-740 & 5 & 1000 & 64 & \ding{51} & 1 & 76 & 3 \\
    \midrule
    \textit{Conditional runs} &&&&&&&& \\
    Scalar thermalisation & Figure~\ref{fig:best_evolution} & 810 & 10 & 1000 & 4000 & \ding{51} & 3 & 82 & 1 \\
    ALP $N_\mathrm{eff}$ & Figure~\ref{fig:neff_alp} & 70-160 & 30 & 1000 & 1000 & \ding{55} & 1 & 8 & 8 \\
    Reheating & Figure~\ref{fig:neff_reheating} & 290 & 40 & 1000 & 500 & \ding{51} & 2 & 135 & 3 \\
    Vanilla leptogenesis & Figure~\ref{fig:vanilla_scan} & 250-420 & 20 & 2000 & 1000 & \ding{55} & 4 & 49 & 4 \\
    Sub-threshold & Figure~\ref{fig:forbidden_dm} & 200 & 50 & 4000 & 500 & \ding{55} & 4 & 109 & 1 \\
    Semiproduction & Figure~\ref{fig:semiproduction_scan} & 200 & 20 & 4000 & 250 & \ding{55} & 2 & 34 & 1 \\
    Coscattering (full) & Figure~\ref{fig:coscattering_scans} & 680-720 & 10 & 1000 & 64 & \ding{51} & 1 & 218 & 2 \\
    \bottomrule
    \end{tabular}
    \caption{Overview of the computational cost for all studies in this paper excluding the systematic uncertainties study of Section~\ref{sec:neff_sm}, with unconditional runs in the first block and conditional runs in the second. We list additional hyperparameters in Appendix~\ref{app:hyperparameters} in Table~\ref{tab:hyperparameters}. The step counts and runtimes vary slightly across seeds and with the distribution function parameterisation. The shorthands ``Iter.'' and ``Min.'' denote the number of fixed-point iterations until convergence, averaged over all steps, and the time per run in minutes, respectively. Additionally, $B$ denotes the batch size, and $N_s$ denotes the number of Monte Carlo samples used in the collision integral evaluation, which is generated independently for each batch element. We use neural importance sampling in cases where it allows us to significantly decrease $N_s$. We write ``GB'' for the memory consumption in GB. All runtimes are for an NVIDIA A30 GPU, and we note that runs taking less than 10 minutes can be done on laptop CPUs in a similar amount of time. The total runtime for all studies is around 35 hours.}
    \label{tab:cost-overview}}
\end{table}

\subsubsection*{Physics considerations}
In addition to the NBE hyperparameters that control the computational cost, which are discussed above, several choices in the implementation of NBEs depend on the underlying physics of the system. Table~\ref{tab:physics-overview} shows which of these methods are used in the studies performed in this work.

The first of these is the alternative parameterisation for the invariant density, $\eta$, of \eqref{eq:eta_freezeout}, which efficiently describes cases where the comoving number density remains approximately constant instead of tracking the equilibrium value. This occurs in freeze-out scenarios, for example. More generally, we find that this parameterisation is required when moments such as the number density vary over several orders of magnitude relative to the equilibrium value. As this is a common occurrence, we use this parameterisation in almost all of our experiments.

Second, the backward contribution to the test momentum density proposed in \eqref{eq:p_test} helps to track effects that modify the distribution functions in regions where they have no support. This option is closely tied to the backward channel option in the collision operator evaluation introduced in Section~\ref{sec:collision}, and we always turn them on together. This option is required when processes in exotic phase space regions are important, and we find it to be necessary for three dark matter production mechanisms, specifically the bimodal, sub-threshold, and Co-SIMP models. Formally, turning on this option never hurts, as for equilibrium processes the proposal distribution simply reduces to the distribution function shape. However, the additional overhead of generating collision operator events and estimating the normalisation factors effectively increases the runtime by about 50\%, and we therefore use it only where required in our final runs.

Finally, the trick described in Section~\ref{sec:training} to fix the number and energy density in the natural gradient update is essential to achieve high precision in runs where these moments are conserved. We therefore use this option by default in all runs. However, for conditional runs this option can be problematic, as it fixes the moment averaged over all conditions instead of each condition individually. In most situations we find this moment trick still useful, but when a single condition dominates the moment average it may lead to unstable training. We therefore manually turn off the option for specific runs where we encountered problems with this option.

\begin{table}[tb]
    \centering
    {\fontsize{10.95pt}{14pt}\selectfont
    \setlength{\tabcolsep}{5pt}
    \begin{tabular}{lr ccc}
    \toprule
    & & Exponential $\eta$ & Backward & Moment trick \\
    \midrule
    \textit{Unconditional runs} &&& \\
    Bimodal $f(y)$ & Figure~\ref{fig:bimodal_evolution} & \ding{51} & \ding{51} & \ding{51} \\
    SM $N_\mathrm{eff}$ (fast) & \eqref{eq:sm-neff} & \ding{55} & \ding{55} & \ding{51} \\
    SM $N_\mathrm{eff}$ (default) & \eqref{eq:sm-neff} & \ding{55} & \ding{55} & \ding{51} \\
    SM $N_\mathrm{eff}$ (precision) & \eqref{eq:sm-neff} & \ding{55} & \ding{55} & \ding{51} \\
    Vanilla leptogenesis & Figure~\ref{fig:ulysses} & \ding{51} & \ding{55} & \ding{51} \\
    Sub-threshold & Figure~\ref{fig:forbidden_dm} & \ding{51} & \ding{51} & \ding{51} \\
    Co-SIMP & Figure~\ref{fig:cosimp} & \ding{51} & \ding{51} & \ding{51} \\
    Semiproduction & Figure~\ref{fig:semiproduction} & \ding{51} & \ding{55} & \ding{51} \\
    Coscattering (simplified) & Figure~\ref{fig:coscattering_brummer} & \ding{51} & \ding{55} & \ding{51} \\
    Coscattering (full) & Figure~\ref{fig:coscattering_brummer} & \ding{51} & \ding{55} & \ding{51} \\
    \midrule
    \textit{Conditional runs} &&& \\
    Scalar thermalisation & Figure~\ref{fig:best_evolution} & \ding{55} & \ding{55} & \ding{51} \\
    ALP $N_\mathrm{eff}$ & Figure~\ref{fig:neff_alp} & \ding{51} & \ding{55} & \ding{55} \\
    Reheating & Figure~\ref{fig:neff_reheating} & \ding{55} & \ding{55} & \ding{55} \\
    Vanilla leptogenesis & Figure~\ref{fig:vanilla_scan} & \ding{51} & \ding{55} & \ding{51} \\
    Sub-threshold & Figure~\ref{fig:forbidden_dm} & \ding{51} & \ding{51} & \ding{51} \\
    Semiproduction & Figure~\ref{fig:semiproduction_scan} & \ding{51} & \ding{55} & \ding{51} \\
    Coscattering (full) & Figure~\ref{fig:coscattering_scans} & \ding{51} & \ding{55} & \ding{51} \\
    \bottomrule
    \end{tabular}
    \caption{Extra methods used in each of our experiments. Here, ``Exponential $\eta$'' denotes the exponential parameterisation of $\eta$ introduced in \eqref{eq:eta_freezeout}, ``Backward'' denotes the use of the backward channel in the collision operator evaluation and the second contribution to \eqref{eq:p_test}, and ``Moment trick'' refers to runs where we perform the natural gradient update separately for the shape parameters and the number and energy density.}
    \label{tab:physics-overview}}
\end{table}

\subsubsection*{Conditional training}
The conditional training option of NBEs allows us to perform parameter scans with a single training. In our examples, each conditional run takes between $3$ and $20\times$ longer than its unconditional counterparts after minor hyperparameter tuning, but learns the evolution of the distribution function across the entire parameter space considered. However, the efficiency offered by conditional runs comes at a cost: conditional runs solve a harder problem and therefore generally require more expensive settings to achieve similar precision, and in particularly challenging regions of parameter space may struggle to converge. As one might expect, conditional runs are particularly efficient when the distribution function varies smoothly across parameter space. Additionally, conditional trainings can be used as an indicator of difficult, or ill-behaved parameter regions, which would manifest as a poorly converged region during the NBE training.

During this work, we identified three strategies to handle problems that depend strongly on model parameters. First, we can reparameterise such that the conditioning parameters only cover the physically interesting range. The curved region in Figure~\ref{fig:coscattering_scans} shows an example of this applied to our work. Second, in some situations we can reparameterise the time variable such that similar events happen at approximately the same $x$ across the entire parameter space, for instance by constructing the reference scale $m_0$ based on conditional parameters. Finally, we can split the condition range into chunks and perform individual conditional runs for each chunk. This last technique is most obviously applied to kinematic boundaries, for example, when one particle becomes more massive than another.

\subsubsection*{Limitations}
Despite the wide range of applications considered in this work, there are several limitations in our current implementation of NBEs. First, whilst the assumption of homogeneity and isotropy is well motivated for the scenarios considered here, relaxing either assumption would require a generalisation of, or alternative to, the proposed one-dimensional ansatz in Section~\ref{sec:ansatz}. Second, whilst the gamma distribution ansatz is capable of expressing a wide range of spectral shapes, distribution functions with sharp features such as peaks or edges may require a prohibitively large number of mixture components. In these cases, it may help to supplement the gamma mixture ansatz with additional contributions to the density that have a better motivated shape. Finally, the present approach to oscillations can only be applied within the adiabatic approximation of~\cite{Froustey:2020mcq}. In applications where the distribution function parameterisation is sufficient, we find that the main limitation of NBEs lies in the training algorithm of Section~\ref{sec:training}. As such, future developments in the optimisation of neural distribution functions, \textit{e.g.} alternative update steps, may significantly extend the range of problems accessible to NBEs. Overall, NBEs provide a precise and flexible framework for tackling challenging problems in early-Universe cosmology, where the freedom to choose the distribution function ansatz, phase space sampling strategy, and training algorithm leaves considerable scope for future extensions.
\section{Conclusions}
\label{sec:conclusions}
The Boltzmann equation is ubiquitous in early-Universe cosmology, where it describes the evolution of an interacting gas of particles in an expanding Universe. Solving the Boltzmann equation, however, represents an incredible challenge. For complex systems, the Boltzmann equation can be stiff, depend on high-dimensional collision integrals, and feature many coupled species. As a result, it is common to make simplifying assumptions such as kinetic or chemical equilibrium, allowing one to close the system of equations and solve for a small number of distribution function moments. Whilst such approximations can significantly reduce the complexity of solving the Boltzmann equation, they can produce wildly inaccurate results once spectral distortions become important. Somewhat dishearteningly, establishing the validity of these assumptions often requires solving precisely the momentum-resolved Boltzmann equations that they were designed to avoid.

In this paper we have introduced the Neural Boltzmann Equations (NBEs) framework, which combines flexible, physics-inspired ans\"atze for particle distribution functions with mature Monte Carlo tools from collider physics to evaluate collision integrals. At each time step, we learn the distribution functions directly from the Boltzmann equation using natural gradient optimisation, without requiring any prior knowledge of their solutions. Additionally, by conditioning the distributions on model parameters such as particle masses and couplings, we can solve the Boltzmann equations across entire parameter spaces in a single run. 

To demonstrate the power and generality of NBEs, we applied them to a wide range of problems spanning neutrino decoupling, leptogenesis, and dark matter production, each with their own computational challenges. Remarkably, the flexibility of NBEs comes at little cost to their precision. In our first example, we performed a high-precision calculation of neutrino decoupling in the Standard Model, finding $N_\mathrm{eff} = 3.04392$, in excellent agreement with other state-of-the-art calculations. Importantly, the numerical uncertainty in our determination of $N_\mathrm{eff}$ is just $2\cdot 10^{-6}$, an order of magnitude smaller than that arising from experimental uncertainties in the neutrino oscillation parameters.

A particularly useful feature of NBEs is that, by simply changing the parameterisation of our distribution functions, we can investigate the validity of several commonly employed approximations within the same framework. In vanilla leptogenesis, for example, we swap our gamma mixture ansatz for one of kinetic equilibrium, and find that spectral distortions modify the efficiency of leptogenesis by at most $8\%$ across the parameter range considered. On the other hand, accounting for departures from kinetic equilibrium and quantum statistics in our semiproduction example increases the late-time dark matter abundance by over five orders of magnitude. As such, NBEs may prove particularly useful in the development of new approximations, where the momentum-resolved solutions can both inform the choice of ansatz and provide a benchmark against which to test it.

Perhaps the most striking demonstration of the capabilities of NBEs, however, comes from our study of coscattering. In this study, we evolved the distribution function of a dark matter candidate and the chemical potential of an electroweak triplet, accounting for a full set of 47 conversion and annihilation processes and their charge conjugates. Using neural importance sampling and conditional training, we solved this complex system across the three-dimensional parameter space spanned by the dark matter mass, singlet-triplet mass splitting, and mixing angle, in a single momentum-resolved run. From this, we were able to determine the mixing angle required to reproduce the observed relic abundance at each point in the mass plane. With just one more conditional run, we were additionally able to quantify the impact of assuming kinetic equilibrium and Boltzmann statistics across the entire parameter space. 

Whilst our current implementation is restricted to homogeneous and isotropic systems, and particularly sharp spectral features can prove challenging to resolve, the flexibility of the NBE framework leaves considerable scope for future developments. Indeed, given the variety and complexity of the problems we have been able to tackle with a single solver, it is tempting to wonder what interesting physics might lie in those we have so far considered computationally intractable. Ultimately, it is our hope that NBEs will allow us to spend considerably less time thinking about how to solve the Boltzmann equations, and considerably more time thinking about what they might tell us about the Universe.

\section*{Reproducibility}
Our implementation of NBEs is available on \url{https://github.com/spinjo/beans}. The file \texttt{REPRODUCE.md} contains the commands to reproduce all results of this work. The repository contains agent-readable instructions for applying the NBE framework to new models, based on our experiences while developing the framework.

\section*{AI usage}
We used Claude Code to help with the implementation of the code, to refine the conceptual framework, to select meaningful hyperparameters, to digitise results of previous studies, and to create figures. We did not use AI for writing or editing. We have reviewed all AI-assisted work and take full responsibility for the final content of this manuscript.

\acknowledgments
This work is the culmination of several years of effort, and we are incredibly grateful to Nicola Barbieri, Marco Drewes, Miguel Escudero, Theo Heimel, Yuan-Zhen Li, Maksym Ovchynnikov, Dhruv Pasari, Sergio Pastor, Juri Smirnov, Jessica Turner and Ramon Winterhalder for many helpful discussions along the way.
J.D.S. gratefully acknowledges support from the UK Research and Innovation Future Leaders Fellowship~MR/Y018656/1. 
J.S. gratefully acknowledges support from the Alexander von Humboldt Foundation as a Feodor Lynen Fellow.

\appendix

\section{Finite-temperature QED corrections}
\label{app:FTQED}
In this appendix, we list the finite-temperature corrections to the QED equation of state, following~\cite{Bennett:2019ewm} for those up to $\mathcal{O}(e^3)$, and~\cite{Escudero:2025kej} for those up to $\mathcal{O}(e^5)$. The full electromagnetic energy density and pressure can be expanded as
\begin{equation}
    \rho_\mathrm{EM} = \rho_\gamma + \rho_e + \sum_{n>0} \rho_\mathrm{QED}^{(e^n)}, \qquad P_\mathrm{EM} = P_\gamma + P_e + \sum_{n>0} P_\mathrm{QED}^{(e^n)}.
\end{equation}
The correction terms are conveniently defined in terms of the generalised electron energy moment and distribution function
\begin{equation}
    \mathcal{E}_{m,n}=\frac{2}{\pi^2} \int dy_1 \, y_1^2 E_1^m \mathcal{F}^{(n)}_1, \qquad \mathcal{F}_1^{(0)} = f^{(e)}_1, \qquad \mathcal{F}_{1}^{(n+1)} = f^{(e)}_1 \tilde f_1^{(e)} \pderiv{\mathcal{F}_1^{(n)}}{f^{(e)}_1}.
\end{equation}
It follows that $\mathcal{E}_{0,0} = n_e$, $\mathcal{E}_{1,0} = \rho_e$, and so on. In a similar spirit, we define the trace of the stress-energy tensor, $\Theta_e = \rho_e - 3P_e$, and the logarithmic moment
\begin{equation}
    \mathcal{L}_n = \int_0^\infty dy_1 \int_0^\infty dy_2 \frac{y_1 y_2}{E_1E_2} \log\left|\frac{y_1+y_2}{y_1-y_2}\right| \sum_{m=0}^{n} \binom{n}{m}E^{m}_1 E^{n-m}_2 \mathcal{F}_1^{(m)} \mathcal{F}_2^{(n-m)},
\end{equation}
which, alongside the generalised energy moment satisfy the relations
\begin{equation}\label{eq:derivative-moments}
    \pderiv{\mathcal{E}_{m,n}}{T_\mathrm{EM}} = \frac{\mathcal{E}_{m+1,n+1}}{T_\mathrm{EM}^2}, \qquad \pderiv{\mathcal{L}_n}{T_\mathrm{EM}} = \frac{\mathcal{L}_{n+1}}{T_\mathrm{EM}^2}, \qquad \pderiv{\Theta_e}{T_\mathrm{EM}}=\frac{m_e^2}{T_\mathrm{EM}^2} \mathcal{E}_{0,1}.
\end{equation}
The corrections to the pressure up to $\mathcal{O}(e^3)$ are then, compactly~\cite{Bennett:2019ewm}
\begin{equation}
    P_\mathrm{QED}^{(e^2)} = -\frac{e^2T_\mathrm{EM}^2}{12m_e^2}\Theta_e-\frac{e^2}{8m_e^4} \Theta_e^2+\frac{e^2 m_e^2}{4\pi^4} \mathcal{L}_0, \qquad P_\mathrm{QED}^{(e^3)} = \frac{e^3}{12\pi\sqrt{T_\mathrm{EM}}} \mathcal{E}_{0,1}^{\frac{3}{2}}.
\end{equation}
The corrections at $\mathcal{O}(e^4)$ and $\mathcal{O}(e^5)$ take the form~\cite{Escudero:2025kej}
\begin{align}
    P_\mathrm{QED}^{(e^4)} &=-\frac{e^2}{6\pi^2} \log\left(\frac{m_e}{T_\mathrm{EM}}\right) \bar P^{(e^2)}_\mathrm{QED} + c_4 e^4 \frac{\pi^2 T_\mathrm{EM}^4}{45}, \notag\\ 
    P_\mathrm{QED}^{(e^5)} &=-\frac{e^2}{4\pi^2} \log\left(\frac{m_e}{T_\mathrm{EM}}\right)  P^{(e^3)}_\mathrm{QED} + c_5 e^5 \frac{\pi^2 T_\mathrm{EM}^4}{45},
\end{align}
where $\bar P_\mathrm{QED}^{(e^2)}$ denotes $P^{(e^2)}_\mathrm{QED}$ with the term proportional to $\mathcal{L}_0$ removed. The coefficients $c_4$ and $c_5$ formally depend on the ratio $m_e/T_\mathrm{EM}$, but are only known in the massless limit, $c_4 \simeq -1.594\cdot 10^{-3}$ and $c_5 \simeq -6.972\cdot 10^{-4}$. Following~\cite{Escudero:2025kej}, we fix them to these values at all temperatures. By contrast, the logarithmic terms are exact, and follow from renormalisation group invariance. Finally, we note that the corresponding energy density correction at each order can be found from
\begin{equation}
    \rho_\mathrm{QED}^{(e^n)} = T_\mathrm{EM} \pderiv{P_\mathrm{QED}^{(e^n)}}{T_\mathrm{EM}} - P^{(e^n)}_\mathrm{QED},
\end{equation}
which is made trivial using the relations given in~\eqref{eq:derivative-moments}.

\section{Hyperparameters}
\label{app:hyperparameters}
Table~\ref{tab:hyperparameters} summarises the sets of hyperparameters used in our experiments beyond those given in Table~\ref{tab:hyperparameters}. We use $N_\mathrm{quad}=32$ quadrature nodes for the moments of the gamma mixture, reduced to 16 for the fast $N_\mathrm{eff}$ setting. All normalising flows use splines with 10 bins and subnetworks with two hidden layers of 32 units, and are trained using Adam with a learning rate of $10^{-3}$.

\begin{table}[tb]
    \centering
    {\fontsize{10.95pt}{14pt}\selectfont
    \setlength{\tabcolsep}{5pt}
    \begin{tabular}{lr rrr c ccc}
    \toprule
    & & $M$ & MLP & $N$ && $\lambda$ & $\epsilon_\mathrm{rel}$ & $\epsilon_\mathrm{abs}$\\
    \midrule
    \textit{Unconditional runs} &&&&&&&& \\
    Bimodal $f(y)$ & Figure~\ref{fig:bimodal_evolution} & 100 & -- & 303 && $10^{-5}$ & $3\cdot 10^{-3}$ & $3\cdot 10^{-6}$ \\
    SM $N_\mathrm{eff}$ (fast) & \eqref{eq:sm-neff} & 20 & -- & 181 && $10^{-7}$ & $10^{-3}$ & $10^{-6}$ \\
    SM $N_\mathrm{eff}$ (default) & \eqref{eq:sm-neff} & 50 & -- & 451 && $10^{-7}$ & $10^{-5}$ & $10^{-8}$ \\
    SM $N_\mathrm{eff}$ (precision) & \eqref{eq:sm-neff} & 50 & -- & 451 && $10^{-7}$ & $10^{-6}$ & $10^{-8}$ \\
    Vanilla leptogenesis & Figure~\ref{fig:ulysses} & 50 & -- & 152 && $10^{-5}$ & $3\cdot 10^{-3}$ & $3\cdot 10^{-6}$ \\
    Sub-threshold & Figure~\ref{fig:forbidden_dm} & 50 & -- & 151 && $10^{-5}$ & $3\cdot 10^{-3}$ & $3\cdot 10^{-6}$ \\
    Co-SIMP & Figure~\ref{fig:cosimp} & 50 & -- & 151 && $10^{-5}$ & $3\cdot 10^{-3}$ & $3\cdot 10^{-6}$ \\
    Semiproduction & Figure~\ref{fig:semiproduction} & 50 & -- & 151 && $10^{-5}$ & $10^{-2}$ & $3\cdot 10^{-6}$ \\
    Coscattering (simplified) & Figure~\ref{fig:coscattering_brummer} & 50 & -- & 152 && $10^{-5}$ & $3\cdot 10^{-3}$ & $3\cdot 10^{-6}$ \\
    Coscattering (full) & Figure~\ref{fig:coscattering_brummer} & 50 & -- & 152 && $10^{-5}$ & $3\cdot 10^{-3}$ & $3\cdot 10^{-6}$ \\
    \midrule
    \textit{Conditional runs} &&&&&&&& \\
    Scalar thermalisation & Figure~\ref{fig:best_evolution} & 50 & $3\times 64$ & 18,198 && $10^{-5}$ & $3\cdot 10^{-3}$ & $3\cdot 10^{-6}$ \\
    ALP $N_\mathrm{eff}$ & Figure~\ref{fig:neff_alp} & 50 & $2\times 32$ & 6,103 && $10^{-5}$ & $3\cdot 10^{-3}$ & $3\cdot 10^{-6}$ \\
    Reheating & Figure~\ref{fig:neff_reheating} & 50 & $3\times 128$ & 167,556 && $10^{-5}$ & $10^{-2}$ & $10^{-6}$ \\
    Vanilla leptogenesis & Figure~\ref{fig:vanilla_scan} & 50 & $3\times 64$ & 19,416 && $10^{-5}$ & $3\cdot 10^{-3}$ & $3\cdot 10^{-6}$ \\
    Sub-threshold & Figure~\ref{fig:forbidden_dm} & 50 & $2\times 32$ & 6,103 && $10^{-5}$ & $10^{-2}$ & $10^{-5}$ \\
    Semiproduction & Figure~\ref{fig:semiproduction_scan} & 50 & $2\times 32$ & 6,135 && $10^{-5}$ & $10^{-2}$ & $3\cdot 10^{-6}$ \\
    Coscattering (full) & Figure~\ref{fig:coscattering_scans} & 50 & $2\times 32$ & 7,384 && $10^{-5}$ & $10^{-2}$ & $3\cdot 10^{-6}$ \\
    \bottomrule
    \end{tabular}
    \caption{Overview of hyperparameters beyond the values in Table~\ref{tab:cost-overview}. We write `$M$' for the number of mixture components in the \nbef case, `MLP' for the network shape $a\times b$ with $a$ the number of layers and $b$ the number of channels, $N$ for the total number of optimised parameters in the study for the \nbef cases, $\lambda$ for the regularisation parameter for the Fisher matrix inversion, and $\epsilon_\mathrm{rel}$ and $\epsilon_\mathrm{abs}$ for the relative and absolute tolerances of \eqref{eq:step_controller}, respectively.}
    \label{tab:hyperparameters}}
\end{table}

\bibliographystyle{JHEP}
\bibliography{references}

\end{document}